\documentclass[preprint,nopreprintline,12pt,3p]{elsarticle}
\usepackage[T1]{fontenc}
\usepackage[utf8]{inputenc}
\usepackage{lmodern}
\usepackage{upgreek}
\usepackage{amsmath,amssymb}
\usepackage{graphicx}
\usepackage{booktabs}
\usepackage{tabularx}
\usepackage[labelformat=parens,labelsep=space,font=small]{subcaption}
\usepackage{xcolor}
\usepackage[section]{placeins}
\usepackage[colorlinks=true,allcolors=blue]{hyperref}
\hypersetup{pdftitle={Kerr self-focusing before multiphoton depletion: a band-gap criterion for ultrafast subsurface excitation of silicon},
  pdfauthor={Roland Richter, Vladimir Kalashnikov, Irina Sorokina}}

\makeatletter
\g@addto@macro\appendix{\setcounter{figure}{0}\setcounter{table}{0}\relax
  \@addtoreset{figure}{section}\@addtoreset{table}{section}}
\newcommand{\supplement}{\clearpage
  \@removefromreset{figure}{section}\@removefromreset{table}{section}\relax
  \@removefromreset{equation}{section}\relax
  \setcounter{section}{0}\setcounter{subsection}{0}\relax
  \setcounter{figure}{0}\setcounter{table}{0}\setcounter{equation}{0}\relax
  \gdef\thesection{S\arabic{section}}\relax
  \gdef\thesubsection{S\arabic{section}.\arabic{subsection}}\relax
  \gdef\thefigure{S\arabic{figure}}\gdef\thetable{S\arabic{table}}\relax
  \gdef\theequation{S\arabic{equation}}\relax
  \gdef\theHsection{S\arabic{section}}\relax
  \gdef\theHsubsection{S\arabic{section}.\arabic{subsection}}\relax
  \gdef\theHfigure{S\arabic{figure}}\gdef\theHtable{S\arabic{table}}\relax
  \gdef\theHequation{S\arabic{equation}}\relax
  \phantomsection\pdfbookmark[1]{Supplementary Material}{supplement}\relax
  \begin{center}\Large Supplementary Material\end{center}\medskip}
\makeatother

\newcommand{\Ieng}{\ensuremath{I_{\mathrm{Kerr}}}}
\newcommand{\Idep}{\ensuremath{I_{\mathrm{MPA}}}}
\newcommand{\Ikm}{\ensuremath{\mathcal{I}_{\mathrm{KM}}}}
\newcommand{\Lkerr}{\ensuremath{L_{\mathrm{Kerr}}}}
\newcommand{\Lmpa}{\ensuremath{L_{\mathrm{MPA}}}}
\newcommand{\Lcrit}{\ensuremath{L_{\mathrm{crit}}}}
\newcommand{\taucl}{\ensuremath{\tau_{\mathrm{cl}}}}
\newcommand{\tauclr}{\ensuremath{\tau_{\mathrm{cl}}^{(n)}}}
\newcommand{\Pcr}{\ensuremath{P_{\mathrm{cr}}}}
\newcommand{\finside}{\ensuremath{f_{\mathrm{inside}}}}
\newcommand{\um}{\ensuremath{\,\upmu\mathrm{m}}}
\newcommand{\uJ}{\ensuremath{\,\upmu\mathrm{J}}}

\begin{document}
\begin{frontmatter}

\title{Kerr self-focusing before multiphoton depletion: a band-gap criterion for ultrafast subsurface excitation of silicon}

\author[ntnu,empa]{Roland Richter}
\author[ntnu]{Vladimir Kalashnikov\corref{cor1}}
\ead{vladimir.kalashnikov@ntnu.no}
\author[ntnu,atla]{Irina Sorokina}
\cortext[cor1]{Corresponding author.}
\address[ntnu]{Department of Physics, NTNU Norwegian University of Science and
               Technology, NO-7491 Trondheim, Norway}
\address[empa]{Laboratory for Advanced Materials Processing (LAMP), Swiss Federal
               Laboratories for Materials Science and Technology (Empa), Thun,
               Switzerland}
\address[atla]{ATLA Lasers AS, Trondheim, Norway}

\begin{abstract}
A laser pulse can modify a small volume inside silicon only if sufficient energy reaches
the intended depth. We investigate theoretically and numerically how wavelength and pulse
duration determine whether Kerr self-focusing can assist this process. We develop an
intensity-dependent nonlinear figure of merit (NFOM) into a criterion
that compares the Kerr phase accumulated over a prescribed interaction length with the
combined depletion by competing multiphoton channels. The preferred wavelengths follow from the band gap: they lie
at photon energies slightly above half the gap, where the Kerr coefficient remains
high as two-photon absorption vanishes. Three reported sets of silicon Kerr coefficients differ up to sevenfold but share this trend, which favors 1.95--2.15\um. The absolute values determine the interaction length, intensity and pulse duration at which Kerr refraction precedes depletion. With the two larger sets and lengths of 100--250\um, the corresponding intensity interval spans a factor of 2.1--5.1 at 1.95 and 2.15\um, compared with 1.2--1.6 at 1.55\um; with the lowest coefficients, it appears only beyond 0.36~mm. Pulse-generated carriers limit it to sub-picosecond durations. Propagation simulations show how carrier absorption and defocusing limit field concentration.
For single-pulse writing at 2.09\um\ (5~ps, $0.7\times1.1\um$ features), the higher
coefficients place Kerr focusing before multiphoton depletion, although carrier refraction counteracts it. The NFOM identifies wavelengths at which Kerr
refraction can assist subsurface writing in silicon and, through the band gap, in other semiconductors, while the confinement of energy deposition depends on the evolving field and carrier distribution.
\end{abstract}

\begin{keyword}
silicon \sep nonlinear figure of merit \sep Kerr self-focusing \sep
multiphoton absorption \sep ultrafast laser writing \sep
subsurface modification
\end{keyword}

\end{frontmatter}

\section{Introduction}
\label{sec:intro}

Can a single ultrashort pulse write a feature smaller than its vacuum wavelength
inside silicon? Nanosecond sources have enabled three-dimensional writing in Si, including
buried photonic devices and, with spatial seeding,
nanogratings~\cite{Tokel2017,Wang2025,AsgariSabet2024,Sopena2024}. For an isolated feature,
however, the extent of the modified volume in conventional nanosecond writing can exceed the
desired dimensions. Shortening the pulse raises the peak intensity at fixed fluence, but can
also move energy deposition upstream. A pulse that ionizes the material on its way to the focus
leaves less energy for the intended
site~\cite{Kononenko2012,Zavedeev2016,Chanal2017,Chambonneau2019,Xie2026}.

The choice of wavelength offers a way to reduce this loss. In an earlier study, we compared
two- and three-photon absorption regimes for bulk processing of Si~\cite{Richter2018}. The key was to tune the ultrashort pulse into the spectral
region where two-photon absorption has fallen sharply, and three-photon loss remains weak at the
writing intensity. Richter et al.\ subsequently investigated Si at 1.965, 2.09 and 2.35\um\ and
identified 2.09\um\ as particularly favorable for buried
modification~\cite{Richter2020}. The experiments used nanojoule pulses at 1.965 and
2.35\um\ and microjoule pulses at 2.09\um, so they do not isolate the wavelength effect.
Calculations for femtosecond pulses between 1.55 and 2.35\um\ predicted less surface damage at
longer wavelengths when Si is modified at small depths~\cite{Richter2021CLEO}, whereas a combined
experimental and numerical study of ZnS found no significant difference between 800 and
1000~nm~\cite{Richter2020ZnS}, both of which lie beyond the two-photon edge of this wide-gap
crystal. These studies raised a more general question. Which
property of the material selects the wavelength at which the pulse can concentrate its own field
before losing its energy?

Single-pulse writing offers a particularly direct experimental test of the wavelength
choice. A feature formed with one pulse cannot rely on a seed left by an earlier exposure at the
same site. Single pulses at 2.09\um\ have produced buried defects smaller than the vacuum
wavelength, three-dimensional structures and
waveguides~\cite{Sorokina2022OPIC,Tolstik2022CLEO}. Demesh et al.\ subsequently controlled
the shape and depth of individual modifications with single 5-ps pulses at 2.09\um, focused at a numerical aperture of 0.85 to depths of 40--280\um. They obtained features as small as $0.7\um\times1.1\um$ and assembled them into 9.8-mm-long
depressed-cladding waveguides~\cite{Demesh2026}. At 1.55\um, single 43-ps pulses focused at the same numerical aperture produced nearly spherical modifications slightly below 2\um\ in
diameter, which formed segmented waveguides~\cite{Blothe2024}. Here, single-pulse writing
refers to one exposure per site. An extended device comprises many sites.

Other routes to localization help distinguish the role of wavelength from that of focusing.
Extreme numerical aperture or tightly focused mid-infrared beams can produce femtosecond
modifications~\cite{Chanal2017,Mareev2022}, whereas matched focusing at 1.4 and 4\um\ can yield
self-limited excitation at both wavelengths~\cite{Xie2026}. In a study of 4--21-ps pulses
at 1.55\um, modification required at least 5.4~ps and a numerical aperture of
0.85~\cite{Das2020}. Compensation of aberrations improves single-shot
reproducibility~\cite{Chambonneau2021PRR}. Pulse pairs and weak preceding pulses
introduce additional routes to carrier generation~\cite{Blothe2025,Wang2020PRR}. These
differences preclude inferring the dominant optical mechanism from the final structure alone.

The wavelength affects both the tendency of a beam to self-focus and the fraction of its
energy lost before the focus. For a beam with an on-axis intensity maximum, a positive Kerr
coefficient produces a focusing index profile. Multiphoton absorption (MPA) depletes the pulse
and generates carriers. In Si, the carriers absorb energy and lower the refractive index most
strongly near the axis, defocusing the trailing field~\cite{Kononenko2012,Kononenko2016}. Thus the
useful spectral region is where a large positive Kerr response coincides with weak multiphoton
loss at the relevant intensity. Its location depends on the band gap through the dispersion of
refraction and the thresholds of the absorption
channels~\cite{Wang2013,Gai2013,VanStryland1985,SheikBahae1990}. These relations are more general than the coefficients themselves. Reported Kerr coefficients of Si near 2\um\ differ by up to a factor of seven~\cite{Wang2013,Lin2007APL,Bristow2007}. The decrease in two-photon absorption toward half the band gap and the maximum of the Kerr coefficient near this edge are, however, connected by the Kramers--Kronig relations and occur in semiconductors with very different gaps~\cite{SheikBahae1990,Bristow2007}. We therefore derive the spectral preference from the band gap and use the absolute coefficients only to estimate the corresponding lengths, intensities and pulse durations.

The dependence on the band gap suggests a comparison between materials. Chambonneau et
al.\ measured filamentation in Si, Ge, InP and GaAs at 1.96\um~\cite{Chambonneau2026}. At this
wavelength, two photons can bridge the band gap in Si and Ge, whereas InP and GaAs require three.
The same laser thus probes different absorption regimes in different crystals. Scaling the photon
energy to the band gap provides a natural basis for comparing
them~\cite{Chambonneau2026,Chambonneau2026ch}. Here we ask a more specific question for Si. At
what intensity and over what distance can Kerr refraction reshape the pulse before multiphoton
losses deplete it?

Maximizing the Kerr coefficient alone overlooks the energy absorbed before the focus.
Minimizing two-photon absorption alone overlooks the growing contribution of three-photon
absorption at high intensity. The nonlinear figure of merit (NFOM) compares refraction with
absorption~\cite{Mizrahi1989,Wang2013,Gai2013,Husko2013}. In our earlier work we generalized it to
simultaneous absorption orders~\cite{Richter2022arXiv}. Here we evaluate that intensity-dependent
NFOM at the intensity required for one radian of Kerr phase over a prescribed length. This choice
links the measured coefficients to the available propagation distance.
Closest to the present analysis, Chambonneau et al.\ described the
nonlinear focal shift in Si with a model that includes Kerr focusing and multiphoton absorption
and used it to optimize semiconductor--metal welding~\cite{Chambonneau2021LPR}.
Our criterion restates the established comparison of Kerr phase with nonlinear
loss~\cite{Mizrahi1989,Gai2013}; the new elements are its explicit dependence on the interaction
length, the separate contribution of each absorption order, its mapping onto a Gaussian focus and the carrier
terms. The pulse duration also changes how much energy reaches the focal volume~\cite{Mareev2020}. We
therefore quantify how carriers generated during the pulse restrict the duration over which
Kerr focusing can prevail.

The criterion assumes a constant intensity, but the optical field evolves as it approaches the focus. Kerr refraction follows the
instantaneous intensity, whereas the carrier density depends on the preceding part of the pulse.
Strong spatial gradients near the focus also limit the validity of the paraxial
approximation~\cite{Kononenko2012,Kononenko2016,Fibich1996,Fedorov2016}. Unidirectional pulse
propagation equations (UPPE) efficiently describe broadband dispersion and wavelength-dependent
absorption~\cite{Kolesik2002,Couairon2011,Couairon2015}. The nonlinear Helmholtz equation retains
the second longitudinal derivative and resolves nonparaxial
reshaping~\cite{Fibich1996,Baruch2008}.

Section~\ref{sec:theory} formulates the criterion: at the intensity needed to accumulate
one radian of Kerr phase, the multiphoton depletion length must at least equal the interaction
length. It also derives the contribution of each absorption order, maps the condition onto a
Gaussian focus and estimates how carrier absorption and refraction restrict the pulse duration.
Section~\ref{sec:Si} evaluates the resulting NFOM criterion with three
published sets of Si Kerr coefficients and separates the results that follow from the band gap from those that depend on the absolute values. Sections~\ref{sec:models} and~\ref{sec:propagation} examine
the optical signatures of this competition using earlier UPPE and nonparaxial Helmholtz
finite-element (NHE--FEM) calculations~\cite{Richter2026pre}. These calculations illustrate how
focusing and carrier feedback alter the field under specific conditions; they were not
designed as controlled tests of the criterion. Section~\ref{sec:discussion} relates the
predictions to single-pulse writing and to other semiconductors, and identifies the measurements needed to distinguish a compact
excitation from a permanent modification. For wavelength selection, the analysis reduces to
one material condition: Kerr refraction must outweigh multiphoton loss at the intensity at which it
becomes effective.

\section{When does Kerr refraction precede multiphoton depletion?}
\label{sec:theory}

\subsection{The intensity-dependent nonlinear figure of merit}
\label{sec:lengths}

Let $I$ be the optical intensity inside the material and $\lambda$ be the vacuum
wavelength. At fixed wavelength, take a positive Kerr coefficient $n_2$ and
nonnegative $K$-photon absorption coefficients $\beta_K$, so that
\begin{equation}
\label{eq:mpa}
\left.\frac{dI}{dz}\right|_{\rm MPA}=-\sum_{K\ge2}\beta_K I^K ,
\end{equation}
with $\beta_2$, $\beta_3$, $\beta_4$ in m\,W$^{-1}$, m$^3$\,W$^{-2}$ and
m$^5$\,W$^{-3}$, respectively. Such perturbative coefficients presuppose multiphoton rather than
tunneling excitation, i.e.\ a Keldysh parameter above unity~\cite{Keldysh1965}
(Section~\ref{sec:inputs} checks this for Si). With $a\equiv2\pi n_2/\lambda$, the Kerr and multiphoton-depletion
lengths are
\begin{equation}
\label{eq:lengths}
\Lkerr=\frac{1}{aI},\qquad \Lmpa=\frac{1}{\sum_K\beta_K I^{K-1}} .
\end{equation}
$\Lkerr$ is the distance over which a constant intensity accumulates one radian of
Kerr phase. $\Lmpa$ is the
distance over which multiphoton absorption, at its initial rate, would remove an
intensity equal to $I$ itself. The NFOM, written to retain every energetically allowed absorption order,
\begin{equation}
\label{eq:nfom}
\mathrm{NFOM}(I)=\frac{n_2}{\lambda\sum_K\beta_K I^{K-2}},
\qquad
\frac{\Lmpa}{\Lkerr}=2\pi\,\mathrm{NFOM}(I),
\end{equation}
is therefore, apart from the factor $2\pi$, the ratio of the two lengths at a given intensity.

\begin{figure}[!htbp]
\centering
\includegraphics[width=0.86\linewidth,trim=0 219.5 0 0,clip]{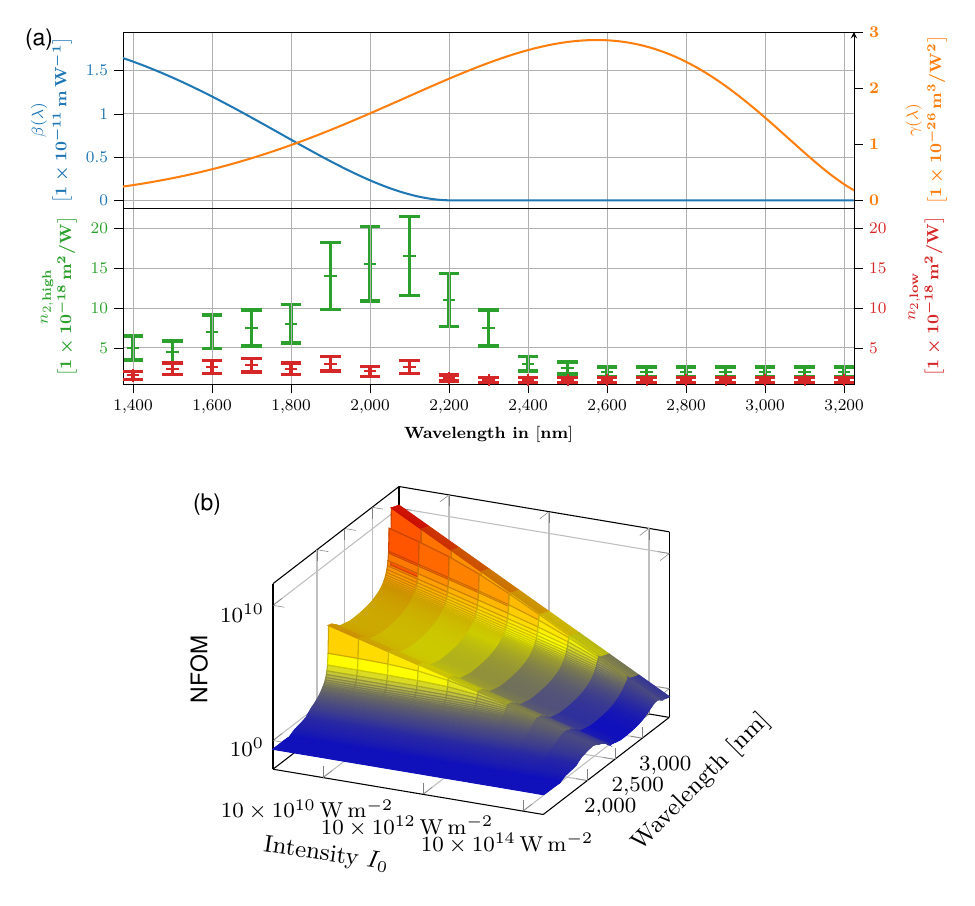}\\[2pt]
\includegraphics[width=0.505\linewidth]{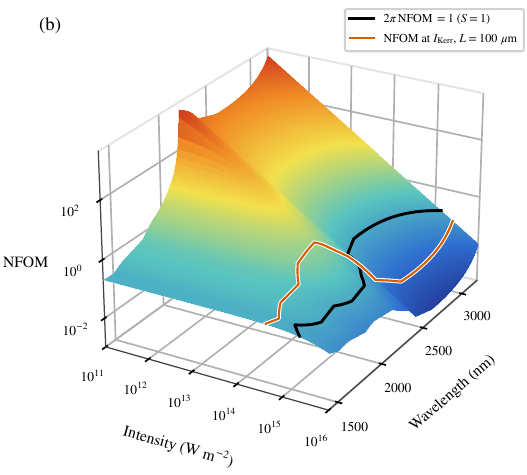}\hfill
\includegraphics[width=0.485\linewidth]{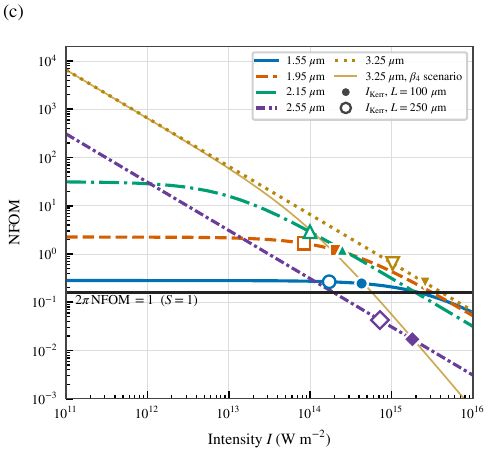}
\caption{Nonlinear response of Si. (a) Upper panel: two-photon coefficient
$\beta_2$ (labeled $\beta$) and three-photon coefficient $\beta_3$ (labeled
$\gamma$), after Refs.~\cite{Bristow2007,Pearl2008}. Lower panel: two reported sets of $n_2$, after Wang et al.~\cite{Wang2013} (higher) and Lin
et al.~\cite{Lin2007APL} (lower), as compiled in
Ref.~\cite{Richter2022arXiv}. Table~\ref{tab:inputs} lists the values used, and Fig.~\ref{fig:datasets} adds a third set. The
three-photon curve below 2.3\um\ is extrapolated beyond the range measured in
Ref.~\cite{Pearl2008}. (b) $\mathrm{NFOM}(\lambda,I)$ of Eq.~(\ref{eq:nfom}) computed
from the curves of panel (a) and the higher $n_2$ values (linear interpolation between
the marker centers), without four-photon absorption. The black contour is
$2\pi\,\mathrm{NFOM}=1$, i.e.\ $S=1$ (Section~\ref{sec:budget}); the orange line follows
the NFOM at the intensity \Ieng\ for $L=100\um$, so $\Ikm$ (Section~\ref{sec:budget}) exists where
it lies on the high-NFOM side of the contour. The surface ends at 3.2\um, where the
three-photon curve is still about three times the value adopted at 3.25\um. The 3.25-$\upmu$m case of Table~\ref{tab:intervals} therefore lies outside the surface.
(c) $\mathrm{NFOM}(I)$ for the adopted coefficients of Table~\ref{tab:inputs}
(four-photon absorption omitted) and, thin line, for 3.25\um\ with the four-photon coefficient $\beta_4=10^{-41}$~m$^5$\,W$^{-3}$. The horizontal line marks $S=1$. Filled
and open markers give the NFOM at \Ieng\ for $L=100$ and $250\um$, so a marker above
the line denotes a nonempty $\Ikm$.}
\label{fig:nfom}
\end{figure}

Figure~\ref{fig:nfom} shows the resulting NFOM. The
surface in panel (b), computed from the continuous two- and three-photon coefficients
and the higher $n_2$ values of panel (a), has a first ridge just below the nominal
two-photon edge, where $\beta_2$ has nearly vanished while $n_2$ is still large; it
reaches $2\times10^3$ at $10^{11}$~W\,m$^{-2}$ near 2.2\um. As the intensity rises, the
$\beta_3I$ term grows, and the ridge flattens. A second rise appears toward 3.2\um,
where $\beta_3$ falls steeply toward the three-photon edge. Section~\ref{sec:tolerance}
shows that this second rise is sensitive to four-photon absorption. Panel (c) gives the same quantity as
curves at the five wavelengths used below, with the adopted coefficients of
Table~\ref{tab:inputs}. For photon energies above half the band gap, where two-photon absorption is
energetically allowed, the NFOM is nearly constant at low intensity and decreases once
the three-photon term $\beta_3I$ becomes comparable with $\beta_2$. At longer
wavelengths, where two-photon absorption is forbidden, $\mathrm{NFOM}\propto1/I$. The curves therefore cross: the
NFOM rises monotonically with wavelength at $10^{11}$~W\,m$^{-2}$, but no longer at $10^{13}$~W\,m$^{-2}$. The NFOM is thus not a material constant but a function of the intensity
at which it is evaluated. The next subsection specifies this intensity, which is marked by the orange line
in panel (b) and by the markers in panel (c).

\subsection{From the NFOM to an intensity interval at a prescribed interaction length}
\label{sec:budget}

The ratio of the two lengths must be complemented by a third length, the distance $L$ over
which the pulse propagates before it reaches the target depth. Over that distance Kerr refraction can reshape
the field when its phase $\mathcal K(I)=L/\Lkerr=aIL$ reaches unity, while the depletion estimate $\mathcal A(I)=L/\Lmpa$, based on the initial absorption rate, stays below unity.
Requiring both, $\Lkerr\le L\le\Lmpa$, defines an intensity interval, $\Ikm$, in
which Kerr refraction acts over $L$ before multiphoton absorption depletes the pulse. Its endpoints
are the intensity \Ieng, at which $\Lkerr=L$, and the depletion intensity
\Idep, at which $\Lmpa=L$:
\begin{equation}
\label{eq:endpoints}
\Ieng=\frac{1}{aL},\qquad
L\left(\beta_2\Idep+\beta_3\Idep^2+\beta_4\Idep^3\right)=1,
\end{equation}
and the multiplicative width of $\Ikm$ is
\begin{equation}
\label{eq:R}
R\equiv\Idep/\Ieng ,
\end{equation}
so that $R>1$ gives a nonempty $\Ikm$, $R=1$ a single point, and $R<1$ no overlap (an
empty $\Ikm$).
The condition $\mathcal A\le1$ limits the initial depletion rate, not the transmitted
fraction: if two-photon absorption is the only loss, a plane wave at this endpoint has
already lost half its intensity, $I_1=I_0/(1+\beta_2I_0L)=I_0/2$. Because $\mathcal A$ grows monotonically
with $I$, $\Ikm$ exists precisely when the depletion estimate at \Ieng, $S\equiv\mathcal A(\Ieng)$, does not exceed unity:
\begin{equation}
\label{eq:S}
S\equiv\frac{\beta_2}{a}+\frac{\beta_3}{a^2L}+\frac{\beta_4}{a^3L^2}\le1 .
\end{equation}
Each absorption channel contributes a nonnegative term to this depletion parameter; for general order
the term is $\beta_K/(a^{K-1}L^{K-2})$. Comparing with Eq.~(\ref{eq:nfom}) shows that
the depletion parameter is the inverse figure of merit evaluated at \Ieng,
\begin{equation}
\label{eq:SNFOM}
S=\frac{1}{2\pi\,\mathrm{NFOM}(\Ieng)} ,
\end{equation}
so $\Ikm$ exists if and only if $2\pi\,\mathrm{NFOM}\ge1$ at the intensity where
Kerr refraction becomes effective over $L$. In Fig.~\ref{fig:nfom} this corresponds to the part of the orange line on the high-NFOM side of
the black contour in panel (b) and to the markers above the horizontal line in panel (c).
We call this condition the NFOM criterion. The width of $\Ikm$ follows from the same function at
the upper endpoint, $R=2\pi\,\mathrm{NFOM}(\Idep)$: the NFOM at \Ieng\ determines whether $\Ikm$ exists,
and the NFOM at \Idep\ how wide it is. Equation~(\ref{eq:S}) is thus
an algebraic restatement of the established comparison of Kerr phase with nonlinear
loss~\cite{Mizrahi1989,Gai2013}. Its explicit form adds the dependence on $L$ and the
separate contribution of each absorption channel.

Writing $s_2\equiv\beta_2/a$, $\ell_3\equiv\beta_3/a^2$ and
$\ell_4\equiv(\beta_4/a^3)^{1/2}$, the depletion parameter becomes
$S=s_2+\ell_3/L+(\ell_4/L)^2$. The two-photon contribution $s_2$ is dimensionless and $L$-independent; the higher-order channels define intrinsic material lengths
that the interaction length must exceed. Solving $S=1$ gives the critical length
\begin{equation}
\label{eq:Lcrit}
\Lcrit=\frac{\ell_3+\sqrt{\ell_3^2+4(1-s_2)\ell_4^2}}{2(1-s_2)},
\qquad s_2<1,
\end{equation}
above which $\Ikm$ exists. For $s_2>1$ it is empty at any $L$. At $s_2=1$, it
reduces to a single point ($R=1$) at every $L$ if no higher-order MPA is
present, and does not exist otherwise. A single dominant MPA channel of order $K$ gives
$R\propto L^{(K-2)/(K-1)}$, which is independent of $L$ only for two-photon
absorption (\ref{app:analytic}).

The condition $S\le1$ is necessary and sufficient for a nonempty $\Ikm$ as defined above. The one-radian phase and the unit
depletion estimate are conventions, not thresholds for breakdown or modification. It
has not been shown to be necessary for a focused beam to accumulate a substantial Kerr phase or for the excitation to be localized: geometric focusing and prepared carriers are
alternative routes (Sections~\ref{sec:gaussSi} and~\ref{sec:control}), and
Section~\ref{sec:depletion} shows that even within the plane-wave model $R=1$ is not a
strict phase threshold. We therefore use $S$ as a measure of multiphoton depletion at the intensity that gives one radian of Kerr phase. $L$ is a prescribed length for a beam of constant area, not a length extracted from a beam calculation.
Section~\ref{sec:gaussian} relates it to a Gaussian focus.

\subsection{Multiphoton depletion limits the attainable Kerr phase}
\label{sec:depletion}

Both lengths in the definition of $\Ikm$ assume an intensity that stays constant over
$L$. We test this definition with a plane-wave model, that is, one temporal slice of the pulse with fixed
transverse area and without
diffraction, dispersion or carrier feedback. With
$p(I)=\beta_2+\beta_3I+\beta_4I^2$,
\begin{equation}
\label{eq:slice}
\frac{dI}{dz}=-I^2p(I),\qquad \frac{d\Phi}{dz}=aI ,
\end{equation}
and for input and output intensities $I_0$ and $I_1$ separation of variables gives
the exact quadratures
\begin{equation}
\label{eq:quad}
L=\int_{I_1}^{I_0}\frac{dI}{I^2p(I)},\qquad
\Phi(L)=a\int_{I_1}^{I_0}\frac{dI}{I\,p(I)} .
\end{equation}
With two-photon absorption alone,
$\Phi(L)=(a/\beta_2)\ln(1+\beta_2I_0L)$, which grows logarithmically without bound. Any single MPA channel with $K>2$ instead limits the accumulated phase to a finite value as
$I_0\to\infty$,
\begin{equation}
\label{eq:ceiling}
\Phi_\infty=\frac{(K-1)^{(K-2)/(K-1)}}{K-2}\;a\,\beta_K^{-1/(K-1)}L^{(K-2)/(K-1)} ,
\end{equation}
which for pure three-photon absorption is $\Phi_\infty=\sqrt2\,R$. Additional
MPA channels only lower $I(z)$ and hence the phase. The phase approaches
$\Phi_\infty$ asymptotically: once a higher-order channel dominates, raising the input
intensity adds progressively less Kerr phase. The boundary $R=1$ is
therefore not an absolute phase threshold: for pure
three-photon absorption, $1/\sqrt2<R<1$ still allows one radian at large input
intensity, with heavy depletion. The same quadrature limits the intensity that can be
delivered through $L$: as $I_0\to\infty$, a single channel of order $K$ transmits at
most $I_1=[(K-1)\beta_KL]^{-1/(K-1)}$, which is \Idep\ for $K=2$ and $\Idep/\sqrt2$ for
$K=3$. Multiphoton absorption alone thus limits the delivered intensity near the upper
end of $\Ikm$ for any input intensity.

\subsection{Band-gap scaling and the spectral position of the NFOM maximum}
\label{sec:gap}

$K$-photon interband absorption requires $K\hbar\omega\gtrsim E_g$. In the reduced
coordinate
\begin{equation}
\label{eq:x}
x\equiv\frac{E_g}{\hbar\omega}=\frac{\lambda E_g}{hc},
\qquad K_{\min}=\lceil x\rceil ,
\end{equation}
the integers mark nominal changes in the minimum photon order. In indirect-gap Si, a phonon
can supply or remove the crystal momentum needed to connect the valence- and conduction-band
extrema. Energy conservation places the idealized two-photon thresholds at
$2\hbar\omega=E_g+\hbar\Omega$ for phonon emission and $2\hbar\omega=E_g-\hbar\Omega$ for phonon
absorption, where $\Omega$ is the phonon angular frequency~\cite{Cheng2011}. Several phonon
branches contribute. The half-gap energy is therefore a reference for the absorption edge,
not a sharp threshold. These threshold conditions alone do not locate the maximum of the
dispersive Kerr response.

Beyond deciding which absorption orders are energetically allowed, the band gap also
sets the strength of the nonlinear coefficients. In the two-band model of direct-gap
semiconductors~\cite{VanStryland1985,SheikBahae1990}, with $\beta_2$ defined by
$dI/dz=-\beta_2I^2$ and $n_2$ by $\Delta n=n_2I$,
$\beta_2\propto F_2(2\hbar\omega/E_g)/(n_0^2E_g^3)$ and
$n_2\propto G_2(\hbar\omega/E_g)/(n_0^2E_g^4)$. Here $F_2(y)=(y-1)^{3/2}/y^5$ for
$y>1$ and zero otherwise, and $G_2$ is the dispersion function of $n_2$, related to
the two-photon spectrum by a Kramers--Kronig integral~\cite{SheikBahae1990}. The two prefactors share their dependence on the refractive index and on the Kane
energy $E_p$, which measures the interband coupling, so the two-photon contribution to the
depletion parameter depends on the material only through $x$:
\begin{equation}
\label{eq:s2scaling}
s_2=\frac{\beta_2}{a}=C\,x\,\frac{F_2(2/x)}{G_2(1/x)},
\end{equation}
where $C$ is a positive constant common to all materials described by the model.
Only one property of Eq.~(\ref{eq:s2scaling}) is used here: $F_2$ vanishes at the
two-photon edge, as $(2/x-1)^{3/2}$ for $x\to2$, while $G_2$ is positive and close to
its maximum there~\cite{SheikBahae1990}, so $s_2\to0$ at the edge in every material
described by the model. This is the band-gap origin of the
first ridge in Fig.~\ref{fig:nfom}(b) and of a favorable region near $x\approx2$.
The indirect gap of Si changes the form of $F_2$ but not this property. For phonon-assisted transitions, with phonon energies neglected against $E_g$, $F_2(y)$ is replaced by a sum of terms $F_2^{(n)}(y)\propto(y-1)^{n+2}/y^5$, where $n=0$, 1 and 2 denote allowed--allowed, allowed--forbidden and forbidden--forbidden transitions~\cite{Garcia2006,Bristow2007}. Two-photon absorption then decreases toward the edge even faster than in a direct-gap crystal, as $(2/x-1)^2$ or a higher power. With a single fitted constant, this function describes the two-photon spectrum of Si measured between 0.85 and 2.2\um. Its Kramers--Kronig transform approximately reproduces the measured wavelength of the Kerr maximum but underestimates its magnitude by a factor of several~\cite{Bristow2007}. The band gap thus fixes the spectral positions, whereas the absolute values must be measured. The coefficients used here follow this trend: between 1.55 and 2.15\um\ $\beta_2$
falls by a factor of 65 while $n_2$ rises by a factor of 2.4
(Table~\ref{tab:inputs}, higher data set).

\begin{figure}[!htb]
\centering
\includegraphics[width=\linewidth]{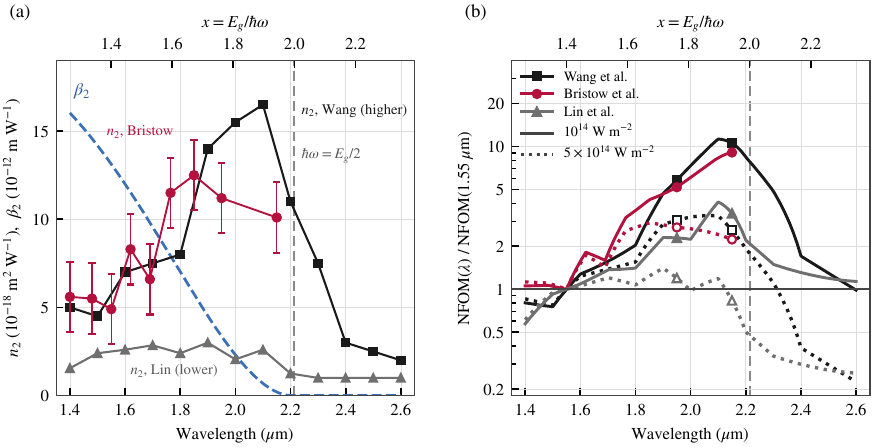}
\caption{Band-gap trend and absolute values of the Kerr coefficient of Si. (a) $n_2$ from three measurements: Wang et
al.~\cite{Wang2013} and Lin et al.~\cite{Lin2007APL}, as compiled in Ref.~\cite{Richter2022arXiv}, and Bristow et
al.~\cite{Bristow2007}, read from Fig.~3 of that article with its error bars. The dashed curve is the $\beta_2$ spectrum used
here. (b) NFOM of Eq.~(\ref{eq:nfom}) relative to its value at 1.55\um\ for the same data set and intensity, with the $\beta_2$ and
$\beta_3$ spectra of Fig.~\ref{fig:nfom}(a) and linear interpolation of $n_2$ between the data points; markers denote 1.95 and 2.15\um. A factor
common to all wavelengths in $n_2$ cancels from this ratio. The vertical line marks half the band gap, 2.21\um; the upper axes give
$x=E_g/\hbar\omega$.}
\label{fig:datasets}
\end{figure}

For Si, the maxima of the absorption coefficients, the Kerr coefficient and the NFOM occur at
distinct wavelengths. Bristow et al.\ measured a broad two-photon absorption maximum near the
indirect gap and a Kerr maximum at 1.80\um~\cite{Bristow2007}. In the data of Wang et al.~\cite{Wang2013} and Lin et al.~\cite{Lin2007APL} the Kerr maximum lies near 2.1 and 1.9\um\ (Fig.~\ref{fig:datasets}(a)). The three maxima differ in height by up to a factor of 5.5, but all of them fall at $x=1.6$--1.9, on the high-energy side of half the band gap; the two-band model places the maximum at $x\simeq1.9$.
Pearl et al.\ found a three-photon maximum at 2.70\um\ for polarization along
[001]~\cite{Pearl2008}. The favorable region for Kerr refraction lies between these broad
absorption peaks. Its position depends on the relative strengths of the two channels at the
intensity of interest. At low intensity the NFOM maximum lies near 2.2\um\
(Fig.~\ref{fig:nfom}(b)). At the intensities of $\Ikm$, where three-photon absorption adds to the loss,
it shifts toward shorter wavelengths: above $3.2\times10^{14}$~W\,m$^{-2}$ the NFOM is larger at 1.95
than at 2.15\um\ (Section~\ref{sec:intervals}). The three-photon coefficient below 2.30\um\ in Fig.~\ref{fig:nfom}(a) is
extrapolated from the data of Ref.~\cite{Pearl2008}, which adds uncertainty in this region.

The ranking of the wavelengths does not require absolute values. At a given intensity, a factor common to all wavelengths in $n_2$, or in all absorption coefficients, cancels from the ratio of two NFOM values (Eq.~(\ref{eq:nfom})). The ranking therefore depends only on the spectral shape of the coefficients, which is governed by the band gap. The absolute values determine \Ieng, \Lcrit\ and the limiting pulse durations, that is, the intensity, the interaction length and the pulse duration for which the spectral advantage can be used. Figure~\ref{fig:datasets}(b) shows this distinction for the three data sets. At $10^{14}$~W\,m$^{-2}$ the NFOM increases toward the two-photon edge in each of them and at 1.95 and 2.15\um\ is 2.3--5.8 and 3.4--11 times its value at 1.55\um. At $5\times10^{14}$~W\,m$^{-2}$, where three-photon absorption adds to the loss, the preference shifts toward shorter wavelengths in all three. The advantage is smallest for the data of Lin et al., whose spectrum is the flattest: at this intensity it is reduced to a factor of 1.2 at 1.95\um\ and lost at 2.15\um.

For a gap of 1.12~eV, half the gap corresponds to 2.21\um. At 2.09\um\ the photon energy is
0.593~eV, about 33~meV above half the gap. This difference only locates the demonstrated
writing wavelength relative to a nominal threshold; it does not identify a particular phonon-assisted
transition. The criterion does not depend on this distance from the threshold: in
Eq.~(\ref{eq:nfom}), the relevant loss per unit length is the sum $\beta_2I+\beta_3I^2$ for these two
channels, compared with the Kerr phase per unit length.

\subsection{Pulse duration: peak intensity and carrier accumulation}
\label{sec:duration}

The pulse duration has two effects. First, for a Gaussian pulse of intensity full width at half
maximum (FWHM) $\tau$ and internal fluence $F$, the peak intensity is
$I\simeq0.94F/\tau$, so at fixed fluence the duration determines whether the peak intensity lies
below, within or above $\Ikm$. Second, carriers generated during the pulse absorb
and refract its later part. Each $K$-photon absorption event removes the energy $K\hbar\omega$ from the field and
creates one electron--hole pair, so the carrier density grows during the pulse at the
rate $d\rho/dt=\sum_K\beta_KI^K/(K\hbar\omega)$. We assume that the carriers live much
longer than the pulse, neglect impact ionization, and evaluate the density at the peak
of an undeformed Gaussian pulse. The free-carrier absorption $\sigma\rho I$, with
cross-section $\sigma$, is then one order higher in intensity than the absorption that
generated the carriers: carriers produced by $K$-photon absorption act as an additional
$(K+1)$-photon absorption, with the effective coefficient
\begin{equation}
\label{eq:effective}
\beta_{K+1}^{\rm eff}=\beta_{K+1}+\frac{\sigma\kappa_K\beta_K}{K\hbar\omega}\,\tau,
\qquad
\kappa_K=\frac{1}{2}\sqrt{\frac{\pi}{4K\ln2}} ,
\end{equation}
where $\kappa_K\tau$ is the effective time over which $K$-photon generation acts before
the pulse peak ($\kappa_2=0.376$, $\kappa_3=0.307$).
This is the known effective higher-order nonlinearity of two-photon-generated
carriers~\cite{Said1992}, here retained for every order. It accounts for the carrier density accumulated up to the pulse peak. Effective coefficients that grow linearly with duration
and exceed low-intensity values by orders of magnitude have recently been extracted
from filamentation in Si, Ge, InP and GaAs~\cite{Chambonneau2026}. Those coefficients are fitted to propagation data and include all carrier effects, so they are not identical to the microscopic
$(K+1)$-order term of Eq.~(\ref{eq:effective}), but absorption by pulse-generated carriers leads to the same kind of duration dependence. With
Eq.~(\ref{eq:effective}), the depletion parameter becomes linear in duration, $S(\tau)=S_0+\tau/\tau_S$,
with
\begin{equation}
\label{eq:tauS}
\frac{1}{\tau_S}=\sigma\left[\frac{\kappa_2\beta_2}{2\hbar\omega\,a^2L}
+\frac{\kappa_3\beta_3}{3\hbar\omega\,a^3L^2}\right]
\end{equation}
for $\beta_4=0$. For $S_0<1$, $\Ikm$ disappears, with free-carrier absorption alone, above the \textit{limiting duration}
\begin{equation}
\label{eq:taumax}
\taucl=(1-S_0)\,\tau_S.
\end{equation}
For $S_0\ge1$, $\Ikm$ is empty even for $\tau\to0$, and no positive limiting
duration exists. Near the two-photon edge, $\beta_2\to0$ removes both the two-photon contribution of
$S_0$ and the dominant source of carriers, so $\Ikm$ persists up to much longer durations.

The carriers also reduce the refractive index (free-carrier refraction,
$\Delta n_{\rm fc}(\rho)<0$). Since the Kerr effect raises the index by $n_2I$, the net
nonlinear index change is $n_2I-|\Delta n_{\rm fc}|$: the carriers cancel part of the
Kerr phase and, being densest on the beam axis, act as a diverging lens. Adding this
effect to the same local estimate replaces the two conditions of
Section~\ref{sec:budget} by
\begin{equation}
\label{eq:refr}
\frac{2\pi L}{\lambda}\Big[n_2I-\big|\Delta n_{\rm fc}\big(\rho(I,\tau)\big)\big|\Big]\ge1,
\qquad
L\Big[\sum_K\beta_KI^{K-1}+\sigma\rho(I,\tau)\Big]\le1,
\end{equation}
where $\rho(I,\tau)=\sum_K\kappa_K\beta_KI^K\tau/(K\hbar\omega)$ is the peak-time density.
We define the refraction-inclusive limiting duration \tauclr\ as the shortest duration
at which no intensity satisfies both conditions. Equation~(\ref{eq:refr}) need not keep
the simple form of $\Ikm$ in Eq.~(\ref{eq:endpoints}), because the net phase is no
longer monotonic in $I$. Solving it requires a specified carrier-refraction model, here
the empirical relation of Soref and Bennett (Section~\ref{sec:inputs}), and it does not
replace the propagation analysis.

Both \taucl\ and \tauclr\ are local estimates for the prescribed, undeformed pulse.
Because impact ionization is neglected, they overestimate the limits for that pulse, but they are not
rigorous upper bounds for a coupled beam that can change its shape, intensity, and
excitation history. The peak-time density and the Gaussian shape fix $\kappa_K$. Other
conventions change the limiting durations by factors of order unity but not the ratio
between wavelengths. \ref{app:carriers} gives the derivation.

\subsection{From a constant-area length to a focused beam}
\label{sec:gaussian}

The interaction length $L$ is defined for a beam of constant area, whereas the intensity of a focused beam varies strongly along the axis, and no single length reproduces every nonlinear integral of
such a profile. For an undistorted Gaussian beam that propagates from $z=-\infty$ to the
focal plane, with on-axis intensity $I(z)=I_0/[1+(z/z_R)^2]$, the phase and depletion
estimates become
\begin{equation}
\label{eq:gaussint}
\Phi=\int_{-\infty}^{0}aI\,dz,\qquad
\mathcal A=\int_{-\infty}^{0}\sum_K\beta_KI^{K-1}\,dz .
\end{equation}
Choosing $I_0$ such that $\Phi=1$ and evaluating $\mathcal A$ gives the Gaussian-focus depletion parameter
\begin{equation}
\label{eq:SG}
S_G=s_2+\frac{\ell_3}{\pi z_R}+\frac{3\ell_4^2}{2\pi^2z_R^2} .
\end{equation}
The two-photon contribution is unchanged, and the three-photon one equals that of
Eq.~(\ref{eq:S}) with $L=\pi z_R$. The four-photon contribution corresponds to
$L=\pi z_R(2/3)^{1/2}$. The nominal lengths $L=100$ and $250\um$ thus correspond to
Rayleigh ranges of 32 and $80\um$ for the three-photon term. The Kerr phase reaches $\Phi=1$ at $P=0.34\,\Pcr$ at every wavelength (\ref{app:gauss}), consistent with the power
scale of self-focusing~\cite{FibichGaeta2000}. Equation~(\ref{eq:SG}) holds only until
Kerr refraction distorts the focus. It relates the constant-area length $L$ to a
reference field.

\section{Evaluating the NFOM criterion in silicon}
\label{sec:Si}

\subsection{Inputs}
\label{sec:inputs}

Table~\ref{tab:inputs} lists the Si coefficient set used. It was compiled in
Ref.~\cite{Richter2022arXiv} and underlies the propagation calculations of
Section~\ref{sec:propagation}: $\beta_2$ is taken from the spectrum fitted by Bristow et al.~\cite{Bristow2007} with the indirect-gap function of Section~\ref{sec:gap},
$\beta_3$ from Pearl et al.~\cite{Pearl2008}, the four-photon coefficient of the
3.25-$\upmu$m scenario from Gai et al.~\cite{Gai2013}, and the higher and lower $n_2$ values from Wang et al.~\cite{Wang2013} and Lin et al.~\cite{Lin2007APL},
respectively. The higher values interpolate the marker centers of the upper data
in Fig.~\ref{fig:nfom}(a) linearly, and the lower values are obtained in the same
way from the lower data. The latter lie about two times lower at 1.55, 2.55 and 3.25\um\ and
six to seven times lower at 1.95--2.15\um. Both measurements used p-doped samples, with dopant concentrations of about
$1\times10^{21}$ and $6.7\times10^{20}$~m$^{-3}$ (resistivities of about 13.5 and
20~$\Omega$\,cm)~\cite{Richter2022arXiv}. Reference~\cite{Richter2022arXiv} attributed the
difference in $n_2$ to this difference in doping. Because a change in dopant concentration
of less than a factor of two is unlikely to change $n_2$ by a factor of six to seven, we do
not interpret the two data sets as a doping dependence and treat them as two scenarios, called below the
higher and the lower Kerr coefficients. A third data set is that of Bristow et al.~\cite{Bristow2007}, who measured $n_2$ and $\beta_2$ up to 2.2\um\ on one sample of intrinsic Si with 200-fs pulses. Their $n_2$ is 15--27\% below the higher values and 2--5 times above the lower ones (Table~\ref{tab:inputs}). This independent measurement supports the higher set, which remains the baseline because the propagation calculations use it. We use
$E_g=1.12$~eV~\cite{SzeNg2007}.

For free-carrier absorption, the analytical estimates use the empirical cross-section
$\sigma=1.45\times10^{-21}\,(\lambda/1.55\um)^2$~m$^2$, the standard Si
value~\cite{Lin2007OE} derived from the relations of Soref and
Bennett~\cite{SorefBennett1987}; the $\lambda^2$ extrapolation into the mid-infrared
is approximate~\cite{Nedeljkovic2011}, and $\taucl\propto1/\sigma$. Carrier refraction
in Eq.~(\ref{eq:refr}) uses the Soref--Bennett relation at 1.55\um,
$|\Delta n_{\rm fc}|=8.8\times10^{-22}\rho+8.5\times10^{-18}\rho^{0.8}$, an empirical
fit in which $\rho$ is expressed in cm$^{-3}$ ($1~\mathrm{cm^{-3}}=10^{6}~\mathrm{m^{-3}}$),
for equal electron and hole densities~\cite{SorefBennett1987}, scaled as
$\lambda^2$. The propagation models instead use the Drude cross-section $\sigma_c$ of
Eq.~(\ref{eq:drudecross}), with collision time $\tau_c=3.5$~fs and optical carrier mass
$m_{\rm eff}=0.15\,m_e$. At 1.55\um\ this gives $\sigma_c=3.7\times10^{-21}$~m$^2$,
2.6 times the empirical $\sigma$, and the ratio decreases only to 2.2 at 3.25\um. The
propagation calculations therefore contain stronger free-carrier absorption per carrier
than the analytical estimates: with $\sigma_c$ in place of $\sigma$, the absorption-only
limiting durations of Table~\ref{tab:duration} would be about 2.5 times shorter, while
their ratio between wavelengths would change by less than 15\%.

For a reduced carrier mass between 0.15 and 0.5 electron masses, the Keldysh
parameter~\cite{Keldysh1965} at $10^{15}$~W\,m$^{-2}$ is 2.6--4.7 at 1.55\um, 1.8--3.3
at 2.15\um\ and 1.2--2.2 at 3.25\um, and it falls to 0.5--2 at
$5\times10^{15}$~W\,m$^{-2}$, the peak intensity of the propagation calculations. A Keldysh
parameter of order unity does not by itself guarantee a perturbative $I^K$ rate. The
multiphoton description is therefore plausible at the intensities of $\Ikm$ at 1.95 and 2.15\um, but quantitative statements at 3.25\um, where \Ieng\ exceeds
$10^{15}$~W\,m$^{-2}$, and at the highest propagation intensities would require a test
with a nonperturbative excitation rate.

\begin{table}[!htbp]
\caption{Adopted Si inputs, with the reduced coordinate $x=E_g/\hbar\omega$ and
the lowest energetically allowed order $K_{\min}$. $n_2$ is given for the higher data set
used in the baseline and for the lower data set of Fig.~\ref{fig:nfom}(a), and as read from Fig.~3 of Ref.~\cite{Bristow2007} (error bars $\pm2\times10^{-18}$~m$^2$\,W$^{-1}$; no data above 2.2\um). The baseline
sets $\beta_4=0$ at every wavelength; a separate 3.25-$\upmu$m scenario adds
$\beta_4=10^{-41}$~m$^5$\,W$^{-3}$~\cite{Gai2013} (Section~\ref{sec:tolerance}).}
\label{tab:inputs}
\centering\small
\setlength{\tabcolsep}{3pt}
\begin{tabular}{@{}lccccccc@{}}
\toprule
& & & \multicolumn{3}{c}{$n_2$ ($10^{-18}$\,m$^2$/W)} & & \\
\cmidrule(lr){4-6}
$\lambda$ ($\upmu$m) & $x$ & $K_{\min}$ & higher~\cite{Wang2013} & Ref.~\cite{Bristow2007} & lower~\cite{Lin2007APL}
 & $\beta_2$~\cite{Bristow2007} ($10^{-12}$\,m/W) & $\beta_3$~\cite{Pearl2008} ($10^{-26}$\,m$^3$/W$^2$)\\
\midrule
1.55 & 1.400 & 2 &  5.750 & 4.9  & 2.500 & 13.130 & 0.4711\\
1.95 & 1.762 & 2 & 14.750 & 11.2 & 2.525 &  3.361 & 1.4030\\
2.15 & 1.942 & 2 & 13.750 & 10.1 & 1.925 &  0.203 & 2.0200\\
2.55 & 2.304 & 3 &  2.250 & ---  & 1.000 &  0     & 2.8600\\
3.25 & 2.936 & 3 &  2.000 & ---  & 1.000 &  0     & 0.09366\\
\bottomrule
\end{tabular}
\end{table}

\subsection{Intensity intervals}
\label{sec:intervals}

\begin{figure}[!htbp]
\centering
\includegraphics[width=\linewidth]{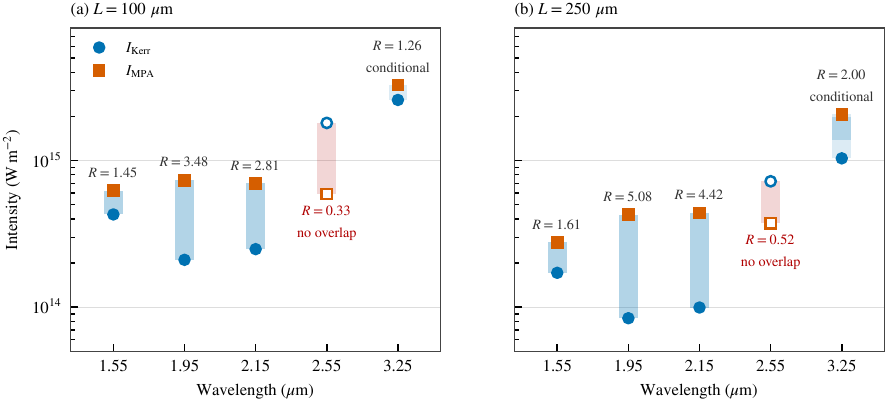}
\caption{Intensity intervals $\Ikm$ for the baseline inputs, (a) $L=100\um$ and (b) $L=250\um$.
Circles mark $\Ieng$ and squares $\Idep$; filled markers and blue bars denote
$\Ieng<\Idep$, open markers and red bars denote the reverse order and hence no overlap.
The interval at 3.25\um\ is marked conditional because a four-photon coefficient well
below a reported fit removes it (Section~\ref{sec:tolerance}). These are analytical estimates, not calculated processing windows.}
\label{fig:intervals}
\end{figure}

Figure~\ref{fig:intervals} and Table~\ref{tab:intervals} give $\Ikm$ for the baseline inputs
at $L=100$ and $250\um$, numerically equal to the two nominal focal depths of the
propagation scan in Section~\ref{sec:propagation} and used here as constant-area lengths
(Section~\ref{sec:gaussian} relates them to Rayleigh ranges of 32 and $80\um$). The interval $\Ikm$ is widest at 1.95 and 2.15\um, where the
two-photon contribution is small ($s_2=0.071$ and $0.005$): at 2.15\um\ the depletion parameter is set
almost entirely by the three-photon contribution $\ell_3/L$ ($\ell_3=12.5\um$), at 1.95\um\
by comparable two- and three-photon contributions ($\ell_3=6.2\um$). Relative to
1.55\um, $R$ is larger by factors of 2.4 and 1.9 at $L=100\um$ and 3.1 and 2.7 at
$L=250\um$. In practice, at 1.95 and 2.15\um\ the peak intensity can vary by a factor of 2.8--5.1
and still lie within $\Ikm$, compared with 1.5--1.6 at 1.55\um. This relaxes the requirements on pulse energy and focusing. Since $\Ieng$ corresponds to one
radian, the same factor is the Kerr phase, in radians, that a constant intensity $\Idep$
accumulates over $L$, so self-focusing can develop correspondingly further before
multiphoton absorption depletes the pulse.

At 1.55\um\ the two-photon contribution alone is $s_2=0.56$, so $\Ikm$ is
narrow at both lengths. At 2.55\um\ two-photon absorption is energetically forbidden, but
$\ell_3\propto\beta_3\lambda^2/n_2^2$ is large because $n_2$ is 6.6 times smaller and
$\beta_3$ twice as large as at 1.95\um: $\ell_3=931\um$, and there is no overlap at
either length. The critical lengths of Eq.~(\ref{eq:Lcrit}) are 19.9,
6.7, 12.6, 931 and $62.6\um$ for the five wavelengths. The favorable
1.95--2.15-$\upmu$m cases are consistent with the region identified
previously~\cite{Zavedeev2016,Richter2018,Richter2020}.

The NFOM at low intensity strongly overestimates the width of $\Ikm$ and is
therefore not a reliable measure of processing conditions. At 2.15\um, just below the two-photon
edge, two-photon absorption is weak. With it alone, the peak intensity could exceed \Ieng\ by about 200 times ($R=a/\beta_2\simeq198$) before the pulse is depleted on its
way to the focus. Three-photon absorption, however, grows faster with intensity and at
$\Ieng$ is already 25 and 10 times stronger than two-photon absorption for the two
lengths, so this ratio decreases to $R=2.81$ and 4.42. For Kerr-assisted subsurface modification, the
pulse energy at fixed duration and focusing must therefore stay, for a given $L$, within a factor of about three to four above the value that gives \Ieng. At higher energies, three-photon absorption deposits
energy and generates carriers along the path before the focus, which weakens and
delocalizes the excitation at the intended depth. The NFOM relevant for processing is its value at $\Ieng(L)$ (Eq.~(\ref{eq:SNFOM})) and, for the width of $\Ikm$, at $\Idep(L)$, not the low-intensity value in
Fig.~\ref{fig:nfom}(b,c).

The NFOM also distinguishes two wavelengths within the favorable region. With the higher Kerr
coefficients of Table~\ref{tab:inputs} and only two- and three-photon absorption,
Eq.~(\ref{eq:nfom}) gives NFOM values of 1.10 at 1.95\um\ and 1.22 at 2.15\um\ for a common
intensity of $2.5\times10^{14}$~W\,m$^{-2}$. At $4.0\times10^{14}$~W\,m$^{-2}$ the values are 0.84
and 0.77, respectively. The curves cross at approximately $3.16\times10^{14}$~W\,m$^{-2}$. The
smaller two-photon loss favors 2.15\um\ at the lower intensity. At the higher intensity, the smaller
three-photon coefficient favors 1.95\um. This crossover depends on the adopted coefficients and
does not include carrier feedback. Both intensities lie inside $\Ikm$ of both
wavelengths. The crossover explains why, at $L=100\um$, the two wavelengths have nearly the same $S$,
which is set at \Ieng\ below the crossing, whereas $R$, which is set at \Idep\ above it, is larger at
1.95\um\ (Table~\ref{tab:intervals}).

\begin{table}[!htbp]
\caption{Depletion parameter $S$, multiplicative width $R$ of $\Ikm$ and its endpoints (W\,m$^{-2}$) for
the baseline inputs. $S\le1\Leftrightarrow R\ge1$.}
\label{tab:intervals}
\centering\small
\setlength{\tabcolsep}{4pt}
\begin{tabular}{@{}lcccccccc@{}}
\toprule
& \multicolumn{4}{c}{$L=100\um$} & \multicolumn{4}{c}{$L=250\um$}\\
\cmidrule(lr){2-5}\cmidrule(lr){6-9}
$\lambda$ ($\upmu$m) & $S$ & $R$ & $\Ieng$ & $\Idep$ & $S$ & $R$ & $\Ieng$ & $\Idep$\\
\midrule
1.55 & 0.650 & 1.45 & $4.29\times10^{14}$ & $6.23\times10^{14}$ & 0.598 & 1.61 & $1.72\times10^{14}$ & $2.77\times10^{14}$\\
1.95 & 0.133 & 3.48 & $2.10\times10^{14}$ & $7.33\times10^{14}$ & 0.096 & 5.08 & $8.42\times10^{13}$ & $4.27\times10^{14}$\\
2.15 & 0.130 & 2.81 & $2.49\times10^{14}$ & $6.99\times10^{14}$ & 0.055 & 4.42 & $9.95\times10^{13}$ & $4.40\times10^{14}$\\
2.55 & 9.31  & 0.33 & $1.80\times10^{15}$ & $5.91\times10^{14}$ & 3.72  & 0.52 & $7.22\times10^{14}$ & $3.74\times10^{14}$\\
3.25 & 0.626 & 1.26 & $2.59\times10^{15}$ & $3.27\times10^{15}$ & 0.251 & 2.00 & $1.04\times10^{15}$ & $2.07\times10^{15}$\\
\bottomrule
\end{tabular}
\end{table}

\subsection{Band-gap trend and sensitivity to the absolute coefficients}
\label{sec:tolerance}

Because $S$ in Eq.~(\ref{eq:S}) is linear in each absorption coefficient, the margin
for each coefficient follows directly. With $\beta_4=0$, $\Ikm$ exists up to
$\beta_{3,\lim}=a^2L(1-\beta_2/a)$; at 2.15\um\ this is 8 and 20 times the adopted value
for the two lengths, so the result there depends only weakly on the uncertainty of $\beta_3$. A recent
transmission study reports an effective two-photon coefficient 20--55 times the adopted
$\beta_2$ at 2.15\um\ and 1.2--3.3 times that at 1.95\um~\cite{Smirnov2025}. Such a fit
can include three-photon and carrier contributions and does not establish a two-photon
channel near the edge. Used as $\beta_2$ in a sensitivity test, it lowers $R$ at
$L=100\um$ from 2.8--3.5 to 1.9--3.4, and $\Ikm$ at 1.95 and 2.15\um\ remains nonempty.

The Kerr coefficient is the main source of uncertainty. At fixed absorption coefficients,
$\Idep$ does not depend on $n_2$, so $R\propto n_2$, and the six- to sevenfold difference between the higher and lower data sets at 1.95 and 2.15\um\ (Table~\ref{tab:inputs}) exceeds every margin
above. The values of Bristow et al.\ lead to the same classification as the higher ones: $R=2.64$ and 2.06 at 1.95 and 2.15\um\ for $L=100\um$ (3.86 and 3.25 for $L=250\um$), compared with 1.24 (1.38) at 1.55\um, and critical lengths of 12, 23 and 35\um, respectively. Within the error bars of $n_2$, $\Ikm$ remains nonempty at 1.95 and 2.15\um, with $R\ge1.65$, but not at 1.55\um. With the lower Kerr coefficients $\Ikm$ is empty at every wavelength for $L=100$ and
$250\um$. It appears at $\Lcrit=0.36$ and 0.66~mm at 1.95 and 2.15\um\ but only at
4.7~mm at 2.55\um, and never at 1.55\um, where $s_2=1.30$
(Fig.~\ref{fig:length}(b)). At 3.25\um, \Lcrit\ is 0.25~mm with three-photon absorption only and 1.3~mm in the four-photon scenario below. Except at 2.55\um, the higher Kerr coefficients thus place $\Lcrit$ below the focal depths of Section~\ref{sec:propagation}, whereas the lower ones place it
beyond them.

The data of Bristow et al.\ also allow a test with $n_2$ and $\beta_2$ from the same sample. At 1.55, 1.95 and 2.15\um\ the measured values are $\beta_2=7.9$, 6.2 and $3.9\times10^{-12}$~m\,W$^{-1}$, each with an error bar of about $\pm3.9\times10^{-12}$~m\,W$^{-1}$, instead of the fitted values of Table~\ref{tab:inputs}. They give $R=1.67$, 2.35 and 1.81 for $L=100\um$ and 2.02, 3.22 and 2.65 for $L=250\um$. The preference for 1.95--2.15\um\ is preserved, but with a smaller margin, because the two-photon coefficient measured at 2.15\um\ exceeds the fitted value; however, its error bar extends to zero.

The existence of $\Ikm$ at 3.25\um\ is conditional. Its ratios for three-photon absorption only, $R=1.26$ and 2.00,
remain above unity for an additional four-photon coefficient of at most
$\beta_{4,\lim}=a^3L^2(1-\beta_2/a-\beta_3/a^2L)=2.16\times10^{-43}$ and
$2.71\times10^{-42}$~m$^5$\,W$^{-3}$, 4--46 times below the four-photon fit of Gai
et al.~\cite{Gai2013}. Adding that fit lowers $R$ to 0.375 and 0.683, so that $\Ikm$ is empty. Since the same work also reports fits with other absorption orders, the question of which
channels coexist at 3.25\um\ remains open. Supplementary Section~\ref{app:tolerance} shows the
dependence of $R$ on these coefficients.

Two groups of results must therefore be distinguished. The first follows from the band gap and is common to the three data sets. Two-photon absorption vanishes near 2.21\um, and the Kerr coefficient peaks between 1.8 and 2.1\um. As a consequence, the NFOM at 1.95 and 2.15\um\ exceeds that at 1.55\um\ for any common intensity up to $4\times10^{14}$~W\,m$^{-2}$, and \Lcrit\ increases in the order 1.95, 2.15 and 1.55\um. The second group depends on the absolute values. With the higher coefficients and with those of Bristow et al., $\Ikm$ exists at focal depths of 100--250\um\ and
at 1.95 and 2.15\um\ is wider than at 1.55\um; with the higher ones it is empty at 2.55\um.
With the lower Kerr coefficients, the advantage is limited to the critical length. At shorter lengths it
weakens and then reverses: at $L=100\um$ the depletion parameter is 2.5 and 6.4 at 1.95 and 2.15\um\ but 1.8 at 1.55\um,
so no wavelength satisfies the criterion and 1.55\um\ is the closest to it. Whether
$\Ikm$ exists at focal depths of 100--250\um\ therefore depends on the value of $n_2$, and two of the three measurements support its existence. To make the predicted lengths and intensities quantitative, $\beta_2$ near the two-photon edge and $\beta_3$ below 2.3\um\ must be measured with smaller uncertainty and on the same samples as $n_2$.

\subsection{The attainable Kerr phase}
\label{sec:phase}

The quadratures of Eq.~(\ref{eq:quad}) are evaluated in \ref{app:analytic}
(Fig.~\ref{fig:phase}). At 2.15\um\ the phase follows the undepleted estimate up to
about one radian and then approaches limiting values of 3.98 and 6.29~rad for the two
lengths. At 3.25\um\ the three-photon-only limits are 1.79 and 2.83~rad; adding the
four-photon scenario lowers them to 0.393 and 0.719~rad, so in that scenario one radian cannot be accumulated at either length, whatever the input intensity. The 2.55-$\upmu$m
baseline gives 0.464 and 0.733~rad.

Depletion thus limits the Kerr phase that can be gained by raising the input intensity.
At 2.15\um\ the limit, about 4 and 6~rad for the two lengths, lies well above one
radian, so Kerr self-focusing can develop substantially before the pulse reaches the
focal depth. Once the phase approaches the limit, additional pulse energy is absorbed on
the way to the focus instead of strengthening the self-focusing. At 2.55\um, and at
3.25\um\ if the four-photon loss is present, the limit lies below one radian: Kerr
refraction never becomes effective over $L$, whatever the pulse energy, and more energy
mainly increases the absorption before the focus. In every case computed here, the
limiting phase exceeds one radian where $\Ikm$ exists and stays below it where $\Ikm$ is
empty, so the integrated model confirms the classification by the depletion parameter.
These statements hold for the constant-area, carrier-free plane-wave model. At 2.55 and
3.25\um, the field can still be concentrated at depth by geometric focusing or by other propagation effects, as Section~\ref{sec:propagation} shows.

\subsection{Pulse duration}
\label{sec:durationSi}

\begin{figure}[!htbp]
\centering
\includegraphics[width=\linewidth]{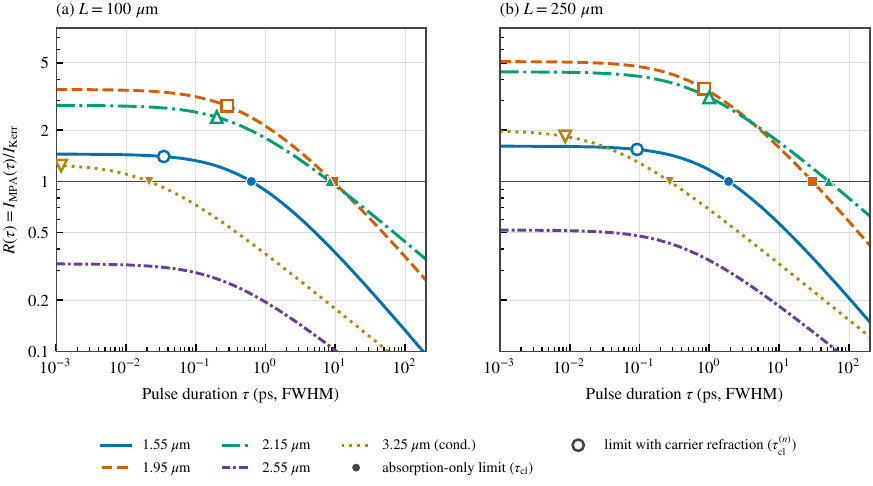}
\caption{Multiplicative width $R$ of $\Ikm$ versus pulse duration (intensity FWHM) with free-carrier
absorption by pulse-generated carriers, Eq.~(\ref{eq:effective}), for (a) $L=100\um$
and (b) $L=250\um$. Filled markers on $R=1$ give the absorption-only limiting durations
\taucl; open markers, placed on the curves, give the refraction-inclusive limiting
durations \tauclr\ of Eq.~(\ref{eq:refr}). The 3.25-$\upmu$m curve is the
three-photon-only baseline.}
\label{fig:duration}
\end{figure}

Figure~\ref{fig:duration} and Table~\ref{tab:duration} give $R(\tau)$ and the limiting
durations. With free-carrier absorption alone, $\Ikm$ at $L=100\um$ disappears for
pulses longer than 0.63~ps at 1.55\um\ but only beyond 9.3 and 8.4~ps at 1.95 and
2.15\um\ (1.9, 30 and 52~ps at $L=250\um$). The reason is the band gap: two-photon
absorption generates 92\% of the carriers at 1.55\um\ but only 7\% at 2.15\um, where
$\beta_2$ has nearly vanished. At 3.25\um\ $\Ikm$ disappears beyond 0.022 and 0.27~ps;
at 2.55\um\ it is empty for any duration.

Carrier refraction is far more restrictive, because the carrier-induced index decrease
need only cancel the margin $(R-1)\,n_2\Ieng$ between the Kerr index change at $\Idep$
and that required for one radian (Eq.~(\ref{eq:refr})). The limiting durations then
drop to 0.035~ps at 1.55\um\ and 0.28 and 0.20~ps at 1.95 and 2.15\um\ for $L=100\um$
(0.092, 0.85 and 1.0~ps at $L=250\um$), and to a few femtoseconds at 3.25\um.

The band gap thus also sets the longest pulse duration for which $\Ikm$ exists. Because two-photon carrier generation is
suppressed at 1.95 and 2.15\um, the net Kerr phase still reaches one radian for pulses of up to
0.2--1~ps, six to eleven times longer than the 35--90~fs allowed at 1.55\um. Kerr-assisted excitation
in this range therefore favors sub-picosecond pulses; longer pulses can still deliver energy to the
focal depth, but carrier refraction then affects their focusing.

The duration limits at 1.95 and 2.15\um\ help interpret the single-pulse writing experiments
near 2.1\um. The 5-ps pulses used at 2.09\um~\cite{Demesh2026} fall between the absorption-only
and the refraction-inclusive limits of both neighboring wavelengths, for either length. At the focusing and power of these experiments, the pulse is more than ten times longer than the
refraction-inclusive limit (Section~\ref{sec:control}). The
model therefore points to a significant role for carrier refraction during the pulse.

\begin{table}[!htbp]
\caption{Duration dependence of the depletion parameter, $S(\tau)=S_0+\tau/\tau_S$: slope
$1/\tau_S$, fraction of it due to two-photon-generated carriers (2P fraction), absorption-only limiting
duration \taucl\ of Eq.~(\ref{eq:taumax}) and refraction-inclusive limiting duration
\tauclr\ of Eq.~(\ref{eq:refr}), both in ps. Baseline inputs. No limiting duration
exists at 2.55\um, where $S_0>1$.}
\label{tab:duration}
\centering\small
\setlength{\tabcolsep}{4.5pt}
\begin{tabular}{@{}lcccccccc@{}}
\toprule
& \multicolumn{4}{c}{$L=100\um$} & \multicolumn{4}{c}{$L=250\um$}\\
\cmidrule(lr){2-5}\cmidrule(lr){6-9}
$\lambda$ ($\upmu$m) & $1/\tau_S$ (ps$^{-1}$) & 2P fraction & \taucl & \tauclr
 & $1/\tau_S$ (ps$^{-1}$) & 2P fraction & \taucl & \tauclr\\
\midrule
1.55 & 0.558 & 92\% & 0.63  & 0.035  & 0.213 & 97\% & 1.9  & 0.092\\
1.95 & 0.093 & 68\% & 9.3   & 0.28   & 0.030 & 84\% & 30   & 0.85\\
2.15 & 0.103 &  7\% & 8.4   & 0.20   & 0.018 & 16\% & 52   & 1.0\\
2.55 & 86.6  &  0   & ---   & ---    & 13.9  &  0   & ---  & ---\\
3.25 & 17.3  &  0   & 0.022 & $<$0.01 & 2.77  &  0   & 0.27 & $<$0.01\\
\bottomrule
\end{tabular}
\end{table}

\subsection{Gaussian focus}
\label{sec:gaussSi}

Table~\ref{tab:gauss} evaluates the Gaussian-focus depletion parameter $S_G$ of
Eq.~(\ref{eq:SG}) for a fixed numerical aperture (NA), with
$z_R=n_0\lambda/(\pi\,\mathrm{NA}^2)$, and for the fixed waist of the UPPE scan
(Section~\ref{sec:protocol}). Its behavior follows from a simple scaling. The Kerr phase
of a Gaussian focus reaches one radian at a fixed power, $0.34\,\Pcr$, whatever the
focusing, whereas the intensity at that power grows as the Rayleigh range shrinks. The
two-photon contribution is therefore independent of focusing, while the three- and four-photon
contributions grow as $1/z_R$ and $1/z_R^2$.

Moderate focusing, $\mathrm{NA}=0.25$ ($z_R=27$--$57\um$), reproduces the
constant-area classification of Table~\ref{tab:intervals}: $S_G=0.11$--0.13 at 1.95 and 2.15\um, 0.66 at 1.55\um\ and 6.6 at 2.55\um. Tight focusing, $\mathrm{NA}=0.85$ ($z_R$ of
a few micrometers), raises $S_G$ above unity at every wavelength except 1.95\um\
($S_G=0.74$), where both the two- and three-photon contributions are small. The fixed waist of
the UPPE scan leads to the same conclusion: $\Ikm$ exists at 1.55--2.15\um\ for
$g_{1550}=0.25$ and is empty at every wavelength for $g_{1550}=0.85$.

Near the power $0.34\,\Pcr$, Kerr-assisted subsurface excitation therefore requires moderate focusing, with Rayleigh
ranges of tens of micrometers. Under tight focusing, the focusing optics, not Kerr self-focusing, concentrate the field at
depth, and multiphoton absorption, not Kerr refraction, dominates the propagation toward the focus. The spectral advantage then remains only where both two- and three-photon absorption are weak, at 1.95\um. These estimates assume an undistorted
Gaussian focus with the nominal waist and hold only until Kerr refraction distorts it.
At much higher power the Kerr phase builds up ahead of the
focus, even under tight focusing (Sections~\ref{sec:arrival} and~\ref{sec:control}).

\begin{table}[!htbp]
\caption{Gaussian-focus depletion parameter $S_G$ of Eq.~(\ref{eq:SG}) for the baseline inputs
(3.25\um: three-photon absorption only). Fixed NA: $z_R=n_0\lambda/(\pi\,\mathrm{NA}^2)$;
fixed waist: $w_f=1.55\um/(\pi g_{1550})$, as in the UPPE scan.
$S_G\le1$ denotes a nonempty $\Ikm$ for the Gaussian beam.}
\label{tab:gauss}
\centering\small
\begin{tabular}{@{}lcccccc@{}}
\toprule
Focusing & $z_R$ (\um) & 1.55 & 1.95 & 2.15 & 2.55 & 3.25\\
\midrule
Fixed NA $=0.25$ & 27--57 & 0.66 & 0.13 & 0.11 & 6.6 & 0.35\\
Fixed NA $=0.85$ & 2.4--4.9 & 1.73 & 0.74 & 1.23 & 77 & 4.1\\
Fixed waist, $g_{1550}=0.25$ & 27--13 & 0.66 & 0.16 & 0.21 & 18 & 1.6\\
Fixed waist, $g_{1550}=0.85$ & 2.4--1.1 & 1.73 & 1.13 & 2.35 & 208 & 18\\
\bottomrule
\end{tabular}
\end{table}

\subsection{Choosing the wavelength, pulse duration and focusing geometry}
\label{sec:summarySi}

The results of this section give the following conditions for
Kerr-assisted subsurface excitation of Si. The preferred wavelengths follow from the band gap. The numerical ranges of $R$, intensity, power and duration refer to the higher Kerr coefficients and interaction lengths of 100--250\um.

\begin{enumerate}
\item \textbf{Wavelength.} The favorable range is 1.95--2.15\um, at photon energies just
above half the band gap, where two-photon absorption is nearly suppressed, the Kerr coefficient is close to its maximum and
three-photon absorption is still weak. There $\Ikm$ is widest ($R=2.8$--5.1), and at
2.15\um\ the limiting Kerr phase is about 4--6~rad. At 1.55\um\ two-photon absorption
leaves only a narrow interval ($R=1.45$--1.6); at 2.55\um\ $\Ikm$ is empty because
$n_2$ is small relative to the three-photon loss; at 3.25\um\ it exists only if
four-photon absorption is negligible.

\item \textbf{Peak intensity and power.} At 1.95 and 2.15\um\ the peak intensity must lie between
$\Ieng\approx(0.8$--$2.5)\times10^{14}$ and $\Idep\approx(4.3$--$7.3)\times10^{14}$~W\,m$^{-2}$.
At fixed duration and focusing, the pulse energy may therefore vary by a factor of 3--5,
compared with about 1.5 at 1.55\um. Higher energies are absorbed before the focus instead of
strengthening the self-focusing. For a Gaussian focus the Kerr phase reaches one radian
at $0.34\,\Pcr$, about 4--5~kW at 1.95 and 2.15\um, compared with 6~kW at 1.55\um\ and 43~kW at
2.55\um.

\item \textbf{Pulse duration.} Because $I\simeq0.94F/\tau$, a shorter pulse reaches
$\Ikm$ at a proportionally lower fluence. The longest usable duration is set by
pulse-generated carriers (Table~\ref{tab:duration}). At 1.95 and 2.15\um\ three regimes follow:
\begin{enumerate}
\item $\tau\lesssim0.2$--1~ps: Kerr refraction dominates; the net Kerr phase reaches one
radian before carrier refraction cancels it;
\item $0.2$--$1~\mathrm{ps}\lesssim\tau\lesssim8$--9~ps at $L=100\um$ (30--52~ps at
$L=250\um$): carrier absorption does not yet remove $\Ikm$, but carrier refraction affects the focusing;
\item longer pulses: free-carrier absorption removes $\Ikm$.
\end{enumerate}
At 1.55\um\ the same limits are 35--90~fs and 0.63--1.9~ps, and at 3.25\um\ a few
femtoseconds and 0.02--0.27~ps. At 1.95 and 2.15\um\ the range of durations in which Kerr refraction dominates is thus six to eleven times wider than at 1.55\um\ and extends up to 0.2--1~ps.

\item \textbf{Focusing.} Near the power $0.34\,\Pcr$, Kerr-assisted excitation requires moderate focusing, with
Rayleigh ranges of tens of micrometers ($\mathrm{NA}\approx0.25$). At $\mathrm{NA}=0.85$, multiphoton depletion precedes the Kerr phase of one radian
at every wavelength except 1.95\um, and the focusing optics concentrate the field.

\item \textbf{Dependence on the Kerr coefficient.} The order of the wavelengths by critical length, 1.95, 2.15 and 1.55\um, is the same for the three data sets. The values of Bristow et al.\ reduce $R$ by 15--27\% relative to the higher ones and leave $\Ikm$ nonempty at all three wavelengths. With the higher coefficients, the order of the
wavelengths by $R$ does not change when the two-photon coefficient is varied over its reported range. With the lower coefficients,
$\Ikm$ is empty at 100--250\um\ at every wavelength, and it appears only beyond 0.36--0.66~mm
at 1.95 and 2.15\um, beyond 4.7~mm at 2.55\um\ and never at 1.55\um.
\end{enumerate}

\noindent The most favorable analytical conditions are therefore wavelengths of
1.95--2.15\um, peak intensities of about $10^{14}$--$7\times10^{14}$~W\,m$^{-2}$,
sub-picosecond pulses and moderate focusing. The wavelength range is tied to the band gap and can be transferred to other materials through $x$ (Section~\ref{sec:transfer}), whereas the intensities and durations depend on the absolute coefficients. These are local estimates for an
undeformed pulse. Section~\ref{sec:propagation} examines how focused, evolving pulses behave at the supercritical peak powers used in subsurface writing.

\section{Propagation models for Kerr self-focusing and carrier feedback}
\label{sec:models}

\subsection{Two descriptions with different roles}
\label{sec:roles}

The analytical criterion assumes a constant intensity, treats the carriers through a local estimate at the pulse peak,
and omits diffraction and the history of the beam propagation. Propagation calculations include these effects at two complementary
levels (Table~\ref{tab:methods}). A spectral UPPE is used for the wavelength,
duration, energy and focusing scans, because frequency-dependent material data and
several absorption orders can be included directly. A nonparaxial Helmholtz
finite-element model (NHE--FEM) is used to study the local
spatio-temporal structure of the field and carriers near a strong nonlinear focus. The
two implementations use different discretizations, settings and carrier models,
so they are compared through trends and morphology, not point by point, and their
comparison is not an independent validation.

The two propagation models differ in how they represent the field. The UPPE is a
spectral method. The field is expanded in transverse and temporal Fourier modes
$(\mathbf k_\perp,\omega)$, each mode is propagated with the linear wavenumber $k_z=[k^2(\omega)-k_\perp^2]^{1/2}$, here in the second-order expansion of Eq.~(\ref{eq:kz}), and the nonlinear polarization and carrier currents,
evaluated in real space and time, enter through a forward projection that divides them
by $k_z$, i.e.\ through the inverse of the square root of the linear wave
operator~\cite{Kolesik2002,Couairon2011,Hejazi2026}. This represents the wavelength
dependence of dispersion, nonlinear polarization, multiphoton absorption and carrier
currents directly and is suited to parameter scans, but the factorization discards backward waves by construction, and the second-order expansion loses accuracy at large $k_\perp/k$. The NHE--FEM is a direct spatio-temporal method. It solves the field
equation and the carrier rate equation together in the real coordinates $(r,\tau,z)$,
with every nonlinear term and the carrier feedback acting locally, where and when they
arise, without spectral transforms or operator inversion, and with local mesh
refinement where the field collapses. It is therefore the physically more direct
description of the coupled field--carrier dynamics near the focus, which is why it is
used for the morphology (Section~\ref{sec:rings}). Its limitations are of a different
kind: as an initial-value problem in $z$ it neither selects forward waves nor represents
backscattering physically (Section~\ref{sec:fem}), and its dispersion is kept to second
order and its nonlinear coefficients are fixed at the carrier frequency. Where backward
waves, vector effects or sub-cycle fields matter, a nonlinear Helmholtz equation solved
as a boundary-value problem with radiation conditions is the next level of description~\cite{Baruch2008}. It imposes no forward--backward factorization, treats the
transverse operator exactly, arrests collapse through
nonparaxiality~\cite{Fibich1996,Baruch2008} and represents backscattering, which rises
from below one percent to a few percent as the beam becomes more
nonparaxial~\cite{Baruch2008}. It requires the solution of a large nonlinear system by Newton-type iteration.

\begin{table}[!htbp]
\caption{Propagation descriptions relevant to strongly focused ultrashort pulses in
Si and their roles in this work.}
\label{tab:methods}
\centering\small
\renewcommand{\arraystretch}{1.12}
\begin{tabularx}{\linewidth}{@{}p{0.17\linewidth}XXX@{}}
\toprule
Approach & Retains & Omits, or limitation here & Role in this work\\
\midrule
Paraxial envelope & Kerr, MPA, carriers, dispersion; efficient &
second longitudinal derivative; nonparaxial coupling &
reference for the NHE--FEM calculation of Supplementary Fig.~\ref{fig:nonparaxial}\\
UPPE, spectral, forward only~\cite{Kolesik2002,Couairon2011} &
frequency-dependent $n$, $n_2$, $\beta_K$; plasma current; broadband pulses &
backward waves; transverse propagator truncated at second order; scalar &
wavelength, duration, energy and focusing scans
(Sections~\ref{sec:arrival}, \ref{sec:durenergy}; Supplementary Section~\ref{app:propdata})\\
NHE--FEM, scalar, second order in $z$ &
$\partial_z^2\psi$; carrier feedback; local mesh refinement &
mixed $\partial_z\partial_\tau$ term; initial-value problem in $z$, so backward waves and growing evanescent components are not excluded (Section~\ref{sec:fem}); carrier model with two- and three-photon generation &
carrier history, paraxial comparison (Section~\ref{sec:burst}; Supplementary
Section~\ref{app:fem}); morphology (Supplementary Section~\ref{app:morph})\\
Boundary-value Helmholtz; full Maxwell &
backward waves; exact transverse dispersion; vector fields (Maxwell) &
high computational cost (large nonlinear boundary-value problem) &
outlook (this section)\\
\bottomrule
\end{tabularx}
\end{table}

\subsection{Unidirectional propagation}
\label{sec:uppe}

The wavelength-resolved calculations use the scalar UPPE in the frequency
domain~\cite{Kolesik2002,Couairon2011},
\begin{equation}
\label{eq:uppe}
\partial_z\widehat E
= i k_z\widehat E
+\frac{i\omega^2}{2\varepsilon_0 c^2 k_z}\widehat P_{\rm NL}
-\frac{\omega}{2\varepsilon_0 c^2 k_z}\widehat J ,
\end{equation}
where $\widehat E$ is the transformed field, $\widehat P_{\rm NL}$ the nonlinear
polarization and $\widehat J$ the absorption and plasma currents. With
$k_0(\omega)=n(\omega)\omega/c$, the exact forward propagator is
$k_z=(k_0^2-k_\perp^2)^{1/2}$. The implementation evaluates instead the
second-order expansion
\begin{equation}
\label{eq:kz}
k_z^{\rm UPPE}=k_0-\frac{k_\perp^2}{2k_0},
\end{equation}
together with a scaled-coordinate treatment of the geometric
convergence~\cite{Couairon2015,Fedorov2016}. The first omitted phase is of order
$k_0Ls^4/8$, with $s=k_\perp/k_0$ taken over the occupied transverse spectrum, which
near a nonlinear focus can extend well beyond the geometric value set by the focusing.
It is negligible for weak focusing but can approach a significant fraction of a wave
for the strongest focusing over 100--250\um.

The Kerr polarization and the multiphoton current are
\begin{equation}
\label{eq:kerrmpa}
P_{\rm Kerr}=2\varepsilon_0 n_0 n_2 I E ,\qquad
J_{\rm MPA}=\sum_{K=2}^{4}\varepsilon_0 c n_0\beta_K I^{K-1}E ,
\end{equation}
and the carriers respond in Drude form,
\begin{equation}
\label{eq:drude}
\widehat J_{\rm pl}
=\frac{q_e^2\tau_c}{m_{\rm eff}}
\frac{1+i\omega\tau_c}{1+\omega^2\tau_c^2}\,
\widehat{\rho E},
\end{equation}
with collision time $\tau_c=3.5$~fs~\cite{Zavedeev2016} and $m_{\rm eff}$ the
optical carrier mass. The carrier density obeys
\begin{equation}
\label{eq:rho}
\partial_\tau\rho=W_{\rm ofi}(I)\,(\rho_{\rm nt}-\rho)
 +\frac{\sigma_c I}{E_g}\rho,
\qquad
W_{\rm ofi}=\sum_{K}\sigma_K I^K,\quad
\sigma_K=\frac{\beta_K}{K\hbar\omega_0\rho_{\rm nt}},
\end{equation}
where $\tau$, here and in Section~\ref{sec:fem}, is the local (retarded) time and not the pulse duration, $\rho_{\rm nt}$ is the density of neutral valence electrons and $\sigma_c$ is the
absorptive Drude cross-section of Eq.~(\ref{eq:drudecross}). In the low-depletion
limit, the first term is the generation rate used in Section~\ref{sec:duration}; the
second is impact ionization, which the analytical model omits. Recombination is
neglected during the pulse. At low density, carrier lifetimes in Si are far longer
than the pulse~\cite{Lin2007OE}, but the calculations reach
$(4$--$9)\times10^{26}$~m$^{-3}$, where Auger recombination with the low-density
coefficient $C_A\approx3.8\times10^{-43}$~m$^6$\,s$^{-1}$~\cite{DziewiorSchmid1977}
would remove a fraction of order $C_A\rho^2\tau$: 0.006--0.03 for $\tau=0.1$~ps,
0.06--0.3 for 1~ps and 0.3--1.5 for 5~ps. Neglecting recombination is therefore
adequate for the femtosecond pulses but not for the picosecond ones, for which the Auger
time $1/(C_A\rho^2)$, 3--16~ps, is comparable to the pulse and the calculated densities
are upper estimates. Carrier heating may also change $\tau_c$ and the impact-ionization
efficiency at these densities; the model does not represent it.

\subsection{Nonparaxial Helmholtz finite-element model}
\label{sec:fem}

The local model resolves a complex intensity-normalized envelope $\psi(r,\tau,z)$,
$I=|\psi|^2$, coupled to the carrier density $\rho$. With the carrier
$\exp[i(k_0z-\omega_0T)]$ and the retarded time $\tau=T-z/v_g$,
\begin{equation}
\label{eq:nhe}
\partial_z\psi-\frac{i}{2k_0}\left(\partial_z^2+\Delta_r\right)\psi
+iB\,\partial_\tau^2\psi
=\Big[iaI-b_2I-b_3I^2-\frac{\sigma_c}{2}(1+i\omega_0\tau_c)\rho\Big]\psi,
\end{equation}
where $\Delta_r=\partial_r^2+r^{-1}\partial_r$, $a=2\pi n_2/\lambda$ as in Section~\ref{sec:lengths},
$B=k''(\omega_0)/2$, and $b_K=\beta_K/2$ are field-loss coefficients. The absorptive
Drude cross-section is
\begin{equation}
\label{eq:drudecross}
\sigma_c(\omega_0)=
\frac{q_e^2\tau_c}
{\varepsilon_0cn_0m_{\rm eff}(1+\omega_0^2\tau_c^2)},
\end{equation}
and the factor $1+i\omega_0\tau_c$ supplies both carrier absorption and the
negative carrier contribution to the index. The carriers follow
\begin{equation}
\label{eq:femcarrier}
\partial_\tau\rho=\Lambda\rho I+\frac{\Pi_2}{2}I^2+\frac{\Pi_3}{3}I^3,
\qquad \Lambda=\frac{\sigma_c}{E_g},\quad \Pi_K=\frac{\beta_K}{\hbar\omega_0},
\end{equation}
a carrier model with two- and three-photon generation and without the factor for the depletion of neutral electrons in
Eq.~(\ref{eq:rho}).

Equation~(\ref{eq:nhe}) retains $\partial_z^2\psi$ but omits the linear mixed
derivative $(i/k_0v_g)\,\partial_z\partial_\tau\psi$ of the full second-order
reduction. Relative to the retained $\partial_z^2\psi$ correction, the omitted term is
of order $2L_z/(v_gt_s)$ for local axial and temporal scales $L_z$ and $t_s$. On the scale
of the carrier-density peak of Section~\ref{sec:burst} ($L_z\approx31\um$ at 1.55\um,
$v_g\approx c/3.56$) this ratio is 3--7 for $t_s=100$--250~fs and 0.15 for 5~ps. For the femtosecond pulses, the omitted term is therefore not small compared with the retained
nonparaxial correction. Its smallness relative to $\partial_z\psi$, about
$(\omega_0t_0)^{-1}\approx0.01$ for the incident 100-fs pulse, does not bound it once
the pulse splits or compresses in time.

Because Eq.~(\ref{eq:nhe}) is second order in $z$, it needs two initial data: the
incident field and, as an imposed choice, $\partial_z\psi|_{z=0}=0$. The system is then
integrated forward in $z$ with an implicit backward-differentiation (BDF) scheme.
Integration in $z$ does not by itself select forward waves. In the linear, monochromatic
limit, a transverse Fourier component of Eq.~(\ref{eq:nhe}) has two roots,
$q_\pm=-k_0\pm(k_0^2-k_\perp^2)^{1/2}$: $q_+$ is the forward wave and $q_-\approx-2k_0$
a backward one. The initial data fix both amplitudes, and $\partial_z\psi|_{z=0}=0$
gives $A_-/A_+=-q_+/q_-\approx-(k_\perp/2k_0)^2$. For the geometric spectra of the
calculations, $k_\perp/k_0\approx g/n_0=0.07$--0.25, this is 0.1--1.5\% in amplitude, but the
spectrum occupied near a nonlinear focus is broader, and for $k_\perp>k_0$, the roots
are complex and one of them grows exponentially in $z$. Numerical damping by the BDF
integrator suppresses such components without defining a physical forward-wave
selection. A forward initial derivative,
$\partial_z\widehat\psi=iq_+\widehat\psi$, removes the backward wave only in the
linear limit~\cite{Baruch2008}.

\subsection{Focusing scheme, observables and implementation}
\label{sec:protocol}

The simulations impose a converging phase parameterized by
\begin{equation}
\label{eq:g}
g\equiv r_\lambda/f ,
\end{equation}
where $r_\lambda$ is the input beam radius and $f$ the focal length. For small angles, $g$ is proportional to the focusing angle, but at large
values it should not be identified with the numerical aperture of an objective. The
calculations are not a vector model of an air--objective--Si interface. In the
UPPE wavelength scans, the 1550-nm input beam diameter is 2~mm and the input radius
is scaled as $r_\lambda=r_{1550}\lambda/1.55\um$ at constant $f$. The paraxial focal
radius $w_f=\lambda f/(\pi r_\lambda)$ is then approximately fixed while $g$ grows
with wavelength (Table~\ref{tab:g}): wavelength and focusing are not varied
independently, so the scan compares wavelengths at a fixed focal radius and does not isolate the effect of the material coefficients. A ratio $r_\lambda/f$ above unity is a valid
geometric setting of the simulation; it cannot be interpreted as an air-side numerical
aperture. Tighter geometric focusing can reduce the Kerr contribution without removing
it (Section~\ref{sec:gaussSi}). Throughout, $z$ is measured from the Si entrance
surface and \finside\ denotes the nominal focal depth. The NHE--FEM examples use their
own, separately stated focusing settings.

The UPPE scan is specified by a pulse energy $E_0$ and a duration parameter $t_0$, which denotes either the intensity FWHM or the half-width parameter of a sech pulse. For $E_0=100$~nJ and $t_0=100$~fs, the peak power therefore lies between 0.50~MW (sech, $P_{\rm pk}=E/2t_0$) and 0.94~MW (Gaussian with FWHM
$t_0$), i.e.\ 28--52, 45--84, 34--64 and 4.0--7.4 times \Pcr\ at 1.55, 1.95, 2.15 and
2.55\um\ (\Pcr\ from \ref{app:gauss}). The NHE--FEM calculations use a sech envelope
(Supplementary Section~\ref{app:fem}), for which $\tau_{\rm FWHM}=1.763\,t_0$ and $E=2t_0P_{\rm pk}$; their
power parameter $P_0$ equals $P_{\rm pk}$ or $2P_{\rm pk}$ depending on the implemented
prefactor. A factor of two changes intensities, nonlinear loss and carrier generation,
so $P_0$ is quoted below as an input parameter, with both interpretations.

\begin{table}[!htbp]
\caption{Focusing parameter $g=r_\lambda/f$ generated by the wavelength-scaled input
radius for the two baseline 1550-nm settings of the UPPE scan. Values above unity are
valid geometric ratios of the simulation but cannot be read as air-side numerical
apertures; the propagator error is set by the width of the transverse spectrum in $k_\perp/k_0$, not by
$g$ itself.}
\label{tab:g}
\centering\small
\begin{tabular}{@{}lccccc@{}}
\toprule
$\lambda$ ($\upmu$m) & 1.55 & 1.95 & 2.15 & 2.55 & 3.25\\
\midrule
$g_{1550}=0.25$ & 0.25 & 0.31 & 0.35 & 0.41 & 0.52\\
$g_{1550}=0.85$ & 0.85 & 1.07 & 1.18 & 1.40 & 1.78\\
\bottomrule
\end{tabular}
\end{table}

The calculated observables are the optical intensity, the carrier density, the
axial position and steepness of the carrier rise, and the optical energy loss.

The UPPE code is written in C\texttt{++} on the deal.II finite-element
library~\cite{dealII93,dealii2019design} and the PETSc
toolkit~\cite{petsc-efficient,petsc-user-ref}, and was run on the IDUN/EPIC cluster~\cite{Sjalander2019} and on Sigma2 resources. The
NHE--FEM system was solved in COMSOL Multiphysics~\cite{COMSOLgen} with the MUMPS direct solver and
an implicit BDF integrator on an adaptive mesh.
\section{From Kerr-induced reshaping to localized excitation}
\label{sec:propagation}

\subsection{Kerr-induced reshaping before the focus}
\label{sec:arrival}

\begin{figure}[!htbp]
\centering
\includegraphics[width=0.74\linewidth]{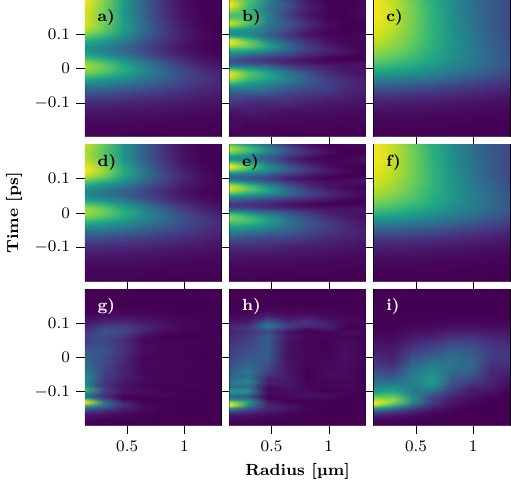}
\caption{UPPE intensity maps in the nominal focal plane (radius versus local time)
for $t_0=100$~fs and $E_0=100$~nJ. Columns: 1.55, 1.95 and 2.55\um. Rows (a--c) and
(d--f): $g_{1550}=0.25$ with $\finside=100$ and $250\um$; row (g--i):
$g_{1550}=0.85$. Actual $g$ values follow Table~\ref{tab:g}. The panels share no common color scale, so we compare only morphology.
}
\label{fig:survey}
\end{figure}

Figure~\ref{fig:survey} shows UPPE intensity maps in the focal plane for
$t_0=100$~fs and $E_0=100$~nJ at 1.55, 1.95 and 2.55\um. For $g_{1550}=0.25$
(rows 1 and 2) the field at 1.55 and 1.95\um\ is concentrated near the axis and
split in time into two (1.55\um) or more (1.95\um) sub-pulses, a pattern compatible
with Kerr-induced spatio-temporal reshaping: the most intense part
of the pulse self-focuses and generates carriers that absorb and defocus the later
parts~\cite{Couairon2011}. At 2.55\um\ the field in the focal plane is smooth and radially broad.
The on-axis traces in Supplementary Section~\ref{app:propdata} show the same contrast: at 1.55--2.15\um\ the
temporal profile in the focal plane has several narrow peaks, whereas at 2.55\um\ it has a single
smooth maximum. This is qualitatively consistent with the classification for the higher Kerr coefficients, in
which $\Ikm$ exists at 1.55--2.15\um\ and not at 2.55\um\
(Table~\ref{tab:intervals}).

The Gaussian-focus depletion parameter for $g_{1550}=0.25$ is likewise below unity at 1.55--2.15\um\ and 18 at
2.55\um\ (Table~\ref{tab:gauss}). The ratio of peak power to critical power leads to the same conclusion: the peak power
is 28--52, 45--84 and 34--64 times \Pcr\ at 1.55, 1.95 and 2.15\um\ but only 4.0--7.4
times \Pcr\ at 2.55\um, where $n_2$ is 6.6 times smaller than at 1.95\um. Kerr
refraction is thus reduced at 2.55\um, not absent, and the absence of narrow temporal peaks
does not show that it is negligible.

These peak powers, 0.5--0.94~MW, are supercritical, as in single-pulse writing, and exceed the 4--11~kW
between $\Phi=1$ and $\mathcal A=1$ for an undistorted focus of the same waist at 1.55--2.15\um. The scan is
therefore compared with the criterion in its pointwise form, which does not depend on $L$ or on power. At the
simulated focal-plane peak intensities (Supplementary Table~\ref{tab:readout}, $g_{1550}=0.25$, 100~fs), $2\pi\,\mathrm{NFOM}$
is 0.6--1.3 at 1.55--2.15\um\ and 0.14 at 2.55\um. The Kerr and depletion lengths are thus comparable where
reshaping appears, whereas depletion is about seven times stronger where it does not. The scan supports the
spectral classification of Table~\ref{tab:intervals} in the supercritical regime.

For $g_{1550}=0.85$ (Fig.~\ref{fig:survey}, row 3), the maps look alike at all
wavelengths: a sub-micrometer spot in the leading part of the pulse, near
$t\approx-0.13$~ps, with the trailing part suppressed. The on-axis traces show
carrier generation starting near $t\approx-0.15$~ps (Supplementary Section~\ref{app:propdata}), so the
suppression is compatible with the carrier feedback of
Eqs.~(\ref{eq:drude})--(\ref{eq:rho}) acting on the trailing field. The Rayleigh range is 1.4--2.4\um\ and the Gaussian-focus depletion parameter exceeds unity at every wavelength (Table~\ref{tab:gauss}). This parameter refers to the power $0.34\,\Pcr$. At the much higher peak power of the scan, the Kerr phase at 1.55--2.15\um\ reaches one radian already 50--135\um\ before the focus (\ref{app:gauss}). However, it grows to only 1--4~rad before multiphoton depletion sets in, whereas the geometric phase of the converging wavefront exceeds 20~rad at the same distances. The focusing
optics, not Kerr self-focusing, therefore concentrate the field, and the depletion parameter is not
expected to discriminate between wavelengths.

The two sampled wavelengths near the two-photon edge also differ from each other
(Supplementary Fig.~\ref{fig:ridge}). At 1.95 and 2.15\um\ and
$g_{1550}=0.25$ both pulses are split into about three sub-pulses near the axis, but
the patterns differ in detail; under $g_{1550}=0.85$ both reduce to the leading-edge
spot. Because $n_2$, $\beta_2$ and $\beta_3$ change rapidly near the edge, modest
tuning alters the nonlinear propagation toward the focus, consistent with the rapid change of the
NFOM across the first ridge in Fig.~\ref{fig:nfom}(b).

The carrier density left in a fixed plane does not follow $\Ikm$. For
$g_{1550}=0.25$ and $\finside=100\um$, the on-axis density after the pulse in the
nominal focal plane rises monotonically with wavelength, from
$1.7\times10^{25}$~m$^{-3}$ at 1.55\um\ through $3.7$ and $5.0\times10^{25}$~m$^{-3}$
to $8.6\times10^{25}$~m$^{-3}$ at 2.55\um, and it also rises with wavelength at $\finside=250\um$ (Supplementary Table~\ref{tab:readout}). At 2.55\um\ these carriers are generated
by three-photon absorption of a pulse that shows no Kerr-induced reshaping. Less reshaped
by the Kerr effect and not depleted by two-photon absorption, the 2.55-$\upmu$m pulse may
deliver more of its energy to the nominal focus. For $g_{1550}=0.85$, the four wavelengths give
similar densities, $(3.9$--$4.6)\times10^{26}$~m$^{-3}$, about 5 to 25 times more than
for $g_{1550}=0.25$. The depletion parameter therefore indicates where Kerr refraction can act before depletion, not how many carriers a given plane receives.

\subsection{Low pre-focal carrier density followed by abrupt carrier generation}
\label{sec:burst}

\begin{figure}[!htbp]
\centering
\begin{subfigure}[c]{0.25\linewidth}\centering
\includegraphics[width=\linewidth]{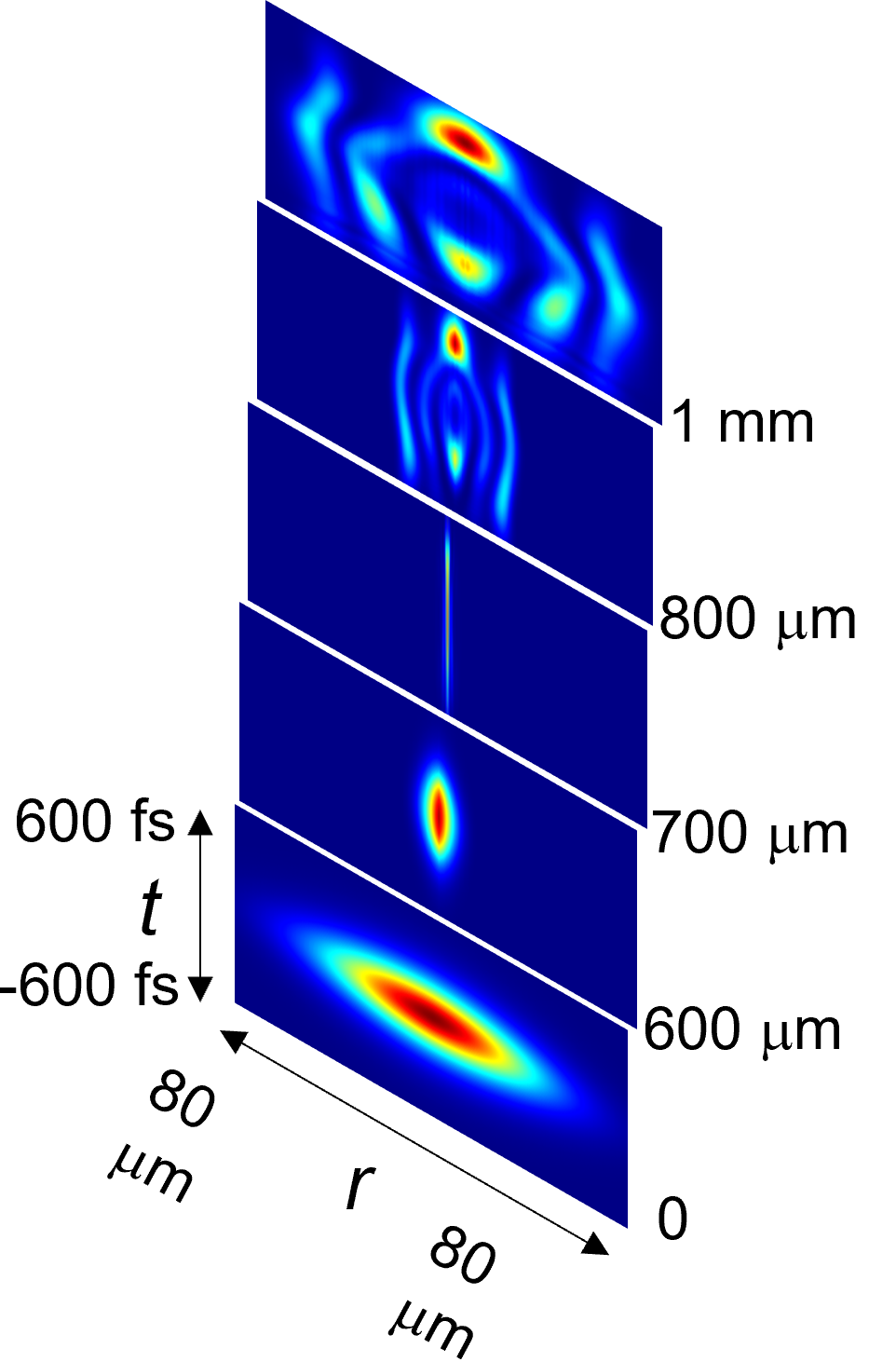}
\caption{}\end{subfigure}\hfill
\begin{subfigure}[c]{0.36\linewidth}\centering
\includegraphics[width=\linewidth]{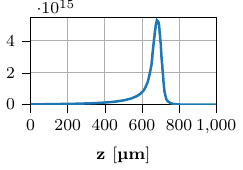}
\caption{}\end{subfigure}\hfill
\begin{subfigure}[c]{0.36\linewidth}\centering
\includegraphics[width=\linewidth]{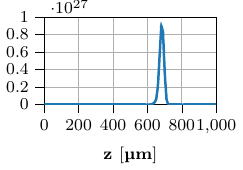}
\caption{}\end{subfigure}
\caption{NHE--FEM calculation at 1.55\um\ ($P_0=10$~MW, nominal focal-depth parameter
$500\um$, $g=0.25$, $w_0=2\um$, $t_0=100$~fs). (a) Radius--time intensity slices at
successive propagation positions (propagation upward): self-focusing contracts the
field, abrupt carrier generation follows, and the trailing field is absorbed and defocused
into a fragmented pattern. (b) Maximum intensity (W\,m$^{-2}$) and (c) maximum carrier
density (m$^{-3}$) over radius and time versus $z$. Both maxima occur at $z\approx0.68$~mm; their full widths at half maximum are $55\um$ (intensity) and $31\um$
(carriers). The forward-wave selection of the solver has not been validated
(Section~\ref{sec:fem}).
}
\label{fig:burst}
\end{figure}

The NHE--FEM calculation of Fig.~\ref{fig:burst} follows a strongly supercritical
pulse at 1.55\um\ ($P_0=10$~MW, 280--560 times \Pcr\ depending on the normalization;
$g=0.25$, $w_0=2\um$, $t_0=100$~fs). The pulse first self-focuses. Multiphoton
absorption creates carriers, but while their density is modest, the field continues to
concentrate. Once the intensity is high, the $I^K$ dependence of generation produces a
rapid density rise, after which carrier absorption and carrier defocusing act on the
trailing field. The time dependence of the carrier density is consistent with this sequence (Supplementary
Fig.~\ref{fig:histories}): at 600 and 700\um\ carriers are produced from early in the
pulse, whereas at 800\um, beyond the density maximum, they appear later and saturate at a lower
level.

The axial maxima in Fig.~\ref{fig:burst}(b,c) quantify the sequence. Up to $z=0.5$~mm
the maximum intensity stays below 6\% of its peak and the maximum carrier density below
about 1\% of its peak. The density becomes
appreciable only beyond $z\approx0.6$~mm, where the maximum intensity exceeds about
$8\times10^{14}$~W\,m$^{-2}$, of the order of the depletion intensities \Idep\ of
Table~\ref{tab:intervals}. Both maxima then peak together at $z\approx0.68$~mm: the
intensity at $5.3\times10^{15}$~W\,m$^{-2}$ with a full width at half maximum of
$55\um$, the carrier density at $9.1\times10^{26}$~m$^{-3}$ with a width of $31\um$,
after which the field decays. A density that is low relative to its peak does not,
however, establish a low pre-focal energy loss: a small local maximum sustained over
hundreds of micrometers can still absorb a substantial part of the pulse. The density peak is
narrow, but whether the pulse reaches it with little loss is determined by the pre-focal
depletion $D_{\rm pre}$ defined in Section~\ref{sec:measures}. If $D_{\rm pre}$ is small, weak
pre-focal excitation followed by a steep density rise is the longitudinal structure favorable
for compact excitation. A slower pre-focal rise would deplete the pulse and extend the
excitation.

\subsection{Pulse duration and energy}
\label{sec:durenergy}

\begin{figure}[!htbp]
\centering
\includegraphics[width=0.96\linewidth]{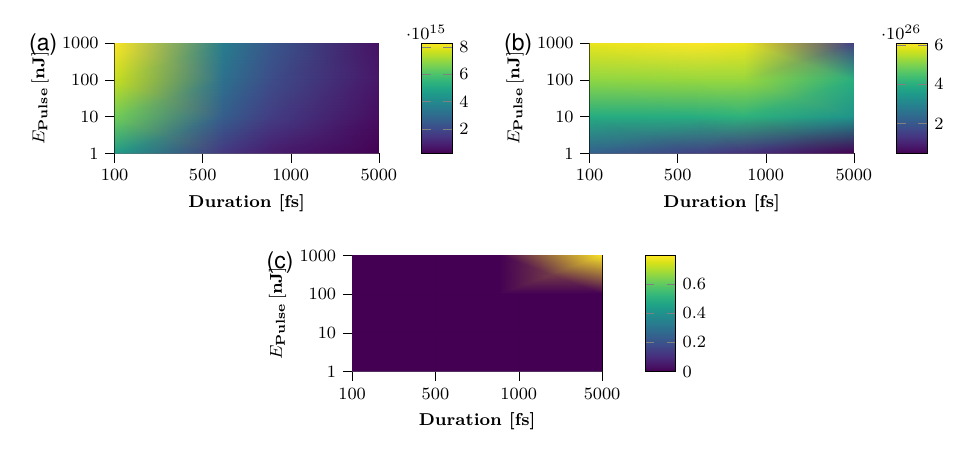}
\caption{UPPE energy--duration maps at 1.55\um, $g=0.85$, $\finside=100\um$:
(a) maximum intensity (W\,m$^{-2}$), (b) maximum carrier density (m$^{-3}$), (c)
relative optical energy loss within $95\le z\le105\um$, a local loss in the focal layer and not the total loss. The duration ticks 0.1, 0.5, 1 and 5~ps are
equally spaced, so the duration axis is not uniform.
}
\label{fig:durmap}
\end{figure}

Figure~\ref{fig:durmap} maps three observables over energy and duration at
1.55\um, $g=0.85$ and $\finside=100\um$. Peak intensity falls monotonically with
duration at every energy, as $I\simeq0.94F/\tau$ suggests. The plotted maximum carrier
density changes by only a few percent between 0.1 and 1~ps at fixed energy and is
lower at 5~ps, so pulses shorter than 1~ps produce comparable maximum densities. The on-axis density in the focal plane depends more strongly on duration (Supplementary Table~\ref{tab:readout}): at 100~nJ, it is 1.28--1.58
times higher after a 1-ps pulse than after a 100-fs pulse at the four wavelengths, and
1.14--1.34 times higher than after a 5-ps pulse. Among the three sampled durations, the
1-ps pulse thus leaves the most carriers in that plane. This is a
maximum among three samples in one configuration, not a resolved optimum. The relative energy loss in the
focal layer $95\le z\le105\um$ becomes appreciable only for energies of about 100~nJ and
more at multi-picosecond durations.

The on-axis traces in the focal plane extend this to all four wavelengths
(Supplementary Fig.~\ref{fig:traces} and Table~\ref{tab:readout}). At 100~nJ
the peak intensity falls from $(3.3$--$5.5)\times10^{15}$~W\,m$^{-2}$ at 100~fs to
$(1.6$--$2.5)\times10^{15}$ at 1~ps and $(5.5$--$6.9)\times10^{14}$~W\,m$^{-2}$ at
5~ps, while the density left after the pulse is $(3.9$--$4.6)$, $(5.1$--$6.3)$ and
$(4.0$--$5.3)\times10^{26}$~m$^{-3}$. A tenfold increase of energy at 100~fs, from
10 to 100~nJ, raises the on-axis peak intensity by at most about 10\% and the
density by 25--47\%: the focal intensity saturates, as observed in Si
before~\cite{Kononenko2012,Kononenko2016,Chambonneau2026}. In the plane-wave model of
Section~\ref{sec:depletion} multiphoton absorption alone limits the delivered intensity to values near \Idep. In the simulation, carrier absorption and defocusing add to this limitation,
while the tight focusing raises the saturated focal intensity above \Idep. At the densities reached with
1- and 5-ps pulses, $(4$--$6)\times10^{26}$~m$^{-3}$, the Auger recombination omitted from
the model (Section~\ref{sec:uppe}) is no longer negligible over the pulse, so the densities
quoted for those durations are upper estimates.

These results reflect the two effects of the pulse duration described in
Section~\ref{sec:duration}: the duration determines the peak intensity reached at a
given fluence ($I\simeq0.94F/\tau$) and the time over which carriers accumulate during
the pulse.

\subsection{Nonparaxial reshaping and the spatial extent of excitation}
\label{sec:rings}

The NHE--FEM calculations add what the axial carrier profiles of
Sections~\ref{sec:arrival}--\ref{sec:durenergy} do not contain: the radius--time
structure of the field near the focus. Three features are described here.

\textit{Nonparaxial reshaping.} For an identical input ($\lambda=2.00\um$,
$t_0=250$~fs, $P_0=0.5$~MW, $g=0.1$), retaining the second longitudinal derivative
$\partial_z^2\psi$ changes the radius--time pattern at $z=670\um$ qualitatively: the
paraxial solution stays elongated along the axis, whereas the nonparaxial one develops a
central depression and a split structure (Supplementary Fig.~\ref{fig:nonparaxial}). In both cases the pulse acts as its own time-dependent lens: multiphoton absorption follows the instantaneous intensity, whereas carriers accumulate during the pulse, so its leading and trailing parts experience different refraction and absorption. Because the omitted mixed derivative is not small compared with $\partial_z^2\psi$ for femtosecond pulses (Section~\ref{sec:fem}), the comparison shows only that the
morphology near the focus is sensitive to nonparaxial corrections.

\textit{Ring formation.} In the 1.55-$\upmu$m calculation of Fig.~\ref{fig:burst},
off-axis maxima at radii of 30--50\um\ at $z=160\um$ move to within about $12\um$ of the
axis at $z=360\um$ (Supplementary Fig.~\ref{fig:rings}(a,b)): the rings contract as the pulse
self-focuses and then interact with the carrier-induced phase front. They form because
the nonlinear phase varies across the beam, positive from the Kerr effect and negative
from the carriers, and acts as a self-induced aberration of the converging
wavefront~\cite{Kononenko2016}. At 3.25\um\ the field develops a central maximum with
temporal side lobes and weaker off-axis maxima at both focusing strengths (Supplementary
Fig.~\ref{fig:rings}(c,d)). A high axial carrier density can therefore coexist with satellite
excitation.

\textit{Transient compactness.} Field-intensity isosurfaces for a single 5-ps, 1.65-$\upmu$J pulse at 2.09\um\ show a sequence within $10\um$ of propagation: a multi-lobe
state at $z=125\um$, a dominant compact central structure with four weak satellites at
$130\um$, and breakup into separated lobes at $135\um$ (Supplementary Fig.~\ref{fig:iso}). The structure also changes with the geometric focus depth and the focusing strength. Wavelength and duration are those of the writing experiment~\cite{Demesh2026}. The focal length, 1.8~mm, is the
nominal value of a 100$\times$ objective such as the one used there, and the geometric focus depth, 50\um, equals the objective
displacement at which the smallest features were written. The focusing parameter, however, is 0.5 instead of NA 0.85, and
the energy exceeds the 0.83--1.28\uJ\ used for waveguide writing at this displacement. The calculation therefore
illustrates how a 5-ps pulse evolves; it does not reproduce the experiment. A
compact excitation is thus a transient stage of the field evolution, not a stationary
state. The 5-ps duration exceeds the refraction-inclusive limiting durations at 1.95 and 2.15\um\ (Section~\ref{sec:durationSi}), so carrier refraction affects the focusing of
this pulse.

These results add a morphological condition to the longitudinal one of
Section~\ref{sec:burst}: localized excitation requires not only a low pre-focal carrier
density followed by abrupt carrier generation, but also a field that is transversely and temporally
compact when the carriers are generated. Rings, satellite maxima and post-focus breakup can make
the excitation nonuniform even where the on-axis carrier density is high, so the
morphology must be evaluated separately (Section~\ref{sec:criterion}).

\subsection{Summary of the propagation results}
\label{sec:propsummary}

\begin{enumerate}
\item \textbf{Wavelength.} Under moderate focusing, Kerr-induced spatio-temporal
reshaping appears at 1.55--2.15\um, where $\Ikm$ exists, and not at 2.55\um, where it
is empty. The carrier density reached in the focal plane, by contrast, increases monotonically
with wavelength and is highest at 2.55\um: the analytical criterion predicts where Kerr
refraction can shape the pulse, not how many carriers a given plane receives.
\item \textbf{Focusing.} Under tight focusing the wavelength dependence largely disappears. The
focusing optics, not Kerr self-focusing, concentrate the field (Section~\ref{sec:arrival}), and
the focal-plane density is 5 to 25 times higher than under moderate focusing and similar
at all wavelengths.
\item \textbf{Longitudinal structure.} A strongly supercritical pulse first self-focuses with
little carrier generation. Once its intensity reaches the order of \Idep, carriers are generated abruptly, and the axial width of the density peak at half maximum is 31\um.
\item \textbf{Duration and energy.} The focal intensity saturates with energy: a
tenfold increase raises it by at most 10\%. The pulse duration acts through the balance between
peak intensity and carrier accumulation; in this configuration a 1-ps pulse leaves the
most carriers in the focal plane among the three sampled durations.

\item \textbf{Compactness.} For localized modification, the target is an excitation
that is compact both along and across the beam. Both are
attainable: the carrier-density peak of Fig.~\ref{fig:burst} has an axial width of
31\um, and the 2.09-$\upmu$m field passes through a compact central structure between a
multi-lobe state and breakup (Supplementary Fig.~\ref{fig:iso}). Neither is guaranteed: the
compact stage occupies less than 10\um\ of propagation, and rings and satellite maxima
can accompany a high axial carrier density (Supplementary Fig.~\ref{fig:rings}). The measures
$\ell_\rho$, $w_\rho$ and $D_{\rm pre}$ of Section~\ref{sec:measures} quantify this target. Whether it yields a compact modification depends on the material response,
which requires further study (Section~\ref{sec:interface}).
\end{enumerate}

\noindent The excitation is compact only during a transient stage of the field
evolution (Section~\ref{sec:rings}). The propagation results are thus qualitatively
consistent with the analytical picture, in which Kerr refraction shapes the propagation toward
the focus where $\Ikm$ exists and the focusing is moderate. They add what this picture omits: the carrier density at the focus depends mainly on the focusing,
and its compactness on the field morphology.

\section{From a wavelength-selection criterion to single-pulse writing}
\label{sec:discussion}

The experiments at 2.09\um\ connect the predicted spectral preference to a measurable outcome. An
isolated buried modification establishes that one pulse delivered enough energy to alter the lattice at
depth~\cite{Demesh2026,Tolstik2022CLEO}. Its dimensions constrain the spatial distribution of deposited
energy. Neither observation alone identifies the sign of the net nonlinear phase during the pulse. We
therefore separate three questions. Can Kerr refraction act before depletion? Where does the pulse
generate carriers? What fraction of the excited volume undergoes permanent change? This work addresses the first (Section~\ref{sec:preselection}) and the second
(Sections~\ref{sec:feedback}--\ref{sec:measures}); the third requires a material-response model
(Section~\ref{sec:interface}).

\subsection{What the NFOM criterion predicts}
\label{sec:preselection}

For a fixed intensity, Eq.~(\ref{eq:nfom}) ranks wavelengths by the Kerr phase per unit of
multiphoton depletion. For a fixed interaction length, Eq.~(\ref{eq:SNFOM}) asks whether that ratio
reaches unity at the intensity required for one radian of phase. These comparisons answer different
questions. At 100\um, for example, the depletion parameters at 1.95 and 2.15\um\ are nearly equal
(0.133 and 0.130), yet the ratio of upper to lower intensity bounds is larger at 1.95\um\ (3.48 versus
2.81). The first quantity is set by the NFOM at \Ieng, the second by the NFOM at \Idep, where three-photon
absorption dominates the loss and favors 1.95\um\ (Section~\ref{sec:intervals}). Both wavelengths provide a wider intensity range than 1.55\um\ for the higher Kerr coefficients
(Table~\ref{tab:intervals}). The absolute value of $n_2$ determines whether
$\Ikm$ exists at the focal depths of interest, as it does for two of the three data sets, but not the position of the favorable spectral range (Section~\ref{sec:tolerance}).

The depletion parameter preselects the wavelength, not a processing window. The condition $S\le1$ is not necessary for excitation: geometric focusing (Section~\ref{sec:gaussSi}) and prepared
carriers~\cite{Wang2025,Blothe2025} concentrate excitation without Kerr assistance. Nor is it sufficient: once nonlinear propagation begins, diffraction, self-focusing,
absorption, dispersion and carrier feedback make the intensity evolve, and as it rises,
the higher-order losses become more important and the first NFOM ridge flattens
(Fig.~\ref{fig:nfom}(b)). A processing window must therefore be established along the
nonlinear trajectory of the pulse. In the 2.09-$\upmu$m experiment~\cite{Demesh2026}, this window extends
from the modification threshold to about four times the threshold energy, where energy delocalization prevents
modification, and uniform features form only up to 1.7 times the threshold.

The propagation scan illustrates this distinction. Kerr-induced reshaping appears where
$\Ikm$ exists and is absent where it is empty (Section~\ref{sec:arrival}), whereas the
carrier density in the focal plane does not follow $\Ikm$ (Section~\ref{sec:propsummary}).
The depletion parameter thus identifies the wavelengths that allow Kerr refraction to act
before depletion; focusing, pulse duration and the propagation itself determine how strong and
how compact the excitation becomes.

\subsection{Carrier generation and its feedback on the pulse}
\label{sec:feedback}

Pre-focal carrier
generation and the abrupt generation near the focus (Section~\ref{sec:burst}) have opposite consequences. Carriers generated over an extended path before the target are detrimental, because they absorb and defocus the
remaining pulse. A steep final rise is compatible with localization, provided that the
pre-focal loss is small. Once the density becomes
large, carrier absorption and defocusing prevent further growth of the intensity, which explains the saturation in Section~\ref{sec:durenergy}. The carriers therefore indicate strong local excitation and provide the negative feedback that limits field concentration. Peak carrier density and deposited energy need not share the
same wavelength dependence, because free-carrier absorption grows roughly as
$\lambda^2$ (Section~\ref{sec:inputs}; see also Section~\ref{sec:interface}). Our calculations do not resolve the lattice response and do
not show that the largest carrier density is the best condition for a permanent
modification.

\subsection{Pulse duration and focusing control the same balance}
\label{sec:control}

\emph{Duration.} In the analytical model, the band gap changes the limiting durations by
about an order of magnitude. For $L=100\um$, \taucl\ is 0.6~ps at 1.55\um\ and 8--9~ps at 1.95 and 2.15\um, and \tauclr, which includes carrier refraction, is 0.035~ps and 0.2--0.3~ps.
The reason is the same in both cases: the vanishing of $\beta_2$ near the two-photon
edge removes both the two-photon contribution to the depletion parameter and the dominant source of
carriers. These are local limits for an undeformed pulse.
The propagation analysis gives a different observable: in the tight-focusing scan at
1.55\um, the on-axis density in the nominal plane is highest after the 1-ps pulse among
0.1, 1 and 5~ps (Section~\ref{sec:durenergy}). Filamentation
measurements in Si and three other semiconductors showed that the peak fluence grows
only as $\sqrt\tau$~\cite{Chambonneau2026}, and duration thresholds reported for
Si span a broad range and depend on focusing and on the temporal contrast of the
source~\cite{Das2020,Mareev2020,Wang2020PRR}. A duration recommendation requires a
calculation in which the limiting duration and the carrier yield are evaluated for the same
configuration.

\emph{Relation to the 5-ps experiments.} The 5-ps result at 2.09\um~\cite{Demesh2026}
can be compared with the criterion at its reported parameters. The smallest features were written at NA 0.85 with
pulses of about 1.2\uJ. To allow for surface reflection and losses in the objective, we let 25--100\% of this energy
enter Si. The peak power inside Si is then 0.06--0.23~MW, 4--20 times \Pcr\ at 1.95 and 2.15\um. Unlike at the
power $0.34\,\Pcr$ of Table~\ref{tab:gauss}, the Kerr phase then builds up ahead of the focus. For an undistorted converging beam and
focus depths of 100--280\um\ (\ref{app:gauss}), it reaches one radian 20--120\um\ before the focus with the higher Kerr
coefficients of 1.95 and 2.15\um, where the multiphoton depletion estimate is only 0.10--0.34. With the coefficients of
1.55\um\ this estimate is 0.63--0.87, and at 2.55\um\ depletion comes first. The preference for 1.95--2.15\um\ in
Table~\ref{tab:intervals} thus holds over the whole range of power considered. The $n_2$ values of Bristow et al.\ give the same order, with estimates of 0.18--0.72 at 1.95 and 2.15\um\ and 0.75--1.13 at 1.55\um. With the lower Kerr
coefficients, depletion comes first at every wavelength.

Pulse duration is the stronger constraint. For the same beams the refraction-inclusive limiting duration at 1.95
and 2.15\um\ is 0.02--0.36~ps, more than ten times shorter than the pulse. A permanent
feature can therefore form under conditions for which the local model no longer predicts a net focusing phase of
one radian at the pulse peak. An earlier part of the pulse may experience Kerr focusing before carriers
accumulate, and the focusing optics can still concentrate the field. In the present estimate the net phase stays
below 0.4~rad throughout the pulse. The estimate assumes an undistorted beam, however, and does not exclude a stronger Kerr effect in the
propagating field.

The reported dependence of the modification depth on pulse energy matches the expected direction for Kerr focusing. The
depth varies linearly with energy, by 11\um\ per microjoule, and at an objective displacement of 80\um\ the features move
from 280 to 268\um, toward the entrance surface, as the energy increases (Fig.~2 of Ref.~\cite{Demesh2026}). This shift
does not measure the Kerr phase, because the plane at which a focused beam first reaches a given fluence also moves toward
the source as the energy increases. Kerr assistance is also not a
prerequisite for modification: single 43-ps pulses at 1.55\um\ and NA 0.85 modify Si~\cite{Blothe2024}, although
the limiting durations at that wavelength do not exceed 1.9~ps and $\Ikm$ is empty for this focusing
(Table~\ref{tab:gauss}). Testing the relative weight of these contributions requires propagation calculations at
the experimental pulse duration, incident energy, depth and numerical aperture, which the present
calculations do not cover.

\emph{Focusing.} Identifying $L$ with an undistorted Gaussian focus
(Section~\ref{sec:gaussian}) turns the Kerr contribution into a power condition, $\Phi=1$ at
$P=0.34\,\Pcr$, consistent with the power scale of self-focusing~\cite{FibichGaeta2000}; the depletion parameter adds the requirement that multiphoton depletion remain small at this power. Tighter focusing shortens the pre-focal path, the part of the propagation before the
focus over which the intensity is high enough for multiphoton absorption and carrier
defocusing to act. For a Gaussian focus it is of the order of the Rayleigh range, tens
of micrometers at NA 0.25 and a few micrometers at NA 0.85. This is a principal
motivation for extending earlier studies at low numerical aperture to tighter focusing~\cite{Zavedeev2016,Richter2020}.
The Kerr phase, however, is then accumulated over the same shorter path at a higher
intensity, which strengthens three- and four-photon absorption relative to it
(Section~\ref{sec:gaussSi}). Table~\ref{tab:gauss} quantifies the balance: for a paraxial NA
of 0.85, the Gaussian-focus depletion parameter exceeds unity at every sampled wavelength except 1.95\um,
so Kerr assistance at the power $0.34\,\Pcr$ is largely, but not entirely, removed. At NA 0.25, the classification
of Table~\ref{tab:intervals} is recovered. The several-picosecond
minimum duration found at 1.55\um\ and NA 0.85~\cite{Das2020} belongs to a regime in which the
criterion gives an empty $\Ikm$. Tight focusing and nonlinear collapse also
raise the importance of nonparaxial terms (Section~\ref{sec:aberration}). A larger $L$
lowers the intensity needed for the same phase and so reduces the relative contribution of
higher-order absorption. This concerns prescribed constant-area lengths and is not a
recommendation to weaken focusing in an experiment.

\emph{Beyond a single pulse.} A seed pulse can prepare a carrier population before
the writing pulse~\cite{Wang2025}, and double pulses make delay and polarization
independent variables~\cite{Blothe2025}. In such schemes the carriers are part of the
preparation, and a depletion parameter without carriers, or the single-pulse carrier terms of
Eqs.~(\ref{eq:effective}) and~(\ref{eq:refr}), cannot replace a time-dependent
description.

\subsection{Aberration and morphology}
\label{sec:aberration}

The paraxial--nonparaxial comparison and the calculated ring structures and isosurfaces
(Section~\ref{sec:rings} and Supplementary Section~\ref{app:morph}) suggest that a narrow axial maximum can
coexist with a complex radial--temporal structure, produced jointly by geometric
aberration, Kerr phase accumulation and carrier-induced phase modulation. Because the
carriers accumulate through the pulse, its leading and trailing parts experience different
effective focusing, and a description by a static aberration is insufficient once the feedback
is strong. Deliberate compensation of aberrations of different origins made single-pulse writing repeatable~\cite{Chambonneau2021PRR}, precompensation of
the nonlinear focal shift optimized semiconductor--metal
welding~\cite{Chambonneau2021LPR}, and spatial beam shaping with anisotropic seeding
produced buried nanogratings~\cite{AsgariSabet2024}. Morphology must therefore be
evaluated independently of the axial carrier peak. Rings and satellite maxima are not,
however, always detrimental: temporal satellites can deposit energy into the same
spatial region, spatial satellites matter only if they contribute enough excitation,
and intentionally extended or patterned structures may exploit them.

\subsection{Localization measures and a sequence of independent tests}
\label{sec:measures}
\label{sec:criterion}

Weak pre-focal excitation, abrupt carrier generation and compact
excitation can be quantified by reproducible measures. Let
$\rho_f(r,z)=\rho(r,t_{\rm end},z)$ be the carrier distribution after the pulse,
$M(z)=\max_r\rho_f(r,z)$, and $z_*$ the position of its maximum. With $[z_-,z_+]$ the
connected half-maximum interval containing $z_*$, define
\begin{equation}
\label{eq:diag}
\ell_\rho=z_+-z_-,\qquad
D_{\rm pre}=1-\frac{\mathcal E(z_-)}{\mathcal E(z_{\rm in})},\qquad
w_\rho^2=\frac{\int r^2\rho_f(r,z_*)\,r\,dr}{\int\rho_f(r,z_*)\,r\,dr},
\end{equation}
where $\mathcal E(z)$ is the pulse energy crossing the plane $z$ and $z_{\rm in}$ the
entrance plane inside the material, so that interface transmission is not counted as
depletion. For moderately focused fields $\mathcal E(z)=2\pi\iint I\,r\,dr\,dt$; for
strongly nonparaxial fields it should be computed from the axial Poynting flux.
$\ell_\rho$ measures the longitudinal extent of the carrier-density peak, $D_{\rm pre}$ the energy lost
before it, and $w_\rho$ its transverse size; $\ell_\rho/L$ and $w_\rho/w_f$ are
dimensionless and comparable across configurations. Half-maximum widths do not capture weak, broad wings or satellite maxima, so for a compact processing target we add a containment
measure,
\begin{equation}
\label{eq:contain}
\eta_V=\frac{\int_VQ_{\rm abs}\,dV}{\int Q_{\rm abs}\,dV},
\end{equation}
the fraction of the absorbed energy, with the density $Q_{\rm abs}$ of Eq.~(\ref{eq:Qabs}), that is deposited inside a specified target volume $V$.

The depletion parameter and these measures form a sequence of tests that are evaluated
independently:
\begin{equation}
\label{eq:chain}
\begin{array}{ccccc}
\boxed{\begin{array}{c}\text{1. Preselection}\\ \text{(analytical model)}\\[1pt]
 S\le1\ \text{or}\ S_G\le1\\ \tau\le\tauclr\end{array}}
&\rightarrow&
\boxed{\begin{array}{c}\text{2. Longitudinal}\\ \text{(propagation)}\\[1pt]
 D_{\rm pre},\ \ell_\rho\\ z_*-\finside\end{array}}
&\rightarrow&
\boxed{\begin{array}{c}\text{3. Transverse, containment}\\ \text{(propagation)}\\[1pt]
 w_\rho,\ \eta_V\\ Q_{\rm abs}\end{array}}
\end{array}
\end{equation}
Each test requires its own calculation: passing one does not imply passing the next, and
failing the first does not exclude excitation by geometric focusing or prepared
carriers. A control calculation without Kerr refraction ($n_2=0$) at the same energy, duration and
focusing would show how much of the outcome of tests 2 and 3 is Kerr-assisted. The
analysis of Sections~\ref{sec:theory} and~\ref{sec:Si} evaluates the first test from a
coefficient table; the propagation results of Section~\ref{sec:propagation}
illustrate what the second and third must quantify.

The spectral prediction can also be tested in experiment. A discriminating experiment would
compare isolated sites at 1.55, 1.965, 2.09 and 2.55\um\ at the same depth, with matched linear focal
dimensions and pulse duration. An energy scan at each wavelength would locate the onset of permanent
modification. Measuring the nonlinear focal shift~\cite{Chambonneau2021LPR} and the axial
extent of excitation alongside the final feature dimensions would test whether the spectral advantage
coincides with stronger self-focusing. At 2.09\um\ the dependence of the modification depth on pulse energy has been
reported~\cite{Demesh2026}; the same measurement at the other wavelengths would complete the comparison.

\subsection{From electronic excitation to material response}
\label{sec:interface}

The criterion does not describe the material response. The calculated field determines
the local intensity history, which generates an electron--hole population and deposits
energy; that electronic state is the starting point of electron--phonon coupling, heat
transport, phase transformation, stress and resolidification. The electronic state is
not specified by $\rho$ alone. Within the adopted absorption model, the optical energy
deposited per volume is
\begin{equation}
\label{eq:Qabs}
Q_{\rm abs}(r,z)=\int\Big[\sum_K\beta_KI^K+\sigma_c\rho I\Big]\,dt
\qquad(\mathrm{J\,m^{-3}}),
\end{equation}
whose evaluation must be consistent with the implemented currents and any saturation
factors; a materials model may additionally need the carrier energy or temperature,
transport and relaxation. The sequence from the band structure to the lattice response is
\begin{equation}
\label{eq:transfer}
\begin{aligned}
&\underbrace{E_g,\ \hbar\omega}_{\text{band structure}}\ \rightarrow\
\underbrace{n_2,\ \beta_K}_{\text{nonlinear materials}}\ \rightarrow\
\underbrace{E,\ I\ (\tau,\ \text{focusing})}_{\text{ultrafast photonics}}\ \rightarrow\
\underbrace{\rho,\ Q_{\rm abs}}_{\text{electronic excitation}}\\[4pt]
&\qquad\rightarrow\
\underbrace{\ell_\rho,\ D_{\rm pre},\ w_\rho,\ \eta_V}_{\text{localization}}\
\boxed{\longrightarrow}\
\underbrace{\text{lattice response}}_{\text{materials physics}} .
\end{aligned}
\end{equation}
The boxed arrow marks the step that is not calculated here. This separation avoids the use of the carrier
density as a universal damage threshold and makes the
propagation results directly usable as input to thermal, atomistic or
phase-transformation models. Waveguides~\cite{Blothe2024,Demesh2026},
gratings~\cite{AsgariSabet2024} and in-chip microstructures~\cite{Tokel2017} require
different spatial patterns of structural modification, but in each case the optical
problem supplies the electronic excitation from which those patterns emerge.
Laser-written waveguide lasers in crystalline mid-infrared hosts show how a controlled
internal modification becomes a functional photonic element~\cite{Sorokin2022}.

\subsection{Extension to other semiconductors}
\label{sec:transfer}

The reduced coordinate $x$ expresses the spectral preference independently of the material. The favorable range of 1.95--2.15\um\ in Si corresponds to $x=1.76$--1.94. With the gaps of Ref.~\cite{SzeNg2007}, the same $x$ corresponds to 1.53--1.69\um\ in GaAs, 1.62--1.79\um\ in InP and 3.31--3.65\um\ in Ge. These wavelengths are nominal, because the dispersion functions of direct and indirect gaps differ. The magnitudes of the coefficients also scale with the band gap. In the two-band model, at fixed $x$, $a=2\pi n_2/\lambda\propto E_p^{1/2}/(n_0^2E_g^3)$~\cite{SheikBahae1990} and $\beta_3\propto E_p^{3/2}/(n_0^3E_g^7)$~\cite{Wherrett1984}; measurements on nine direct-gap semiconductors are consistent with the $E_g^{-7}$ dependence~\cite{Benis2020}. Crystals described by this model therefore have the same two-photon contribution $s_2$ at the same $x$, while $\Ieng\propto n_0^2E_g^3/(E_p^{1/2}L)$ and $\ell_3\propto n_0E_p^{1/2}/E_g$. A wider gap thus requires a shorter wavelength and a higher intensity, but not a longer interaction length. These relations, not the values measured in Si, can be transferred to other materials.

The measurements of Chambonneau et al.\ provide a useful test of the absorption component of the criterion~\cite{Chambonneau2026}. For 900-fs pulses in InP and GaAs, tuning from 1.555 to
1.960\um\ moves the photon energy from above to below half the band gap ($x$ rises from 1.69 and
1.79 to 2.12 and 2.25 with the gaps of Ref.~\cite{SzeNg2007}). The minimum absorption order rises
from two to three, pre-focal absorption weakens and the measured peak fluence increases by more than a
factor of ten in both materials. These measurements quantify the fluence available inside the crystal.
They do not establish how much energy the lattice absorbs locally or how small a permanent feature can
be written.

The distinction between maximizing fluence and maximizing Kerr assistance matters here. In InP and
GaAs, the higher fluence was measured on the low-photon-energy side of the two-photon edge, where
the effective critical power extracted from the same experiment was also about ten times
higher~\cite{Chambonneau2026}: the increase in fluence was accompanied by weaker, not stronger, Kerr focusing. The Si propagation scan shows the same
separation: the focal-plane carrier density is highest at 2.55\um, where $\Ikm$ is empty
(Section~\ref{sec:propsummary}). Our Si
calculation favors photon energies slightly above that edge, where the Kerr coefficient remains large. A
scan across the edge in each material could determine whether the maxima of transmitted energy, nonlinear
focusing and spatial confinement coincide. Such a comparison requires independent measurements of
nonlinear refraction and absorption, followed by propagation calculations and the localization tests of
Eq.~(\ref{eq:chain}). The depletion parameter itself applies to any material described by a
positive Kerr coefficient and additive multiphoton losses. The procedure can be transferred, but not the Si
wavelengths: the band gap locates the candidate spectral region, measured coefficients set the intensity, length and pulse duration, and propagation calculations determine how
well the excitation is localized.

\subsection{Limitations and required calculations}
\label{sec:limitations}

\begin{enumerate}
\item \textbf{The coordinate $\boldsymbol{x}$ gives only nominal absorption edges.} Equation~(\ref{eq:x}) neglects phonon assistance (Section~\ref{sec:gap}), excitonic structure, multiple
bands, selection rules, temperature and disorder, and the two-band scaling of
Eq.~(\ref{eq:s2scaling}) is qualitative for indirect-gap Si.
\item \textbf{The classification at 100--250\um\ depends on the absolute Kerr coefficient.} $\Ikm$ exists at 1.95 and 2.15\um\ with the higher coefficients and with those of Bristow et al., whereas with the lower ones it is empty at these lengths at every wavelength (Section~\ref{sec:tolerance}). The position of the favorable spectral range does not depend on this choice.
\item \textbf{The interval $\boldsymbol{\Ikm}$ depends on the prescribed length.} The pointwise condition
$2\pi\,\mathrm{NFOM}\ge1$ is geometry independent, but the existence of $\Ikm$
depends on $L$; the Gaussian mapping of Eq.~(\ref{eq:SG}) holds for an undistorted
focus only, and no single length reproduces every nonlinear integral of a strongly
varying profile.
\item \textbf{The limiting durations are local peak-time estimates.} They assume an
undeformed Gaussian pulse, a long carrier lifetime, a $\lambda^2$-scaled cross-section,
an empirical refraction relation and no impact ionization, and they are not bounds for
a coupled beam.
\item \textbf{Both propagation models are approximate.} The UPPE truncates the
transverse propagator. The NHE--FEM is scalar, omits a mixed derivative that is
not small compared with the retained term for femtosecond pulses, and is an initial-value
problem without validated forward-wave selection. Neither includes Auger
recombination, which matters for the picosecond pulses, or carrier heating.
\item \textbf{The propagation calculations illustrate the criterion; they do not map $\boldsymbol{\Ikm}$.} They
were made at the supercritical powers of single-pulse writing, so their agreement with the criterion concerns the
ranking of the wavelengths (Section~\ref{sec:arrival}), not the limits of $\Ikm$.
\item \textbf{Excitation is not modification.} Neither carrier density nor absorbed
energy specifies the final lattice state; the calculated electronic excitation is the
input to a material-response model (Section~\ref{sec:interface}).
\end{enumerate}

\section{Conclusion}
\label{sec:conclusion}

In this paper we propose a wavelength-selection criterion for Kerr-assisted,
single-pulse subsurface excitation of silicon. We investigated theoretically and numerically
when Kerr self-focusing can concentrate an ultrashort pulse before multiphoton absorption depletes it and
the resulting carriers defocus the trailing field. Building on our intensity-dependent nonlinear figure of
merit (NFOM)~\cite{Richter2022arXiv}, we developed a quantitative test for a prescribed interaction
length. We evaluated the NFOM at the intensity required to accumulate one radian of Kerr phase. In the
constant-area model, the phase and depletion conditions overlap when $2\pi\,\mathrm{NFOM}\ge1$ at that
intensity (Eq.~(\ref{eq:SNFOM})). The following results guide the choice of laser parameters.

\begin{enumerate}
\item \textbf{Wavelength selection.} The preferred wavelengths follow from the band gap: two-photon absorption vanishes toward half the gap, and the Kerr coefficient has its maximum at slightly higher photon energies. Between 1.55 and 2.15\um, the adopted two-photon coefficient
falls by a factor of 65 while the higher estimate of the Kerr coefficient rises by a factor of 2.4. This
combination favors the region between the two- and three-photon absorption peaks, at photon energies slightly above half the band gap. At 2.55\um, even with
two-photon absorption suppressed, the weaker Kerr response and stronger three-photon loss leave no
intensity interval at both 100 and 250\um. At 3.25\um\ the interval disappears when the reported
four-photon loss is included.

\item \textbf{Intensity and power.} For a 100-$\upmu$m interaction length and the higher Kerr
coefficients, the intensity interval spans $(2.10$--$7.33)\times10^{14}$~W\,m$^{-2}$ at 1.95\um\ and
$(2.49$--$6.99)\times10^{14}$~W\,m$^{-2}$ at 2.15\um. At 2.15\um\ the limiting Kerr phase increases from
3.98~rad at 100\um\ to 6.29~rad at 250\um. At 250\um\ the upper-to-lower intensity ratios increase to 5.08
and 4.42, respectively, compared with 1.61 at 1.55\um. In the Gaussian reference focus, one radian of Kerr
phase requires about 4--5~kW at 1.95 and 2.15\um\ and 43~kW at 2.55\um.

\item \textbf{Pulse duration.} At 100\um, including free-carrier absorption gives limiting durations of
0.63, 9.3 and 8.4~ps at 1.55, 1.95 and 2.15\um, respectively. Adding carrier refraction reduces these
estimates to 35, 280 and 200~fs. At 250\um\ the corresponding limits with both effects are 92, 850 and
1000~fs. These estimates concern the net phase at the pulse peak. For Kerr-assisted excitation they favor
sub-picosecond pulses, but they do not set an upper duration for permanent modification.

\item \textbf{Localization.} Under moderate focusing, the simulations show temporal splitting before the
focus at 1.55--2.15\um. At 2.55\um\ the splitting disappears, yet the focal-plane carrier density is highest.
Under tight focusing, the focusing optics concentrate the field; the interval is empty at most
wavelengths, and the wavelength dependence largely disappears. In the strongly supercritical case,
self-focusing precedes abrupt carrier generation with an axial full width at half maximum of 31\um. In the
energy scan, a tenfold increase in pulse energy raises the focal intensity by at most 10\%. Rings and secondary
maxima further limit the usefulness of the on-axis peak as a measure of feature size.

\item \textbf{Band-gap trend and absolute values.} Three reported sets of Si Kerr coefficients differ by up to a factor of seven near 2\um, but all of them place the Kerr maximum between 1.8 and 2.1\um\ and give the shortest critical interaction lengths at 1.95 and 2.15\um. The absolute values determine these lengths. In the constant-area model, the critical interaction
length is the minimum distance over which a pulse of constant intensity can accumulate one radian of Kerr phase
without exceeding the multiphoton depletion limit (Section~\ref{sec:budget}, Eq.~(\ref{eq:Lcrit})). With the higher coefficients and with those of Bristow et al.~\cite{Bristow2007} it is 7--23\um\ at 1.95 and 2.15\um. Using the
lower published Kerr coefficients and the absorption coefficients in Table~\ref{tab:inputs}, we obtain critical
lengths of 0.36~mm at 1.95\um, 0.66~mm at 2.15\um\ and 4.7~mm at 2.55\um\ (Section~\ref{sec:tolerance},
Fig.~\ref{fig:length}(b)). Thus, 1.95 and 2.15\um\ require a much shorter interaction length than 2.55\um,
and at 1.55\um\ no length suffices. Even so, at both lengths examined in Section~\ref{sec:intervals} (100
and 250\um), none of the wavelengths then admits an intensity that satisfies both conditions. Measuring
Kerr refraction and two- and three-photon absorption on the same Si samples near 2.1\um\ would make the predicted lengths and intensities quantitative.
\end{enumerate}

The criterion favors 1.95--2.15\um\ for Kerr-assisted single-pulse writing in Si, a range
that includes 2.09\um.
Richter et al.\ identified 2.09\um\ as particularly favorable~\cite{Richter2020}, and subsequent
experiments demonstrated single-pulse writing at this wavelength~\cite{Demesh2026,Tolstik2022CLEO}. Demesh et
al.\ obtained buried features as small as $0.7\um\times1.1\um$ with 5-ps pulses~\cite{Demesh2026}. The model
does not single out 2.09\um\ within the range: for 100\um\ the intensity interval is wider at 1.95\um. At the focusing and pulse energy reported for this experiment, and with the higher Kerr coefficients, the Kerr phase
reaches one radian before the focus at a depletion estimate below 0.35, but the pulse is more than ten times longer than the
refraction-inclusive limit. This
comparison motivates a time-resolved test of whether the leading edge concentrates the field before
carrier defocusing develops under the experimental conditions.

The choice of wavelength does not rest on the absolute values of the nonlinear coefficients. It follows from the ratio of the band gap to the photon energy, $x=E_g/\hbar\omega$, which controls both the decrease of two-photon absorption and the maximum of the Kerr coefficient. For this reason, it can be transferred to other semiconductors. The absolute coefficients, which must be measured for each material, set the intensity, interaction length and pulse duration at which this spectral advantage can be used.

The practical design principle is to select a wavelength at which strong Kerr refraction coincides with weak
combined loss at the intended writing intensity. A direct comparison of 1.965 and 2.09\um\ under matched pulse and
focusing conditions would quantify the contribution of wavelength to the observed difference in writing
performance. The band gap guides the spectral search. The intensity-dependent NFOM ranks candidate wavelengths, and
propagation determines how tightly the excitation is confined. Measurements in Ge, InP and
GaAs~\cite{Chambonneau2026} provide a basis for testing how far this approach extends beyond silicon.

The analysis ends at the electronic excitation. It describes where the pulse generates carriers and deposits
energy, but not how the lattice responds through heating, melting, phase transformation and stress; the calculated
carrier density and absorbed energy density are the starting conditions for such a material model. Within these
limits, the criterion provides an inexpensive first selection of wavelength, pulse duration, energy and focusing
from measurable material constants, before propagation calculations and experiments. It thereby supports the
development of three-dimensional photonic and electronic architectures inside Si
wafers~\cite{Tokel2017} and, with measured coefficients, inside other semiconductors.

\section*{CRediT authorship contribution statement}
\textbf{Roland Richter:} Conceptualization, Methodology, Formal analysis, Investigation, Writing -- original draft.
\textbf{Vladimir L. Kalashnikov:} Conceptualization, Methodology, Formal analysis, Investigation, Writing -- original draft. \textbf{Irina T. Sorokina:} Conceptualization, Writing -- review \& editing, Supervision, Funding acquisition.

\section*{Declaration of competing interest}
I.~Sorokina is affiliated with ATLA Lasers AS. The authors declare no other known
competing financial interests or personal relationships that could have appeared to
influence the work reported in this paper.

\section*{Data availability}
The Supplementary Material at the end of this article contains the sensitivity analysis for the material coefficients, the general-form PDE implementation of the NHE--FEM model,
supplementary propagation data and NHE--FEM morphology (Sections~\ref{app:tolerance}--\ref{app:morph}). The
adopted coefficient table, the values read from Ref.~\cite{Bristow2007}, the Python script that generates the analytical figures and tables (reduced\_model.py, with its output numbers.txt), the script for the converging-beam estimates of Sections~\ref{sec:arrival} and~\ref{sec:control} (converging\_beam.py) and the script that reads the
quoted propagation values from the vector figures (figure\_readout.py, with its output readout.txt) are available on Zenodo (\href{https://doi.org/10.5281/zenodo.25637850}{doi:10.5281/zenodo.25637850}). The propagation
model files and field arrays are available from the corresponding author on reasonable
request.

\section*{Declaration of generative AI and AI-assisted technologies in the
manuscript preparation process}
During the preparation of this work the authors used ChatGPT (OpenAI) and Claude
(Anthropic) to assist with literature discovery, manuscript restructuring and
language editing, preparation of analytical derivations, and development of the
Python code used for the analytical calculations and figure readings, and checking the manuscript against the journal guidelines.
The authors take full
responsibility for the content of the published article. The equations, assumptions,
code and verification procedures are provided explicitly to permit independent
assessment.

\section*{Acknowledgements}
The authors thank Cord Arnold, Andreas Erbe, Miroslav Kolesik, Jeffrey Brown, Arnaud
Couairon and Vladimir Fedorov for useful discussions.

\section*{Funding}
This work was supported by the Research Council of Norway [grant numbers 255003
(KerfLessSi), 326503 (MIR) and 303347 (UNLOCK)]; the European Union's Horizon 2020
research and innovation programme [Marie Sk{\l}odowska-Curie grant agreement number
713694 (MULTIPLY)]; the European Research Council [Advanced Grant number 740355
(STEMS)]; and ATLA Lasers AS.

\appendix

\section{Analytical details}
\label{app:analytic}

\subsection{Depletion parameter and critical length}
In normalized variables $u=aLI$ and $s=z/L$, Eq.~(\ref{eq:slice}) becomes
\begin{equation}
\frac{du}{ds}=-c_2u^2-c_3u^3-c_4u^4,\qquad \frac{d\Phi}{ds}=u,\qquad
c_K=\frac{\beta_K}{a^{K-1}L^{K-2}} ,
\end{equation}
so the same three numbers determine the condition $S=c_2+c_3+c_4\le1$ and the
exact phase. For a required undepleted phase $\Phi_*$ and a maximum depletion estimate $\mathcal A_*$, the criterion generalizes to $\sum_K c_K\Phi_*^{K-1}\le\mathcal A_*$. In the notation of Section~\ref{sec:budget}, $S\le1$ is equivalent to
$(1-s_2)L^2-\ell_3L-\ell_4^2\ge0$, which gives Eq.~(\ref{eq:Lcrit}) for $s_2<1$; if $s_2\ge1$ and a
higher-order channel is active, no finite $L$ satisfies the criterion.

\subsection{Single-channel scaling}
\begin{figure}[!htbp]
\centering
\includegraphics[width=\linewidth]{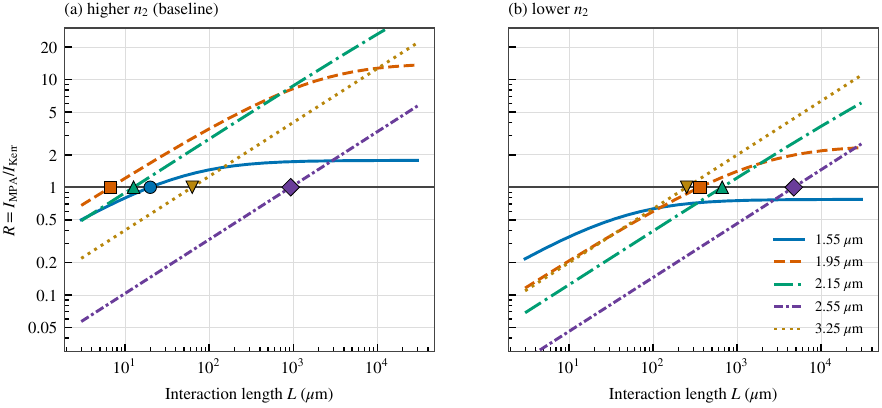}
\caption{Multiplicative width $R$ of $\Ikm$ versus interaction length with the absorption coefficients of
Table~\ref{tab:inputs} and (a) the higher $n_2$ of the baseline or (b) the
lower $n_2$ of Fig.~\ref{fig:nfom}(a). Markers on $R=1$ give \Lcrit\ from
Eq.~(\ref{eq:Lcrit}); for the lower $n_2$ the 1.55-$\upmu$m curve never reaches unity. The 3.25-$\upmu$m curves
omit four-photon absorption.}
\label{fig:length}
\end{figure}

For a single order $K$, $\Idep=(\beta_KL)^{-1/(K-1)}$ and
\begin{equation}
R=a\,\beta_K^{-1/(K-1)}L^{(K-2)/(K-1)} ,
\end{equation}
independent of $L$ only for $K=2$, where $R=a/\beta_2=1/s_2$.
Figure~\ref{fig:length} shows $R(L)$ for the higher and the lower set of $n_2$: the 1.55-$\upmu$m curve
approaches $1/s_2$, which lies below unity for the lower Kerr coefficients; the
three-photon-dominated cases grow as $L^{1/2}$, and markers give \Lcrit.

\subsection{Limiting Kerr phase}
\begin{figure}[!htbp]
\centering
\includegraphics[width=\linewidth]{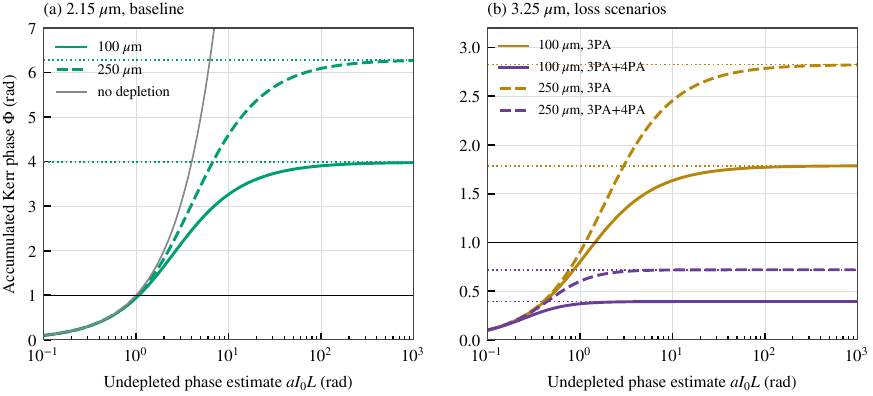}
\caption{Exact Kerr phase from Eq.~(\ref{eq:quad}) versus the undepleted estimate
$aI_0L$. (a) 2.15-$\upmu$m baseline compared with the lossless estimate. (b) 3.25\um\ with
three-photon absorption only and with the added four-photon scenario. Dotted lines
mark the $I_0\to\infty$ limiting values; the black line marks one radian. The asymptotes
belong to the fixed-coefficient model and are not an extrapolation of the Si
response to unlimited intensity.}
\label{fig:phase}
\end{figure}

For a single order $K>2$, $L=(I_1^{1-K}-I_0^{1-K})/[(K-1)\beta_K]$ and
$\Phi=a(I_1^{2-K}-I_0^{2-K})/[(K-2)\beta_K]$; letting $I_0\to\infty$ gives
Eq.~(\ref{eq:ceiling}). For pure two-photon absorption,
$I_1=I_0/(1+\beta_2I_0L)$ and $\Phi=(a/\beta_2)\ln(I_0/I_1)$. The mixed-channel
limiting values follow from Eq.~(\ref{eq:quad}) as $I_0\to\infty$; Fig.~\ref{fig:phase}
shows the exact phase used in Section~\ref{sec:phase}.

\subsection{Gaussian-beam identification}
\label{app:gauss}
For a Gaussian beam with peak intensity $I=2P/(\pi w^2)$ and Rayleigh range
$z_R=\pi w^2n_0/\lambda$, $aIz_R=4\pi n_0n_2P/\lambda^2$. With
$\Pcr=3.77\lambda^2/(8\pi n_0n_2)$~\cite{FibichGaeta2000} this is
$aIz_R=1.885\,P/\Pcr$, independent of $w$; with $n_0=3.476$, 3.453, 3.446, 3.437
and 3.428 from Ref.~\cite{Li1980}, $\Pcr=18.0$, 11.2, 14.6, 126 and 231~kW at the
five wavelengths. For Eq.~(\ref{eq:gaussint}),
$\int_{-\infty}^0[1+(z/z_R)^2]^{-n}dz=z_R\int_{-\pi/2}^0\cos^{2n-2}\theta\,d\theta$
with $z=z_R\tan\theta$, which is $\pi z_R/2$, $\pi z_R/4$ and $3\pi z_R/16$ for $n=1$, 2
and 3. $\Phi=1$ fixes $I_0=2/(\pi az_R)$, which gives Eq.~(\ref{eq:SG}) and
$P=\Pcr/2.96=0.34\,\Pcr$. The fixed-NA Rayleigh ranges of Table~\ref{tab:gauss} use
$w=\lambda/(\pi\,\mathrm{NA})$; the fixed-waist values use $w_f=1.55\um/(\pi g_{1550})$.

At a power far above $0.34\,\Pcr$ the Kerr phase builds up ahead of the focus, where $I\simeq I_0z_R^2/d^2$ at
the distance $d\gg z_R$. For a beam that enters Si at a distance $D$ before the focus, $\Phi=1$ is reached at
\begin{equation}
\label{eq:d1}
\frac{1}{d_1}=\frac{1}{z_1}+\frac{1}{D},\qquad z_1=\frac{2}{\pi}\,\frac{P}{0.34\,\Pcr}\,z_R ,
\end{equation}
and the multiphoton depletion estimate accumulated up to this point is
\begin{equation}
\label{eq:A1}
\mathcal A_1=s_2+\frac{\ell_3z_1^2}{3}\left(\frac{1}{d_1^3}-\frac{1}{D^3}\right)
\end{equation}
for $\beta_4=0$. The values of Section~\ref{sec:control} use $\tau=5$~ps and $P=0.94\,\eta E/\tau$, where
$E=1.2\uJ$ and $\eta=0.25$--1 is the fraction of this energy that enters Si. They cover $D=100$, 170 and 280\um\ and two
focal spots, $w=\lambda/(\pi\,\mathrm{NA})$ at NA 0.85 and the diameter of 2\um\ quoted in Ref.~\cite{Demesh2026}. The
product of $n_0$ and the objective displacement gives $D\simeq170\um$ for the smallest features (50\um) and 276\um\ for a displacement of
80\um, where the modifications were found at 268--280\um. In every case $\mathcal A_1$ is smaller at 1.95 and
2.15\um\ than at 1.55\um, and exceeds unity at 2.55\um. Carriers are included as in Eq.~(\ref{eq:refr}), at fixed peak power and with the density
accumulated up to each time. The values of Section~\ref{sec:arrival} for tight focusing follow from the same estimate with $P=0.50$--0.94~MW, $D=100$ and 250\um\ and $w_f=0.58\um$. The geometric phase of the converging wavefront, taken at the $1/e^2$ intensity radius, is $d/z_R$.

\subsection{Carrier term}
\label{app:carriers}
For $I(t)=I_0\exp(-4\ln2\,t^2/\tau^2)$, integrating
$d\rho/dt=\sum_K\beta_KI^K/(K\hbar\omega)$ to the pulse peak gives
$\rho(0)=\sum_K\kappa_K\beta_KI_0^K\tau/(K\hbar\omega)$ with $\kappa_K$ as in
Eq.~(\ref{eq:effective}): $\kappa_2=0.376$, $\kappa_3=0.307$. The free-carrier loss
$\sigma\rho I$ is then of order $K+1$ in $I_0$, which yields
Eq.~(\ref{eq:effective}). Evaluating Eq.~(\ref{eq:S}) with the effective
coefficients gives Eqs.~(\ref{eq:tauS}) and (\ref{eq:taumax}). For
Eq.~(\ref{eq:refr}) the same peak-time density is inserted into the Soref--Bennett
relation; the phase condition is evaluated on a logarithmic intensity grid between
$\Ieng/2$ and the absorption-limited $\Idep(\tau)$, and \tauclr\ is found by
bisection.

\subsection{Numerical checks}
Positive roots of Eq.~(\ref{eq:endpoints}) were checked against
Eq.~(\ref{eq:S}) and the critical lengths against direct root finding. The
numerically integrated limiting phases reproduce $\Phi_\infty=\sqrt2R$ for the pure
three-photon cases to thirteen significant digits; the proportionality of $R$ to
$n_2$ was verified numerically, and Eq.~(\ref{eq:SG}) agrees with direct quadrature of
Eq.~(\ref{eq:gaussint}) to six digits. These checks establish the consistency of the analytical
calculations, not validation of a beam-propagation model.

\bibliographystyle{elsarticle-num}
\bibliography{bibliography_jolt}

\supplement

\noindent Sections~\ref{app:tolerance}--\ref{app:morph} give the
sensitivity to the material coefficients, the general-form implementation of the NHE--FEM model,
supplementary propagation data and the calculated NHE--FEM morphology. Numbers with the prefix
S refer to this Supplementary Material; section, figure, table and equation numbers without it refer
to the main text. Citations refer to the common reference list.

\section{Sensitivity to the material coefficients}
\label{app:tolerance}

\begin{figure}[!htbp]
\centering
\includegraphics[width=\linewidth]{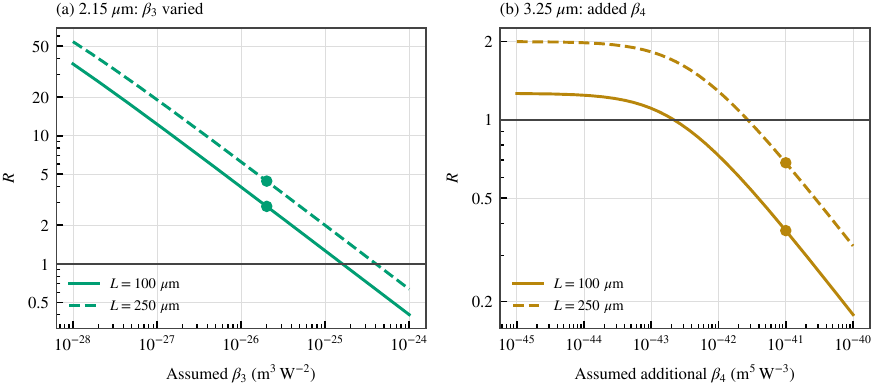}
\caption{Sensitivity of $R$. (a) Three-photon coefficient varied at 2.15\um\ with
$n_2$ and $\beta_2$ fixed and $\beta_4=0$; dots mark Table~\ref{tab:inputs}. (b)
Additional four-photon coefficient at 3.25\um\ with the baseline $\beta_3$; dots mark
the $10^{-41}$~m$^5$\,W$^{-3}$ scenario. The curves show the dependence of the model on the coefficients, not
measured uncertainty distributions.}
\label{fig:sensitivity}
\end{figure}

In Fig.~\ref{fig:sensitivity}(a), $\beta_3$ is varied through and beyond
$\beta_{3,\lim}$ at 2.15\um; the adopted value is 8--20 times smaller than this limit. In Fig.~\ref{fig:sensitivity}(b), the added $\beta_4$ is varied at 3.25\um, which shows that the intensity interval $\Ikm$ (Section~\ref{sec:budget}) disappears at the $\beta_{4,\lim}$ values of
Section~\ref{sec:tolerance}.

\section{General-form PDE implementation of the NHE--FEM model}
\label{app:fem}

The state vector $\mathbf u=(u_1,u_2,\rho)^T$ with $\psi=u_1+iu_2$ and
$I=u_1^2+u_2^2$ is evolved in the form of the General Form PDE interface of COMSOL
Multiphysics~\cite{COMSOLgen}, $e_a\partial_t^2u+d_a\partial_tu+\nabla\cdot\Gamma=f$,
\begin{equation}
\label{eq:fempde}
\mathbf e\,\partial_z^2\mathbf u+\mathbf d\,\partial_z\mathbf u
+\partial_r\boldsymbol\Gamma_r+\partial_\tau\boldsymbol\Gamma_\tau=\mathbf f,
\qquad
\mathbf e=\begin{pmatrix}0&1/(2k_0)&0\\-1/(2k_0)&0&0\\0&0&0\end{pmatrix},
\quad \mathbf d=\mathrm{diag}(1,1,0),
\end{equation}
in which the solver's time variable is the propagation coordinate and the two mesh
coordinates are $r$ and $\tau$. The fluxes are
\begin{equation}
\boldsymbol\Gamma_r=\Big(\frac{\partial_ru_2}{2k_0},\,-\frac{\partial_ru_1}{2k_0},\,0\Big)^T,
\qquad
\boldsymbol\Gamma_\tau=\big(-B\partial_\tau u_2,\,B\partial_\tau u_1,\,\rho\big)^T,
\end{equation}
and the source, with $\ell(I)=b_2I+b_3I^2$ and $s_c=\sigma_c\rho/2$, is
\begin{equation}
\begin{aligned}
f_1&=-\frac{\partial_ru_2}{2k_0r}-aIu_2-\ell(I)u_1-s_c(u_1-\omega_0\tau_cu_2),\\
f_2&=+\frac{\partial_ru_1}{2k_0r}+aIu_1-\ell(I)u_2-s_c(u_2+\omega_0\tau_cu_1),\\
f_3&=\Lambda\rho I+\frac{\Pi_2}{2}I^2+\frac{\Pi_3}{3}I^3 .
\end{aligned}
\end{equation}
The $1/r$ terms are the cylindrical part of $r^{-1}\partial_r(r\Gamma_r)$ placed in
the source; they are geometric, not an additional nonlinearity, and are evaluated
through their regular limit on the axis. They are correct for a Cartesian $(r,\tau)$
divergence and must not duplicate cylindrical terms generated by an axisymmetric
interface. Since $e_{33}=d_{33}=0$ and $\Gamma_{\tau,3}=\rho$, the third equation is
exactly Eq.~(\ref{eq:femcarrier}). The mixed derivative is absent because $\mathbf e$
and $\mathbf d$ contain no coupling between $\partial_z$ and $\partial_\tau$; the
paraxial reference sets $\mathbf e=0$. In the linear, time-independent limit a
transverse Fourier component obeys
$\partial_z\psi-(i/2k_0)(\partial_z^2-k_\perp^2)\psi=0$, whose roots
$q_\pm=-k_0\pm(k_0^2-k_\perp^2)^{1/2}$ are the forward wave, which confirms the relative
signs, and the backward wave discussed in Section~\ref{sec:fem}.

The local examples use a Gaussian transverse and hyperbolic-secant temporal envelope,
\begin{equation}
\psi(r,\tau,0)=\sqrt{I_0}\,\exp(-r^2/w^2)\,\mathrm{sech}(\tau/t_0)\,
\exp\!\big[i\phi_0-ik_0r^2/(2R_c)\big],
\end{equation}
with $w$ the $1/e^2$ intensity radius, $R_c$ the wavefront radius of the converging
beam and $\phi_0$ the Gouy phase; for a paraxial waist $w_0$ at distance $d$,
$z_R=k_0w_0^2/2$, $w=w_0[1+(d/z_R)^2]^{1/2}$ and $R_c=d[1+(z_R/d)^2]$. For this pulse,
the physical peak power is $P_{\rm pk}=\pi w^2I_0/2$, the energy $2t_0P_{\rm pk}$ and
the intensity FWHM $1.763\,t_0$. The quoted $P_0$ values are the input-power parameters
of the calculations. The second initial datum is
$\partial_z\psi|_{z=0}=0$, an imposed choice rather than the forward angular-spectrum
condition $\partial_z\widehat\psi=i[(k_0^2-k_\perp^2)^{1/2}-k_0]\widehat\psi$, and the
carriers start from $\rho(r,\tau_{\min},z)=\rho_{\rm bg}$.

\begin{figure}[!htbp]
\centering
\includegraphics[width=0.46\linewidth]{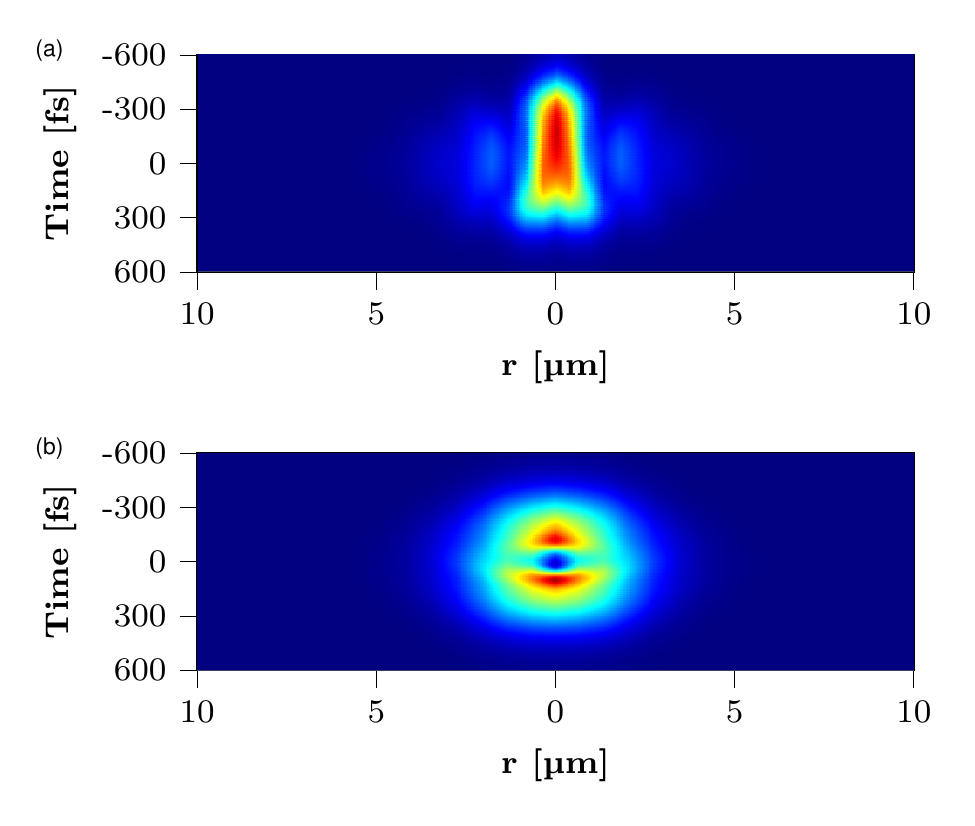}
\caption{(a) Paraxial and (b) nonparaxial NHE--FEM intensity (radius versus local
time) at $z=670\um$ for $\lambda=2.00\um$, $t_0=250$~fs, $P_0=0.5$~MW,
$\finside=700\um$, $g=0.1$, $w_0=6.4\um$. The mixed derivative is omitted in both;
only the term $\partial_z^2\psi$ is switched on or off. The panels have no common color scale, so only
the morphology is compared.}
\label{fig:nonparaxial}
\end{figure}

Figure~\ref{fig:nonparaxial} shows the intensity contour plots discussed in
Section~\ref{sec:rings}: the same input and carrier model with and without
$\partial_z^2\psi$.

\section{Supplementary propagation data}
\label{app:propdata}

\begin{figure}[!htbp]
\centering
\includegraphics[width=0.62\linewidth]{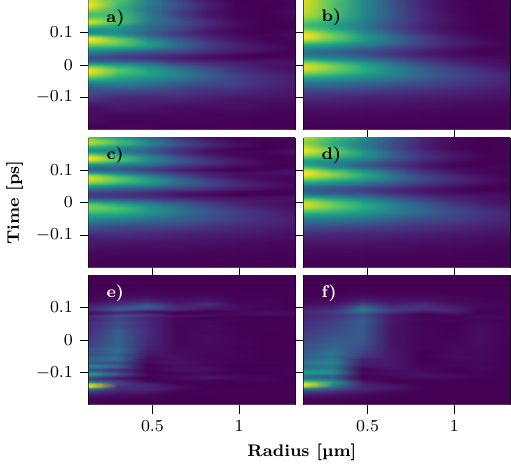}
\caption{UPPE intensity maps near the two-photon edge, $t_0=100$~fs, $E_0=100$~nJ,
focal plane. Left: 1.95\um; right: 2.15\um. Rows (a,b) and (c,d):
$g_{1550}=0.25$ with $\finside=100$ and $250\um$; row (e,f): $g_{1550}=0.85$,
$\finside=250\um$. Axes and color scales as in Fig.~\ref{fig:survey}.}
\label{fig:ridge}
\end{figure}

\begin{figure}[!htbp]
\centering
\includegraphics[width=0.56\linewidth]{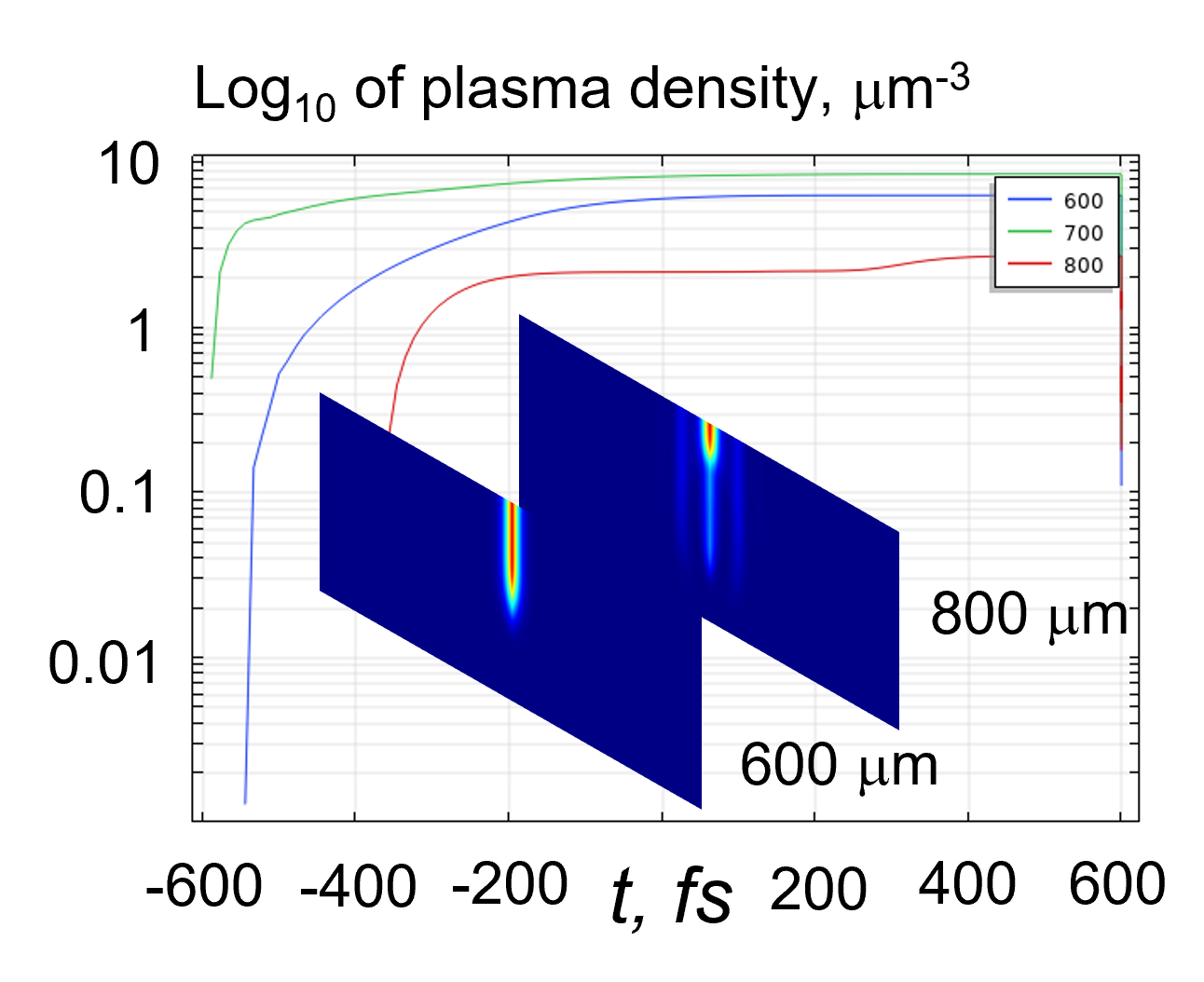}
\caption{Carrier density versus local time at $z=600$, 700 and $800\um$ in the
NHE--FEM calculation of Fig.~\ref{fig:burst} (logarithmic scale), with radius--time
maps at 600 and $800\um$ as insets. At 600 and $700\um$ carriers are produced from
early in the pulse; at $800\um$, beyond the density maximum, they appear later and saturate at
a lower level.
}
\label{fig:histories}
\end{figure}

\begin{figure}[!htbp]
\centering
\begin{subfigure}[b]{0.32\linewidth}\centering
\includegraphics[width=\linewidth]{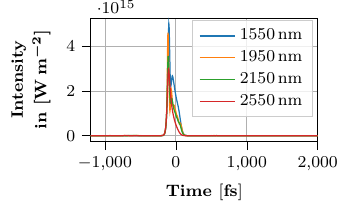}\caption{$I$, 100~fs, 10~nJ}\end{subfigure}\hfill
\begin{subfigure}[b]{0.32\linewidth}\centering
\includegraphics[width=\linewidth]{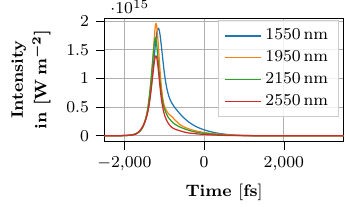}\caption{$I$, 1~ps, 100~nJ}\end{subfigure}\hfill
\begin{subfigure}[b]{0.32\linewidth}\centering
\includegraphics[width=\linewidth]{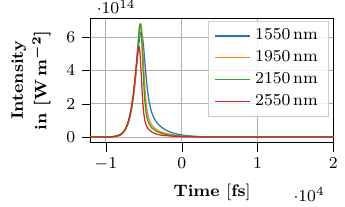}\caption{$I$, 5~ps, 100~nJ}\end{subfigure}\\[4pt]
\begin{subfigure}[b]{0.32\linewidth}\centering
\includegraphics[width=\linewidth]{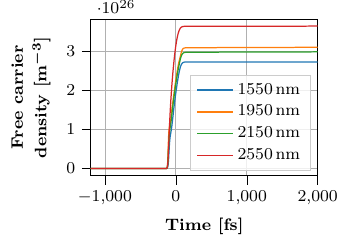}\caption{$\rho$, 100~fs, 10~nJ}\end{subfigure}\hfill
\begin{subfigure}[b]{0.32\linewidth}\centering
\includegraphics[width=\linewidth]{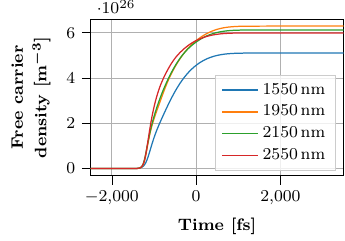}\caption{$\rho$, 1~ps, 100~nJ}\end{subfigure}\hfill
\begin{subfigure}[b]{0.32\linewidth}\centering
\includegraphics[width=\linewidth]{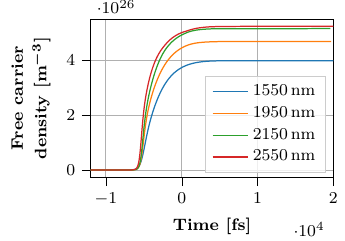}\caption{$\rho$, 5~ps, 100~nJ}\end{subfigure}
\caption{UPPE on-axis intensity (W\,m$^{-2}$) and carrier density (m$^{-3}$) versus
local time (fs) in the focal plane, $\finside=100\um$, $g_{1550}=0.85$, at
1.55, 1.95, 2.15 and 2.55\um. The 100-fs panels use 10~nJ; the fixed-energy 100-fs,
100-nJ reference is Fig.~\ref{fig:traces100}(b) and~\ref{fig:dens100}(b).}
\label{fig:traces}
\end{figure}

\begin{figure}[!htbp]
\centering
\begin{subfigure}[b]{0.48\linewidth}\centering
\includegraphics[width=\linewidth]{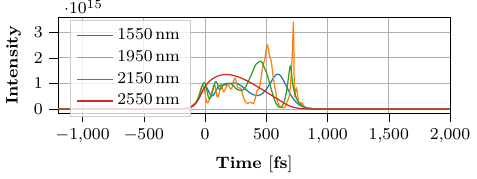}\caption{$\finside=100\um$, $g_{1550}=0.25$}\end{subfigure}\hfill
\begin{subfigure}[b]{0.48\linewidth}\centering
\includegraphics[width=\linewidth]{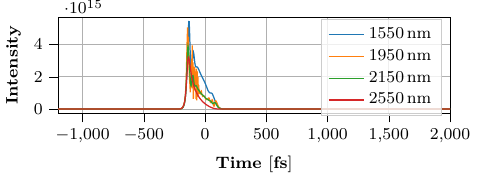}\caption{$\finside=100\um$, $g_{1550}=0.85$}\end{subfigure}\\[4pt]
\begin{subfigure}[b]{0.48\linewidth}\centering
\includegraphics[width=\linewidth]{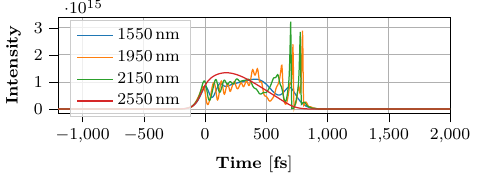}\caption{$\finside=250\um$, $g_{1550}=0.25$}\end{subfigure}\hfill
\begin{subfigure}[b]{0.48\linewidth}\centering
\includegraphics[width=\linewidth]{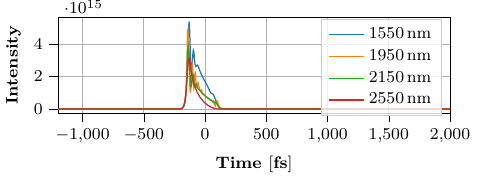}\caption{$\finside=250\um$, $g_{1550}=0.85$}\end{subfigure}
\caption{UPPE on-axis intensity (W\,m$^{-2}$) versus local time (fs) in the focal plane, $z=\finside$, for $t_0=100$~fs and $E_0=100$~nJ at 1.55, 1.95, 2.15 and
2.55\um. (a) $\finside=100\um$, $g_{1550}=0.25$; (b) $\finside=100\um$,
$g_{1550}=0.85$; (c) $\finside=250\um$, $g_{1550}=0.25$; (d) $\finside=250\um$,
$g_{1550}=0.85$. The focusing parameter scales with wavelength (0.25, 0.31, 0.35 and
0.41, and 0.85, 1.07, 1.18 and 1.40; Table~\ref{tab:g}), which keeps the waist
$w_f=1.55\um/(\pi g_{1550})$ fixed. Panels (a), (c) and (b) are the on-axis
counterparts of rows (a--c), (d--f) and (g--i) of Fig.~\ref{fig:survey}; panel (d) has
no map counterpart.}
\label{fig:traces100}
\end{figure}

\begin{figure}[!htbp]
\centering
\begin{subfigure}[b]{0.48\linewidth}\centering
\includegraphics[width=\linewidth]{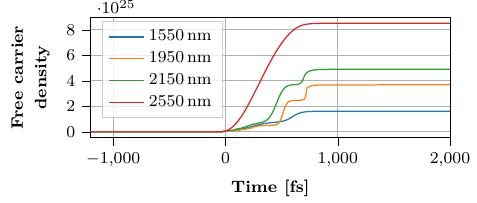}\caption{$\finside=100\um$, $g_{1550}=0.25$}\end{subfigure}\hfill
\begin{subfigure}[b]{0.48\linewidth}\centering
\includegraphics[width=\linewidth]{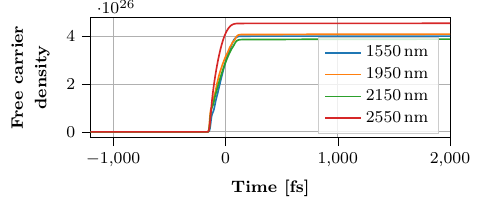}\caption{$\finside=100\um$, $g_{1550}=0.85$}\end{subfigure}\\[4pt]
\begin{subfigure}[b]{0.48\linewidth}\centering
\includegraphics[width=\linewidth]{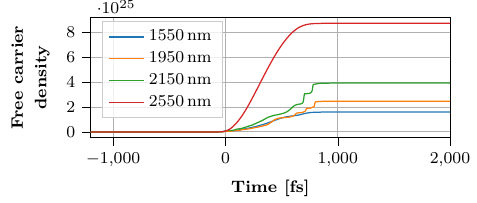}\caption{$\finside=250\um$, $g_{1550}=0.25$}\end{subfigure}\hfill
\begin{subfigure}[b]{0.48\linewidth}\centering
\includegraphics[width=\linewidth]{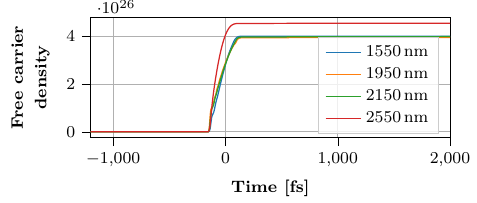}\caption{$\finside=250\um$, $g_{1550}=0.85$}\end{subfigure}
\caption{Carrier density (m$^{-3}$) versus local time in the focal plane for
the pulses of Fig.~\ref{fig:traces100}, with the same panel order. The density is
shown on a linear scale; note the tenfold larger scale under tight focusing (b,d). The
plateau after the pulse reflects the absence of recombination in the model.}
\label{fig:dens100}
\end{figure}

This section collects the propagation figures that support
Section~\ref{sec:propagation}. Figure~\ref{fig:ridge}
compares the two sampled wavelengths near the two-photon edge;
Fig.~\ref{fig:histories} gives the carrier histories of the NHE--FEM calculation of
Fig.~\ref{fig:burst}; and Figs.~\ref{fig:traces}, \ref{fig:traces100}
and~\ref{fig:dens100} give the on-axis UPPE traces in the focal plane, for
different durations and energies and for 100-fs, 100-nJ pulses at both depths and
both focusing settings. Table~\ref{tab:readout} collects the values quoted in
Section~\ref{sec:propagation}. The carrier plateau
after the pulse reflects accumulation in a model without recombination; it is not a
modification threshold.

Figures~\ref{fig:traces100} and~\ref{fig:dens100} show the on-axis intensity and carrier
density in the focal plane for the reference pulse of the scan (100~fs,
100~nJ) at all four sampled wavelengths, both focal depths and both focusing
settings~\cite{Richter2022arXiv}. Plotting the four wavelengths on common axes makes
differences visible that the radius--time maps of Fig.~\ref{fig:survey} do not
resolve, and it adds the tight-focusing case at $\finside=250\um$, for which no map is
shown.

Under moderate focusing ($g_{1550}=0.25$; panels (a) and (c)), the 100-fs input reaches
the focal plane strongly reshaped: its intensity is spread over about 1~ps of local
time, roughly between $-300$ and 900~fs. At 1.55, 1.95 and 2.15\um\ it splits into
several sub-pulses with narrow maxima late in the pulse; the highest are
$3.4\times10^{15}$~W\,m$^{-2}$ at 1.95\um\ for $\finside=100\um$ and
$3.3\times10^{15}$~W\,m$^{-2}$ at 2.15\um\ for $\finside=250\um$
(Table~\ref{tab:readout}). At 2.55\um\ the profile keeps a single smooth maximum of about
$1.4\times10^{15}$~W\,m$^{-2}$. The carrier density follows these profiles: at
1.55--2.15\um\ it grows in steps that coincide with the intensity sub-peaks, whereas at
2.55\um\ it rises smoothly and reaches the highest final value,
$(8.6$--$8.8)\times10^{25}$~m$^{-3}$, about five times that at 1.55\um. Changing the
depth from 100 to $250\um$ rearranges the sub-pulses, most strongly at 2.15\um, but
leaves the increase of the final density with wavelength unchanged.

Under tight focusing ($g_{1550}=0.85$; panels (b) and (d)) the behavior is different and
nearly independent of depth and wavelength. A single narrow peak on the leading edge, near
$t\approx-0.15$~ps, reaches $(3.2$--$5.5)\times10^{15}$~W\,m$^{-2}$, decreasing with
wavelength, and the intensity then falls to a low level within about 0.2~ps. The
carriers are generated during this peak and reach $(3.9$--$4.6)\times10^{26}$~m$^{-3}$
within about 0.1~ps, 5 to 25 times more than under moderate focusing. The suppression of
the trailing part is consistent with the carrier feedback of
Eqs.~(\ref{eq:drude}) and~(\ref{eq:rho}): carriers generated on the leading edge absorb
and defocus the rest of the pulse. The two depths differ by less than 4\% in peak
intensity and final density. These traces support three statements of
Section~\ref{sec:arrival}: under moderate focusing, Kerr-induced reshaping appears at
1.55--2.15\um\ and not at 2.55\um; the final carrier density does not follow the
existence of $\Ikm$; and under tight focusing the field is concentrated by the focusing optics rather than
by Kerr self-focusing, so the excitation is largely independent of wavelength.

\begin{table}[!htbp]
\caption{On-axis peak intensity $I_{\rm pk}$ ($10^{15}$~W\,m$^{-2}$) and carrier
density after the pulse $\rho_{\rm end}$ ($10^{26}$~m$^{-3}$) in the focal
plane, read from Figs.~\ref{fig:traces}, \ref{fig:traces100} and \ref{fig:dens100}.}
\label{tab:readout}
\centering\small
\setlength{\tabcolsep}{3.2pt}
\begin{tabular}{@{}lcccccccccc@{}}
\toprule
& & & \multicolumn{4}{c}{$I_{\rm pk}$ at $\lambda$ (\um)} &
\multicolumn{4}{c}{$\rho_{\rm end}$ at $\lambda$ (\um)}\\
\cmidrule(lr){4-7}\cmidrule(lr){8-11}
Pulse & $g_{1550}$ & \finside\ (\um) & 1.55 & 1.95 & 2.15 & 2.55
 & 1.55 & 1.95 & 2.15 & 2.55\\
\midrule
100~fs, 100~nJ & 0.25 & 100 & 1.39 & 3.44 & 1.90 & 1.38 & 0.167 & 0.374 & 0.496 & 0.857\\
100~fs, 100~nJ & 0.25 & 250 & 1.13 & 2.92 & 3.25 & 1.37 & 0.164 & 0.252 & 0.397 & 0.877\\
100~fs, 100~nJ & 0.85 & 100 & 5.47 & 5.12 & 3.95 & 3.28 & 4.02 & 4.10 & 3.90 & 4.56\\
100~fs, 100~nJ & 0.85 & 250 & 5.42 & 4.94 & 3.93 & 3.18 & 4.03 & 3.98 & 4.01 & 4.57\\
100~fs, 10~nJ  & 0.85 & 100 & 5.04 & 4.64 & 3.60 & 3.02 & 2.74 & 3.12 & 3.00 & 3.66\\
1~ps, 100~nJ   & 0.85 & 100 & 2.37 & 2.51 & 2.08 & 1.55 & 5.13 & 6.32 & 6.15 & 6.02\\
5~ps, 100~nJ   & 0.85 & 100 & 0.635 & 0.686 & 0.684 & 0.549 & 4.01 & 4.71 & 5.18 & 5.27\\
\bottomrule
\end{tabular}
\end{table}

\section{NHE--FEM morphology}
\label{app:morph}

\subsection{Ring structures}
\begin{figure}[!htbp]
\centering
\begin{subfigure}[b]{0.48\linewidth}\centering
\includegraphics[width=\linewidth]{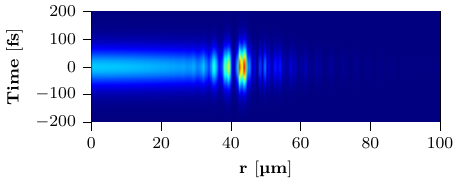}
\caption{1.55\um, $z=160\um$}\end{subfigure}\hfill
\begin{subfigure}[b]{0.48\linewidth}\centering
\includegraphics[width=\linewidth]{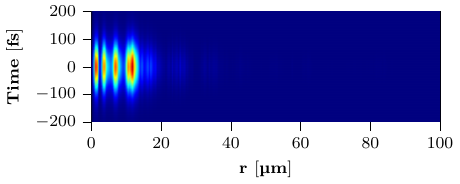}
\caption{1.55\um, $z=360\um$}\end{subfigure}\\[4pt]
\begin{subfigure}[b]{0.48\linewidth}\centering
\includegraphics[width=\linewidth]{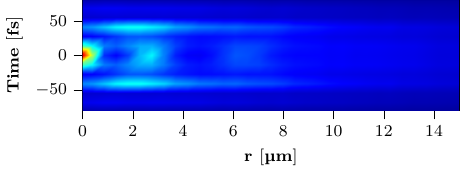}
\caption{3.25\um, $g=0.25$, $z=300\um$}\end{subfigure}\hfill
\begin{subfigure}[b]{0.48\linewidth}\centering
\includegraphics[width=\linewidth]{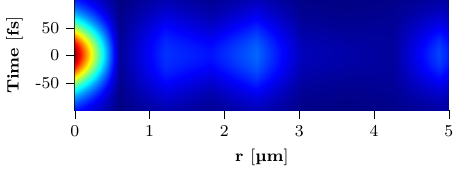}
\caption{3.25\um, $g=0.85$, $z=270\um$}\end{subfigure}
\caption{NHE--FEM intensity (radius versus local time). (a,b) Ring contraction
in the calculation of Fig.~\ref{fig:burst}. (c,d) 3.25\um, $t_0=100$~fs,
$\finside=500\um$, $P_0=0.88$~MW, with $w_0=4\um$ in (c) and $1.2\um$ in (d).}
\label{fig:rings}
\end{figure}

A ring-like substructure accompanies the nonlinear focusing. In the 1.55-$\upmu$m
calculation of Fig.~\ref{fig:burst}, off-axis maxima at radii of 30--50\um\ at
$z=160\um$ have moved to within about $12\um$ of the axis at $z=360\um$
(Fig.~\ref{fig:rings}(a,b)): the rings contract as the pulse self-focuses and later
interact with the carrier-induced phase front. Rings of this kind form when a
nonlinear phase that varies across the beam, positive from the Kerr effect and
negative from the carriers, acts as a self-induced aberration of the converging
wavefront~\cite{Kononenko2016}. At 3.25\um\ the field also develops a central maximum
with temporal side lobes and weaker off-axis maxima, at both focusing strengths
(Fig.~\ref{fig:rings}(c,d)), so a high axial carrier density can coexist with
satellite excitation. The 3.25-$\upmu$m examples use separately specified local focusing,
unequal observation planes and the two- and three-photon carrier model, so they cannot test
the existence of $\Ikm$ at 3.25\um, which depends on four-photon absorption (Section~\ref{sec:tolerance}).

\subsection{Transverse--temporal isosurfaces}
\begin{figure}[!htbp]
\centering
\includegraphics[width=0.84\linewidth]{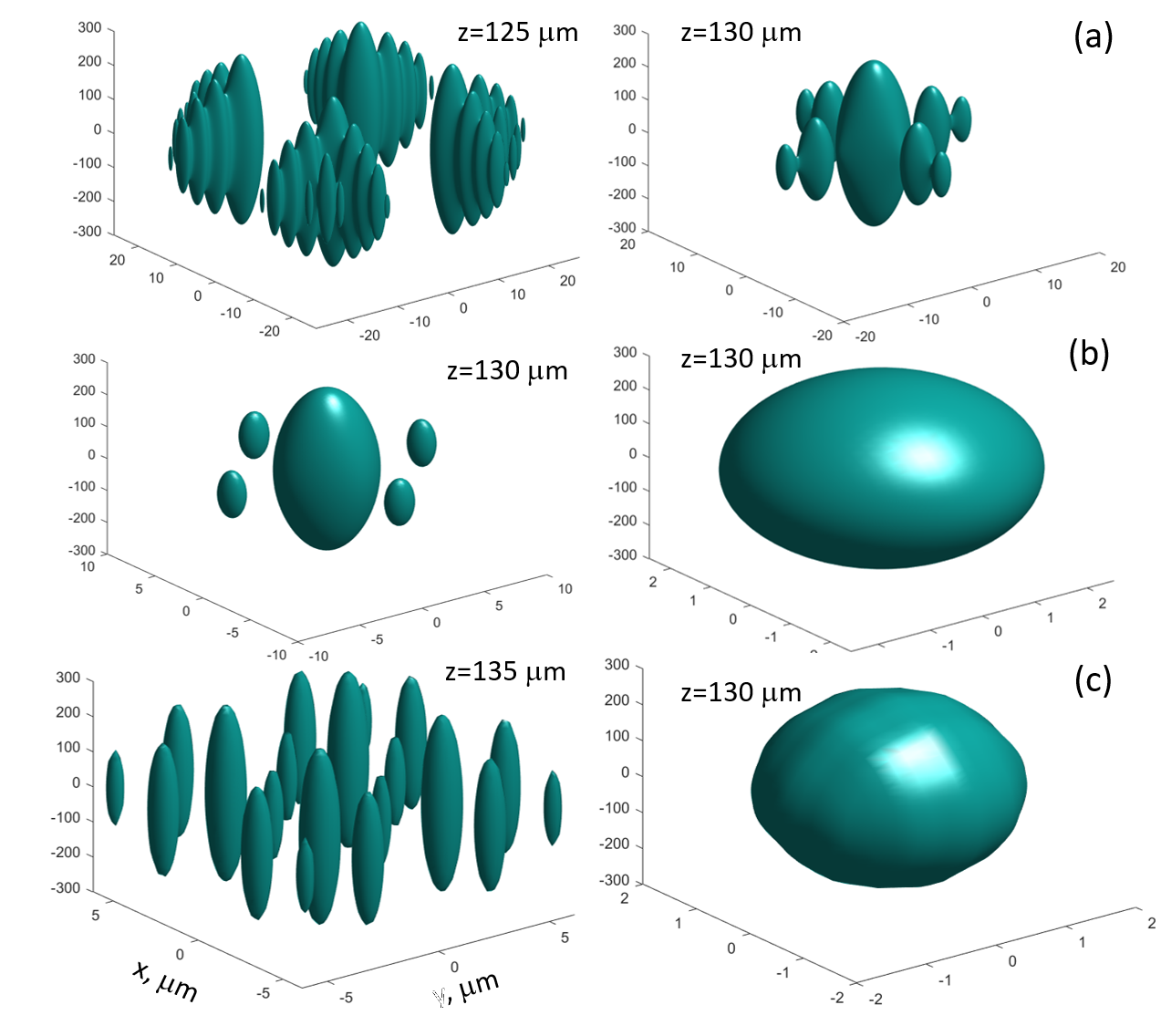}
\caption{NHE--FEM field-intensity isosurfaces in the transverse coordinates
$x,y$ (\um) and local time (vertical axis) for a 1.65-$\upmu$J, 5-ps pulse at
2.09\um, geometric focal length 1.8~mm. Left column: focusing parameter
$\simeq0.5$, geometric focus depth $50\um$, at $z=125$, 130 and $135\um$. Right
column, $z=130\um$: (a) $\simeq0.5$, depth $25\um$; (b) $\simeq0.5$, depth
$75\um$; (c) $\simeq0.85$, depth $100\um$. The isosurface level is not recorded, and
the transverse plotting ranges differ by up to a factor of ten between panels, so
only the qualitative morphology is shown. The surfaces describe the optical
field, not modification volumes.
}
\label{fig:iso}
\end{figure}

Figure~\ref{fig:iso} shows field-intensity isosurfaces in two transverse coordinates
and local time for a 1.65-$\upmu$J, 5-ps pulse at 2.09\um\ focused with a 1.8-mm
geometric focal length ($E/\tau=0.33$~MW, about 20--30 times the critical power of the
neighboring sampled wavelengths). Wavelength and duration are those of single-pulse writing at 2.09\um~\cite{Demesh2026}. The focal length is the
nominal value of a 100$\times$ objective such as the one used there, and the focus depth of 50\um\ equals the objective
displacement at which the smallest features were written. That experiment used NA 0.85 and, for waveguides at this
displacement, 0.83--1.28\uJ. The calculation therefore illustrates the evolution of a 5-ps pulse and does not reproduce the experiment. Note that Eqs.~(\ref{eq:nhe})--(\ref{eq:femcarrier}) describe an axisymmetric
field $\psi(r,\tau,z)$, which cannot produce lobes at discrete azimuths.

With this reservation, the left column shows a sequence over $10\um$ of propagation,
\begin{equation}
\label{eq:stages}
\text{multi-lobe state}\;\rightarrow\;\text{transient compact structure}
\;\rightarrow\;\text{post-focus breakup},
\end{equation}
from many off-axis lobes at $z=125\um$ through a dominant central structure with four
weak satellites at $130\um$ to an array of separated lobes at $135\um$, and the right
column shows how the structure changes with the focusing geometry. The 5-ps duration is shorter than the absorption-only limiting durations at 1.95 and 2.15\um\ (8--9~ps at $L=100\um$) but longer than the refraction-inclusive ones (0.2--0.3~ps; Table~\ref{tab:duration}); Section~\ref{sec:control} gives the limits for the focusing and power of the experiment. In the local estimate of Section~\ref{sec:durationSi},
carrier absorption would therefore not yet remove $\Ikm$, but carrier defocusing would
keep the net Kerr phase below one radian. The pulse thus lies outside the regime dominated by Kerr refraction: carrier refraction affects its focusing, and the compact stage of
Eq.~(\ref{eq:stages}) cannot be attributed to Kerr refraction alone.

These results have a direct physical meaning for material modification. Carrier
generation by $K$-photon absorption scales as $I^K$, with $K=3$ at 2.09\um, where two-photon absorption is weak, so the carrier distribution reproduces the intensity
distribution with sharper contrast: a satellite at half the peak intensity generates
only one eighth of the peak carrier rate. The same effect is visible along the axis
in Fig.~\ref{fig:burst}, where the carrier-density peak has an axial width of $31\um$ at half maximum, compared with $55\um$ for the intensity. A compact and transversely homogeneous
intensity maximum, as at $z=130\um$, would therefore produce a correspondingly compact
and homogeneous carrier region, and free-carrier absorption of the remaining pulse would
deposit energy preferentially within it. Such a region is the optical precondition for a
modification of well-defined shape, the goal of single-pulse subsurface writing. Three
qualifications apply. First, the carrier density integrates the field over the pulse and
along the propagation: because the compact stage lasts less than $10\um$ of
propagation, the carrier region at a given depth also records the multi-lobe and
breakup stages unless their intensities are lower. Second, at 5~ps carrier refraction
acts back on the field that forms the compact stage
(Section~\ref{sec:durationSi}). Third, the
modification depends on the material response to the deposited energy, which is not
modeled here. Figure~\ref{fig:iso} therefore shows a field structure that favors a
compact carrier region; it does not show that such a region forms, or that it yields a
geometrically defined modification.

\end{document}